\RequirePackage[T1]{fontenc}
\documentclass[journal,10pt,letterpaper]{IEEEtran}
\usepackage{iftex}
\ifPDFTeX
  \usepackage{newtxtext}
\else
  \usepackage[no-math]{fontspec}
\fi

\usepackage{amsmath,booktabs,tabularx,array,ragged2e,graphicx}
\ifPDFTeX
  \usepackage{amssymb}
\fi
\usepackage{xcolor,cite,microtype}
\ifPDFTeX\else
  \usepackage[math-style=TeX]{unicode-math}
  \setmathrm{NewCM10-Regular.otf}[BoldFont=NewCM10-Bold.otf,ItalicFont=NewCM10-Italic.otf]
\fi
\definecolor{refblue}{HTML}{064CC4}
\usepackage{xurl}
\usepackage[colorlinks=true,citecolor=refblue,linkcolor=black,urlcolor=refblue,pdfencoding=auto,psdextra]{hyperref}
\hypersetup{pdfauthor={Hailiang Zhao, Wenzhuo Qian, Ziqi Wang, Zhiwei Ling, Xiang Ao, Jianwei Yin, and Shuiguang Deng},pdftitle={Embodied Services: A Critical Review of Commitments, Computation, and Verification in Physical Space},pdfkeywords={embodied services, service computing, spatial intelligence, verification, world models},pdfsubject={A critical review of service commitments, computation, timing, and verification of physical outcomes}}
\newcolumntype{Y}{>{\RaggedRight\arraybackslash}X}
\newcolumntype{P}[1]{>{\RaggedRight\arraybackslash}p{#1}}
\newcommand{\gridfont}{\footnotesize\renewcommand{\arraystretch}{1.10}\setlength{\tabcolsep}{4pt}}
\newcommand{\paperauthors}{Hailiang~Zhao, Wenzhuo~Qian, Ziqi~Wang, Zhiwei~Ling, Xiang~Ao, Jianwei~Yin, and Shuiguang~Deng%
\thanks{Hailiang Zhao, Ziqi Wang, and Zhiwei Ling are with the School of Software Technology, Zhejiang University, Ningbo 315048, China (e-mail: \mbox{\href{mailto:hliangzhao@zju.edu.cn}{\textcolor{black}{hliangzhao@zju.edu.cn}}}, \mbox{\href{mailto:wangziqi0312@zju.edu.cn}{\textcolor{black}{wangziqi0312@zju.edu.cn}}}, \mbox{\href{mailto:zwling@zju.edu.cn}{\textcolor{black}{zwling@zju.edu.cn}}}).}%
\thanks{Wenzhuo Qian, Xiang Ao, Jianwei Yin, and Shuiguang Deng are with the College of Computer Science and Technology, Zhejiang University, Hangzhou 310027, China (e-mail: \mbox{\href{mailto:qwz@zju.edu.cn}{\textcolor{black}{qwz@zju.edu.cn}}}, \mbox{\href{mailto:aoxiangyx@zju.edu.cn}{\textcolor{black}{aoxiangyx@zju.edu.cn}}}, \mbox{\href{mailto:zjuyjw@zju.edu.cn}{\textcolor{black}{zjuyjw@zju.edu.cn}}}, \mbox{\href{mailto:dengsg@zju.edu.cn}{\textcolor{black}{dengsg@zju.edu.cn}}}).}}
\begin{document}
\title{Embodied Services: A Critical Review of\\Commitments, Computation, and\\Verification in Physical Space}
\author{\paperauthors}
\maketitle
\begin{abstract}
A customer commissioning an embodied service delegates decisions about physical sensing or action to a provider. Even when two providers meet the same specification, replacing one with the other can interrupt the next operation. This critical review examines how such dependencies arise across service computing, robotics, and computing systems. We classify commitments by the outcome owed to the recipient, distinguishing observation, state attainment, and state maintenance, and by the discretion granted over the means of delivery. For each commitment, we examine whether the provider can fulfill it, whether the receiver can continue after fulfillment, and whether an observer can verify the outcome. These questions assign different values to the same information. A single grasp may work for every permissible pose even when the record leaves the supplier's performance unresolved. Conversely, an image that establishes compliance at release may reveal little about the pose at pickup. We trace how motion, computation, and communication affect these distinctions. A proposed thermal source location service illustrates how spatial representations and predictive world models guide the acquisition of evidence under a deadline. Reanalyses of published results show how acceptance criteria, delivery units, and demand affect policy choice. With equal weights on opening and closing a drawer, the policy selected in simulation scored 69\% on hardware, compared with 86\% for the best of six fixed policies in the same hardware evaluation. We identify the evidence needed to distinguish improved performance on existing orders from an expansion of the services a provider can offer.
\end{abstract}

\section{Introduction}\label{sec:intro}
\IEEEPARstart{S}{ervice} computing allows a customer to specify an outcome and a provider to choose how to deliver it~\cite{socroad,manifesto}. This separation enables a cloud operator to change the host on which a service runs while preserving the behavior its clients rely on~\cite{cnc}. A similar substitution on a production line can expose a dependence that neither party has specified. Suppose a supplier has always placed a component lengthwise on a bench. A replacement places it crosswise. Both orientations satisfy the order, yet only the first permits the receiving arm to pick up the part before the bench moves on. Successful operation with the original supplier concealed a weakness in the composition.

\begin{figure*}[!t]\centering
\includegraphics[width=0.895\linewidth]{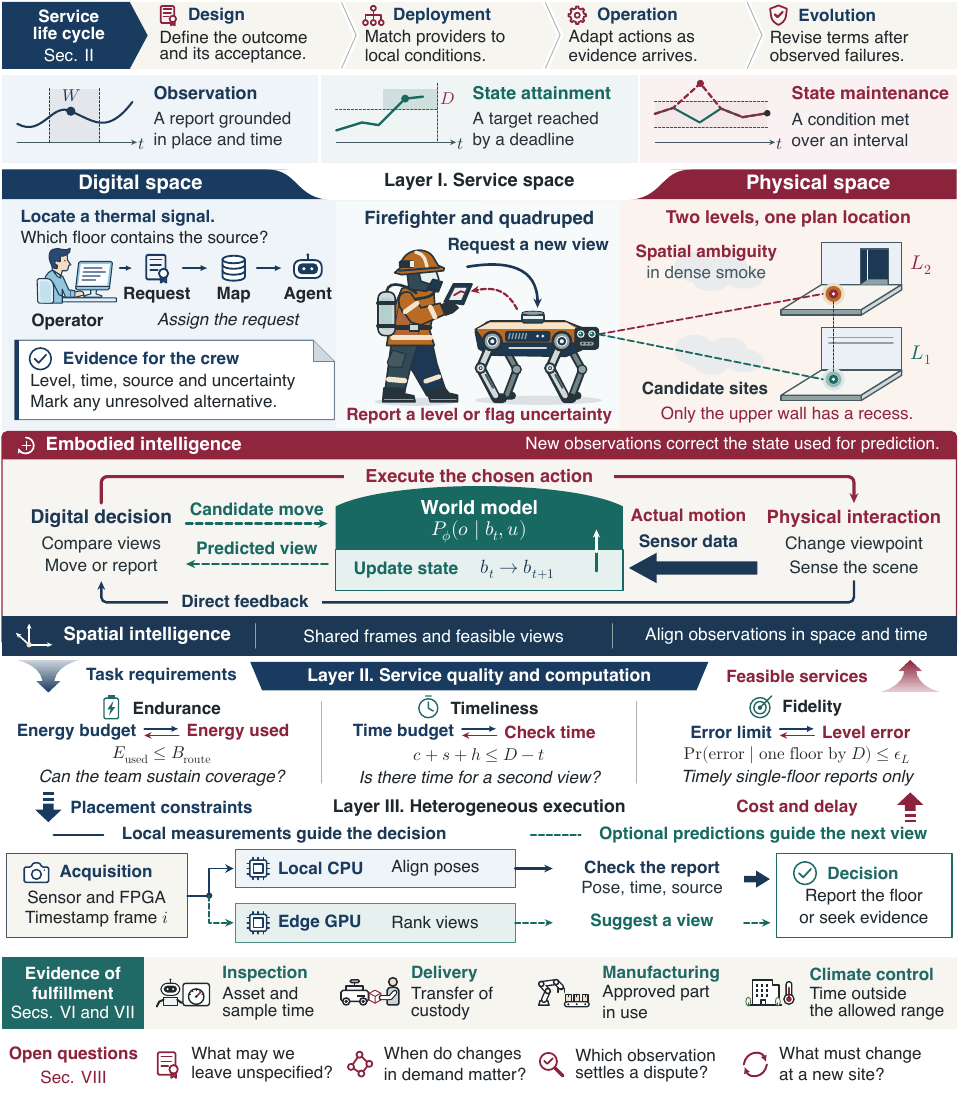}
\caption{Three layers of an embodied service. In the proposed location service, Layer~I relates the thermal source, observation pose, and crew request in a common frame. The world model predicts views under candidate actions (dashed green arrows). Measured motion and observations update the state used for prediction and control. Layer~II relates computation budgets to two requirements for eligible requests with a designated source. The probability $c_L$ that the crew receives a single-floor report by $D$ must be at least $c_{\min}$. Given such a report, the probability $r_L$ of a wrong floor must be at most $\epsilon_L$. Deployment in Layer~III determines which sensing, action, and evidence requirements can be met together.}\label{fig:framework}
\end{figure*}

Several lines of research in service computing have already brought physical conditions into the service interface. Services expose sensing and actuation capabilities~\cite{raas,iot,lu}. Discovery systems can recover location information missing from sensor descriptions~\cite{tscGuinard}. Proximity can enable a mobile Wi-Fi service~\cite{tscMoving} or cause interference between drone services~\cite{tscRizvi}. Distributed monitors evaluate temporal properties from events recorded on different devices~\cite{tscEdgeRV}. In the production example, the provider also chooses an action that determines which states the next participant may encounter. The issue for composition is how much of that choice the interface can leave open.

A \emph{service commitment} specifies the outcome owed to a recipient, the conditions under which the obligation applies, and the criteria for acceptance. We call a service \emph{embodied} when the provider undertakes to report a physical observation or produce a physical effect and exercises discretion over sensing or action. A temperature regulation service, for instance, can delegate the choice of control policy to the provider. A motor executing a prescribed command is a component of that implementation.

\subsection{Substitution at a Physical Service Boundary}
Our analysis distinguishes three properties of a design. \emph{Realizability} concerns the provider's ability to meet the commitment under the agreed conditions. \emph{Compatibility} concerns the next participant's ability to continue from the physical states the guarantee permits. \emph{Verifiability} concerns an observer's ability to determine whether the provider fulfilled the commitment. A fixture can constrain the pose at pickup, a new gripper can accommodate both poses, and a record of release can establish how the supplier placed the part. Each intervention addresses a different dependence.

The distinction becomes particularly consequential when an agent can obtain information by moving. In the proposed service in Fig.~\ref{fig:framework}, firefighters ask a quadruped robot to report the floor of a thermal source. Two stair landings coincide in plan. Even after identifying its own landing, the robot may see a source across an opening to another floor. A useful report relates the source to the crew's floor convention, the time of acquisition, and the observations supporting the association.

\emph{Spatial intelligence} provides a common reference for objects, places, and observers. Registration associates a measurement with a pose, acquisition time, and map revision. Three-dimensional (3-D) scene graphs represent such spatial relations~\cite{frKimera,frHydra}, and HOV-SG explicitly organizes objects by room and floor~\cite{frHOV}. \emph{Embodied intelligence} enables the agent to pursue a goal through action and to adapt to the physical consequences~\cite{active,brooks,morph,liuE}. Within this feedback loop a predictive \emph{world model} relates the digital state estimate to the observations or effects expected from a candidate action~\cite{frNWM,frDream}. Measurements of the motion actually executed and of the resulting scene revise the state used for subsequent predictions. A controller can also act directly on the updated estimate.

For the provider, the value of a predicted view depends on whether the robot can reach it and transmit a report before the deadline. For the recipient, the value of the resulting observation depends on which source locations it distinguishes. These considerations link the three layers in Fig.~\ref{fig:framework}. They also explain how the same hardware can support a different range of commitments when the provider changes which observations it retains and when it communicates them.

\subsection{Relation to Prior Work}
\emph{Commitments and contracts.} The service life cycle provides a basis for examining how an implementation changes after deployment~\cite{cnc}. Commitment protocols specify obligations across participants~\cite{cmYolum}. Baldoni et al.~\cite{commitment} show how protocol composition can leave a participant unable to verify a commitment and analyze the role of trusted testimony. Contract theory relates substitutability to assumptions about the environment and guarantees about behavior~\cite{contract}. These results motivate a distinction between a property guaranteed by a supplier and a regularity observed in past executions. In the example of the receiving arm, the original placement habit was sufficient for pickup. The stated guarantee was already too weak to ensure it.

\emph{Information for action and for verification.} Work on partially observable planning~\cite{cmPomdp,cmBelief} and information sufficient for feedback policies~\cite{v12info} asks which distinctions an agent must retain to act. Zhang and Shell~\cite{groupFilter} study when several filter states can share an output after each possible continuation. McFassel and Shell~\cite{actionSensors} relate what a robot must sense to the actions prescribed by a plan and the state it retains. Diagnosability and runtime verification address inference about hidden events and incomplete traces~\cite{vfDiag,v12uncertain}. At a service boundary, these questions concern the same clause but range over different histories. The receiver plans for the consequences of compliant delivery. The observer also considers breaches, including those followed by successful pickup. Evaluating a change in the interface therefore requires identifying the information each party will actually have when it makes its decision.

\emph{Perception, learning, and generalization.} Table~\ref{tab:neighbors} compares the resulting design decisions across fields. Mapping studies examine how measurements constrain a state estimate~\cite{slam,sceneReview}. Affordance and robot learning studies relate the uses of objects to the hand, skill, and experience of an agent~\cite{afford,kro,kober,firo}. Multimodal methods combine complementary measurements. World models predict how actions may change the scene and reveal new evidence~\cite{mmSurvey,wmSurvey}. The choice of what to predict depends in turn on the operation that follows a handover~\cite{cmOrtenzi,cmJava}.

\begin{table*}[!t]\centering\gridfont
\caption{What Prior Analyses Establish and What a Change of Provider Can Affect}\label{tab:neighbors}
\begin{tabularx}{\textwidth}{@{}P{3.20cm}Y Y Y@{}}\toprule
Perspective & Object of analysis & Basis for comparison & Consequence for service substitution\\\midrule
Service computing~\cite{socroad,manifesto,cnc} & Interface, composition, resource binding & A provider can change how it delivers an agreed outcome. & A new binding may break a dependence on a particular physical realization.\\
Commitment protocols~\cite{cmYolum,commitment} & Obligations and observations of the parties & A participant may need testimony to establish fulfillment. & The same acknowledgment can follow different physical transfers.\\
System contracts~\cite{contract} & Assumptions and guarantees & A replacement preserves the properties that its environment is entitled to assume. & A receiver may rely on a placement convention absent from the contract.\\
Planning and diagnosis~\cite{cmPomdp,v12info,vfDiag,v12uncertain} & Histories consistent with available information & A policy depends on the distinctions an agent can make. A verdict depends on the distinctions an observer can make. & A common action may work across histories with different verdicts.\\
Spatial perception and prediction~\cite{sceneReview,mmSurvey,wmSurvey} & Scene, measurement, transition & Observations constrain the present state and predictions of future views. & A change of sensor or map may preserve navigation while losing the location of the reported object.\\
Learning and handover~\cite{duansurvey,firo,cmOrtenzi} & Task, embodiment, presentation and release & Generalization depends on the task and the recipient's next action. & Two skills with the same release success can leave different amounts of time for pickup.\\
Cloud robotics and feedback~\cite{kehoe,closed,aoi} & Shared resources and measurement age & Placement changes how soon a decision can use a measurement. & Earlier delivery matters for control on orders where an intervention remains possible.\\
Event sensing~\cite{compLi} & Sensor stream, representation, detector & Computational cost depends on the stimulus and processing assumptions. & Vehicle endurance also depends on propulsion, payload, and additional travel.\\
Industrial robotics and digital twins~\cite{industry,twin} & Production cell and asset history & Deployment binds software and data to particular equipment. & A replacement can preserve current operation while losing the link to a previous installation.\\\bottomrule
\end{tabularx}
\end{table*}

Duan et al.~\cite{duansurvey} organize research on embodied intelligence by simulator and task. Habitat~\cite{habitat} varies scenes and agents under a common protocol. Liu et al.~\cite{liuE} examine morphology, and Firoozi et al.~\cite{firo} assess foundation models. In selecting a provider, the frequency and order of requests matter as well. A policy that performs poorly in one direction of a transfer may limit the rate at which the same object can be returned for reuse.

\emph{Computation and the service life cycle.} Cloud robotics exploits shared data, computation, skills, and human assistance~\cite{kehoe}. Networked control and age-of-information research distinguish transmission delay from the age of a measurement~\cite{closed,aoi}. A further time scale is the remaining opportunity to intervene. A result that arrives after a vehicle has departed may still resolve a dispute about its load. As the industrial robotics review by Yu et al.~\cite{industry} and work on digital twins~\cite{twin} illustrate, deployment also links hardware choices to a changing physical process. Diagnosing a fault after a repair, for example, can depend on the record of a component no longer present in the assembly.

\subsection{Scope and Method of the Review}
We follow the critical review approach described by Grant and Booth~\cite{reviewType}. Our unit of analysis is a decision that affects a physical outcome owed to another participant. We traced citations from prior reviews and searched IEEE Xplore, the ACM Digital Library, the Proceedings of Machine Learning Research, publisher records, and arXiv. Search terms included combinations of “robot handover” and “grasp,” “cloud robotics” and “latency,” “robot policy” and “real-world evaluation,” and “digital thread” and “inspection.” We included studies that explain a mechanism, permit comparison under identifiable conditions, or document a failure that changes a service decision. We use standards for their stated scope and company reports for deployment details.

The main search covered material available through December 14, 2026. A targeted check on that date examined the first five distinct arXiv abstracts returned by each of three searches on robot handovers, runtime verification of physical services, and robot policy evaluation. Of these 15 records, two were already included, five supplied additional comparisons, and eight addressed adjacent questions. A separate selection through December 15 covered multisensor odometry, tactile prediction, action-conditioned models, multilevel mapping, and sensing in smoke. We also examined work on information sufficiency, uncertain traces, and selective prediction to establish the scope of the analytical framework. The counts above describe only the targeted check.

We selected three studies for complementary reanalyses of published aggregates. The joint reporting of goals and violations in SafeVLA-Bench~\cite{evsafevla} permits a change of acceptance rule. AutoInspect~\cite{autoinspect} reports actions and missions, permitting a change of delivery unit. AutoEval~\cite{evautoeval} reports success by direction, permitting a change in request weights and a comparison of policy choices. We compare conditions within each study and identify changes in task definition, reset procedure, scoring, or human assistance that affect interpretation. We distinguish observed outcomes from hypothetical recovery, reweighting of existing counts, and proposed field evaluations.

Section~\ref{sec:framework} develops the classification and criteria for substitution. Sections~\ref{sec:physical}--\ref{sec:evidence} examine how physical interaction, response time, deployment, and evidence affect those criteria. Section~\ref{sec:applications} applies them to field deployments and the proposed location service. Section~\ref{sec:outlook} considers which conclusions survive changes of demand, site, and provider.

\section{A Taxonomy and Analytical Framework for Embodied Services}\label{sec:framework}
\begin{figure*}[!t]\centering
\includegraphics[width=0.94\linewidth]{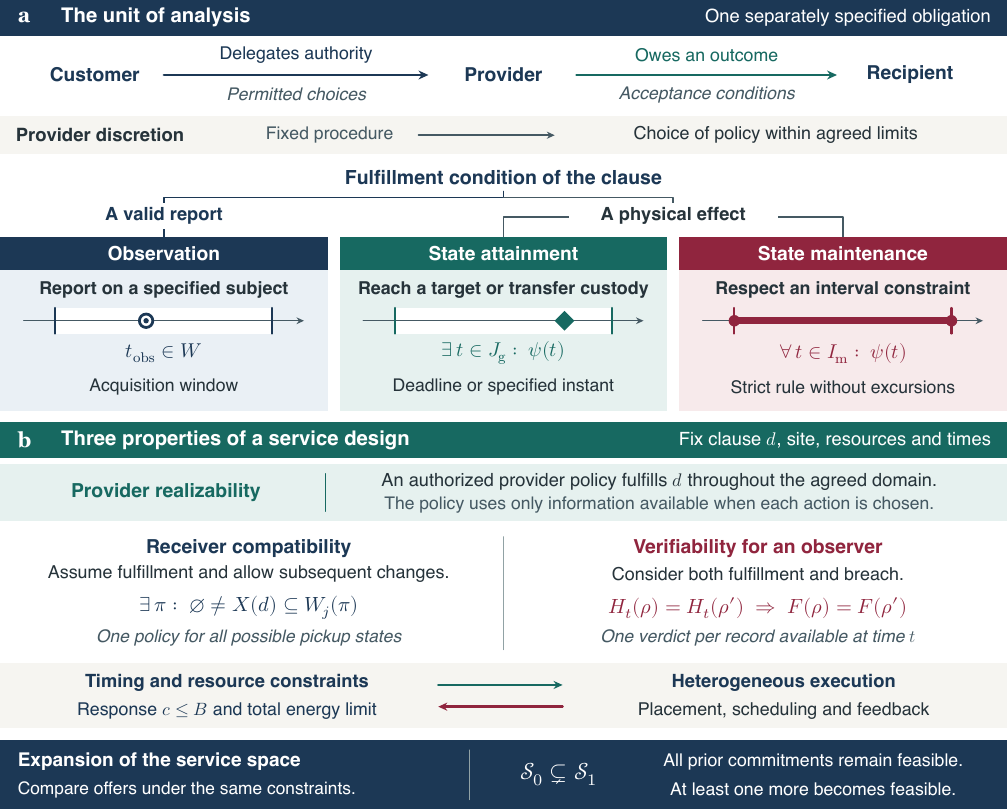}
\caption{Classification and analysis of embodied services. (a) The obligation fixes the outcome and its temporal scope. Discretion specifies who chooses the means. (b) Under a worst-case guarantee, realizability concerns a policy of the provider. Compatibility assumes fulfillment of $d$ and tests the receiver after handoff. Verification allows breaches of $d$ and tests what an observer can establish by time $t$.}\label{fig:taxonomy}
\end{figure*}

A description precise enough to settle an invoice can leave the physical conditions for the next operation unspecified. Conversely, a robot may continue reliably through a handoff even if neither party retains evidence of the supplier's performance. Figure~\ref{fig:taxonomy} identifies the clause to be evaluated and the information available for each decision. The comparison holds the clause fixed, including the instant or interval to which it refers.

\subsection{Participants, Authority, and Responsibility}
The \emph{customer} places an order with the \emph{provider}. The \emph{recipient} is entitled to the outcome. A participant who performs the next operation is the \emph{receiver} of a handoff from an upstream provider, the \emph{supplier}. In Fig.~\ref{fig:framework}, the crew places the order and receives the report. In manufacturing, a customer may designate a robot to receive a part and an independent auditor to review the transfer record later.

An operator allocates resources, a dispatcher assigns work, and a controller admits actions. A participant's \emph{authority} specifies which decisions it may make. Its \emph{discretion} is the latitude it retains within that authority. A dispatcher authorized to reassign an order may still have to obtain the customer's consent to change the destination. Similarly, a sensing device can record a transfer without having authority to accept the item.

Commitment protocols permit different sequences of messages to discharge the same obligations~\cite{cmYolum,desai,chop,commitment}. Research on belief--desire--intention agents integrates such obligations with information protocols~\cite{v4azorus}, while deontic policies specify permissions, prohibitions, waivers, and precedence~\cite{v4deontic}. In a physical interaction the underlying state may change continuously during the exchange of messages~\cite{cps}. Two parties may support an item together during a \emph{handoff}. The \emph{transfer} of \emph{custody}, or responsibility for safeguarding it, occurs at the acceptance event designated in the agreement. Notification may arrive later, and the event time may remain uncertain even after notification.

\subsection{Classification by Outcome and Discretion}
We classify the smallest obligation the recipient can assess separately. The distinction between knowledge, achievement, and maintenance goals~\cite{goal,know,duff} motivates a classification by what fulfills the clause. A report describes a physical condition. An obligation to produce a physical effect makes the provider responsible for attaining a condition at a qualifying time or maintaining it over an interval. Table~\ref{tab:types} relates the resulting classes to the scope for recovery. Table~\ref{tab:notation} gives the notation used across sections.

\begin{table*}[!t]\centering\gridfont
\caption{Evidence and Scope for Recovery Following a Handoff}\label{tab:types}
\setlength{\tabcolsep}{4pt}
\begin{tabularx}{\textwidth}{@{}P{2.16cm}Y Y Y@{}}
\toprule
Commitment & Evidence to retain & Options still open to a successor & Limit of recovery\\\midrule
Observation & Subject, source, time, and reading & Use a valid record or observe again within the window & A sample taken after the window cannot satisfy a requirement to acquire one within it.\\
State attainment & Target or transfer event and its time & Complete the remaining work if time and authority permit & A late transfer cannot meet the original deadline.\\
State maintenance & Trace with error and gap bounds & Restore the condition and document the excursion & Restoration cannot undo an excursion beyond the agreed allowance.\\ 

\bottomrule
\end{tabularx}
\end{table*}

\emph{Observation.} The provider owes a valid report about the specified subject. For a sampled quantity, acquisition at $t_{\rm obs}\in W$ and delivery of the report by its deadline are separate conditions. The subject of a report can itself be an interval. A reliable report that a temperature limit was exceeded fulfills an obligation to report whether an excursion occurred. The same report establishes a breach of a separate obligation to keep the temperature below the limit.

\emph{State attainment.} A state or event satisfies the clause if $\psi(t)$ holds for some $t$ in the agreed set of times $J_{\rm g}$. The distinction between “by” and “at” affects composition. If the clause requires that a room have eight usable seats at least once by 10:00, reaching that number at 09:59 suffices even if a chair is then removed. A customer who needs eight seats at 10:00 can specify that instant as the sole member of $J_{\rm g}$.

\emph{State maintenance.} The condition under strict maintenance holds throughout $I_{\rm m}$. Agreements allowing excursions specify a bound on their duration, frequency, or extent. Preparing the room for a meeting and keeping it ready throughout the meeting therefore create two obligations, each with its own remedy. A chair added before the meeting may complete preparation. Restoring the count during the meeting leaves any prior excursion beyond the agreed allowance on record as a breach.

\begin{figure*}[!t]\centering
\includegraphics[width=0.93\linewidth]{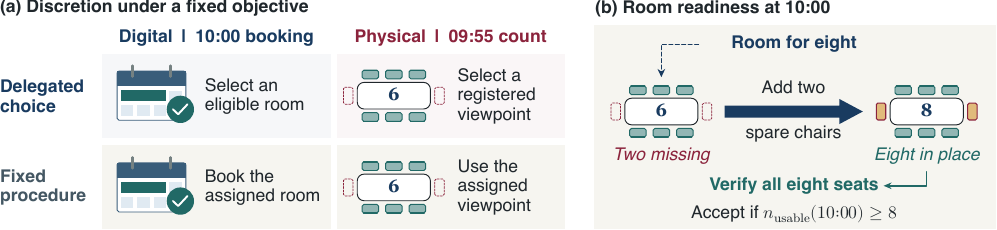}
\caption{Delegation and acceptance. (a) Each column holds the requested outcome fixed. The customer may specify the room or the camera pose, or delegate either choice. (b) An accurate report of six usable seats at 09:55 fulfills the count request. Providing eight usable seats at 10:00 requires two more seats and a check at that time.}\label{fig:delegation}
\end{figure*}

The provider's discretion varies within each class. In Fig.~\ref{fig:delegation}, suppose the same inspector uses the same mobile camera to report the seat count at 09:55. The customer may fix the pose, authorize a choice among registered views, or permit an additional observation within the acquisition window. These choices leave the subject and accuracy requirement unchanged. A fully prescribed operation serves as a limiting case for comparison. An embodied service retains some discretion, possibly in a different operation.

An implementation step becomes a separate obligation when the agreement constrains it independently. A prohibition on entering a room, for example, imposes a maintenance condition even on an inspector whose primary duty is to report a count. A trigger determines when a clause applies, and a periodic order creates successive instances. The classification describes what each applicable clause requires. Protocols determine how alternatives, permissions, reciprocal obligations, and disputes are resolved.

\begin{table}[!t]\centering\gridfont
\caption{Notation for the Service Decisions in This Review}\label{tab:notation}\renewcommand{\arraystretch}{1.035}
\setlength{\tabcolsep}{3pt}
\begin{tabularx}{\columnwidth}{@{}P{2.20cm}Y@{}}\toprule
Symbol & Meaning\\\midrule
$d,X(d)$ & Clause and possible pickup states after fulfillment\\
$\mathcal S$ & Feasible service commitments\\
$B_j(y),A_j(x)$ & States consistent with $y$ and actions that succeed in $x$\\
$j,\pi,W_j(\pi)$ & Receiver, policy, and states it can handle\\
$\Pi_j(X)$ & Receiver policies covering state set $X$\\
$\mathcal A_t,\mathcal K_t,\mathcal E_t,\mathcal U_t$ & Actions allowed by authority, tool, site, and all three\\
$c_1,c_2,\epsilon_{\rm ID}$ & Check times (s) and error limit for accepted IDs\\
$E_0,E_{\rm used},B_{\rm route}$ & Baseline, use, and route energy budget (J)\\
$W,\epsilon_L$ & Acquisition window and conditional error limit\\
$N_+,M_D$ & Source-present requests and timely single-floor reports\\
$W_D,K_D$ & Errors and independently verifiable correct answers among $M_D$ reports\\
$Y_D,\mathcal L_D(z)$ & Final label by $D$ (or $\bot$), possible floors given $z$\\
$c_L,r_L,c_{\min},\eta$ & Coverage, conditional error, coverage floor, and share of paired scenes\\
$t_{\rm obs},J_{\rm g},I_{\rm m},\psi$ & Acquisition, target times, maintenance interval, condition\\ 
$b_t,u,a_t,o$ & Belief, proposed action, executed action, observation\\
$X_i,L_i,u_k,\mathrm{proj}_{xy}$ & Landing, floor, viewpoint, and plan projection\\ 
$\phi,U_\phi,\xi_t,\mathcal D$ & Model parameters, state update, provider information, and experience dataset\\
$n,e_c,n_d,E_d$ & Checks, extra J per check, avoided detours, and J saved per detour\\
$t,D,c,B$ & Invocation, deadline, response time, and response budget (s)\\
$B_D,B_A$ & Deadline and observation age budgets (s)\\ 
$s,h,\tau$ & Wait, motion plus verification, and residual committed motion (s)\\
$a,A_{\max},\tau_{\rm age}$ & Age at invocation, limit at motion onset, and age since capture (s)\\
$e_0,e_{\max},v$ & Initial error bound, tolerance, and relative speed bound\\
$t_a,t_o,\ell,C$ & Arrival, opening, receipt duration, and completion\\
$c_f,c_s,\delta_t$ & Fast and slow implementation response times and clock uncertainty (s)\\
$w_p,w_s$ & Pick-and-place and sorting shares\\
$\rho,H_t,F$ & History, accessible record, and fulfillment predicate\\
$z,\mathcal V_t(z)$ & Observed record and compatible fulfillment values\\ 
$m_\theta,\epsilon_\theta,\omega,g$ & Largest measured tilt, error bound, rate bound, and maximum sample gap\\
$N,N_a,K$ & Offered, admitted, and verified on-time orders\\
$p,\Delta_{\rm sim},G$ & Basket share, simulation error, and policy advantage at that share\\
\bottomrule
\end{tabularx}
\end{table}

\subsection{Realizability, Compatibility, and Verifiability}\label{sec:tests}
Consider a clause $d$ with fulfillment predicate $F(\rho)$ on a complete physical history $\rho$. Specify the site, resource budget, time limits, and allowed disturbances. For a worst-case guarantee, $d$ is \emph{realizable} if the provider has an authorized policy, based on information available as it acts, that fulfills $d$ for every admissible initial condition and disturbance. Successful execution on one history establishes a weaker fact. A statistical service level instead specifies the population, performance measure, and admissible risk.

\emph{Compatibility after fulfillment.} For a placement clause, $X(d)$ contains the possible pickup states after a compliant placement and all changes allowed between release and pickup. Compatibility with receiver $j$ requires a strategy for the next operation. A sufficient condition for a robust handoff is that one admissible policy $\pi$ cover the entire nonempty set $X(d)$, as formalized in (\ref{eq:receive}). Even when the supplier can always perform the placement, compatibility depends on the receiver's information, authority, and remaining time.

\emph{Verification of the same clause.} Let $H_t(\rho)$ be what a specified observer can access by the review time $t$. The observer considers all credible histories consistent with the record, including breaches. If two histories give the same record and opposite values of $F$, the record leaves the result unresolved. Section~\ref{sec:evidence} gives the precise condition in (\ref{eq:distinguish}). The assumption of upstream fulfillment used to assess compatibility would make verification circular.

\emph{A controlled comparison.} Strengthen the original placement order to require a lengthwise orientation at release. Assume the supplier can achieve it. A turntable may rotate the part through a right angle after release and before pickup. The receiving arm has no time to inspect the pose. An auditor can later obtain either a trusted, unambiguous image of the identified part at release or just a receipt that records release without orientation. The arm has access to neither record before pickup. The auditor considers both a compliant release and a crosswise release in breach of the clause.

Table~\ref{tab:separation} varies the gripper and the record independently. An arm that uses the same grasp for both poses has no operational need for the image. A gripper requiring a different approach for each pose can fail even when the image settles the supplier's performance. Preventing rotation after release would change the set of possible pickup states. Releasing the audit image sooner, by itself, would still leave the later rotation unknown.

\begin{table*}[!t]\centering\gridfont
\caption{Compatibility and Verifiability for a Single Placement Clause Under Two Grippers and Two Records}\label{tab:separation}
\begin{tabularx}{\textwidth}{@{}P{4.55cm}YY@{}}\toprule
Receiver at pickup & Auditor sees orientation at release & Auditor sees only a release receipt\\\midrule
One grasp handles both poses & Pickup is assured. The image resolves the clause. & Pickup is assured. The release orientation remains unknown.\\
Indistinguishable poses require distinct approaches & The image resolves the clause. Pickup cannot be guaranteed. & Neither a guaranteed pickup nor a definite verdict is possible.\\\bottomrule
\end{tabularx}\par\smallskip\RaggedRight The clause requires lengthwise placement at release. Pickup is assessed after compliant release and a possible quarter turn. The audit admits either release orientation.
\end{table*}

\emph{Which distinctions must a record preserve?} In a single irreversible decision, let $B_j(y)$ be the nonempty set of pickup states consistent with $d$ and the receiver's information $y$. Let $A_j(x)$ consist of the actions that guarantee completion from state $x$ under the remaining constraints. For an auditor with record $z$, let $\mathcal V_t(z)$ contain the possible values of $F$ as in (\ref{eq:distinguish}). The tests for a common action and a definite verdict, respectively, are
\[
 \bigcap_{x\in B_j(y)} A_j(x)\ne\varnothing,
 \qquad |\mathcal V_t(z)|=1 .
\]
Each state may admit a successful action even though the receiver sees too little to select one. For a single decision, a common action suffices if the receiver can select and execute it in time. With further observations, a single policy must cover the initial possibilities, but it may prescribe different actions once the observations distinguish them. For verification, a record determines a verdict exactly when all histories producing it agree on the value of $F$.

The action test is the single-decision counterpart of group compatibility in multi-output filters~\cite{groupFilter}. There, a group must admit a common output among the states reachable after each possible input continuation. Here the output is an admissible grasp and the information available at pickup defines the group. Suppose three possible poses admit approaches $\{a,b\}$, $\{b,c\}$, and $\{a,c\}$, respectively. A representation that merges any chosen pair and keeps the third pose distinct permits a successful action in every case. Merging all three loses that guarantee, even though each pair has an action in common. For a binary verdict, by contrast, pairwise agreement of all histories in a record class suffices. Thus checking that every pair of merged poses admits a common action can overlook a distinction essential to the next operation.

\emph{A sufficient test for substitution.} Consider a change in the encoding of the handoff record. Hold the physical histories, authorized actions, and time budgets fixed. For each new message, collect the states that could have produced it after compliant delivery. The new encoding preserves one-step compatibility if every such set admits a common action by the decision time. For verification, collect all histories consistent with each record the auditor receives by the review time. A sufficient test is that each new record determines the old record, provided the old one established the verdict. Indeed, the auditor can apply the old rule to the recovered record. This test is conservative. A signed release image might be replaced by a trusted orientation measurement tied to the same part and release time. It can preserve the verdict without reproducing the image. In both tests, the relevant information includes what the participant already knows locally.

The two tests assign different values to the same transmitted bit. A bit that distinguishes release orientations can settle the audit. If the turntable can rotate independently after release, the receiver may still need a fresh bit identifying the pose at pickup. A message with the latter bit alone can support a grasp while leaving the former question open.

\subsection{Computation and the Extent of the Service Space}
A provider's \emph{service space} $\mathcal S$ consists of the commitments it can honor under specified conditions. Each element fixes the recipient, the outcome and timing, the operating domain, the required evidence, and any risk or coverage limits. A requirement that a particular receiver can continue, or that an auditor can verify the result, enters the commitment when explicitly promised. Otherwise it remains a property of the composition or of the review process.

To compare two designs, fix the candidate commitments, site, background workload, resources, and acceptance criteria. The service space expands strictly if $\mathcal S_0\subsetneq\mathcal S_1$. This comparison requires evidence that every previous offer remains feasible and at least one previously infeasible offer becomes feasible. For a finite list, the conclusion applies to that list. Separately feasible offers can still compete for the same workcell. Accepting them together calls for a common schedule that respects their joint constraints.

Consider two possible offers under a common energy budget. One requires a full-shift image stream. The other requires the recipient to be able to verify the camera floor for each image in a shorter survey. Suppose the original system supports only the first because its records admit two indistinguishable floors. A new mapping mode that records a distinctive landmark in each frame within the time and energy limits can enable the second. If the original mode remains available within the same budget, the two-offer space expands. If additional payload makes the full shift infeasible in every mode, each design supports an offer the other lacks. Evidence of a reduction in mean processing time alone leaves the relation undecided.

This comparison links the three layers of Fig.~\ref{fig:framework}. Layer~I specifies the report owed. Layer~II couples its coverage and error requirements to the time and energy available for measuring, computing, and transmitting. Following the risk--coverage distinction in selective classification~\cite{v12select}, we bound the error probability among timely, definitive reports by $\epsilon_L$ and specify the minimum fraction of eligible requests receiving such a report. An additional view consumes resources even when the provider ultimately abstains. Layer~III places the work. An onboard central processing unit (CPU) might register the image, while an edge graphics processing unit (GPU) ranks views. A remote ranking can improve the offer only if the robot still has time to obtain and deliver the observation.

\subsection{The Service Life Cycle}
Our earlier survey of cloud-native computing~\cite{cnc} examined how services are built, orchestrated, operated, and maintained. Table~\ref{tab:life} relates these decisions to physical services. Drawing on autonomic management~\cite{mapek} and work on agentic services~\cite{asc,asoc}, we distinguish decisions taken within an execution from changes that affect future executions. This distinction matters when an operator adapts to a disruption while the original obligation remains in force.

\begin{table*}[!t]
\centering\gridfont
\caption{How the Three Layers Interact Across the Service Life Cycle}\label{tab:life}
\begin{tabularx}{\textwidth}{@{}P{2.84cm}YYYY@{}}\toprule
Layer & Design & Deployment & Operation & Evolution\\\midrule
I. Service space & Define the subject, outcome, and acceptance rule. & Bind names, access rights, and recipient roles at the site. & Resolve ambiguities and agree on any transfer of responsibility. & Trace disputed results to missing facts or ambiguous terms.\\
II. Service quality and compute efficiency & Set tolerances, windows, and limits on gaps. & Budget time and energy for sensing, action, and review. & Weigh the value of new evidence against the time left to act. & Compare errors, abstentions, and delays over complete orders.\\
III. Heterogeneous execution & Identify models and fallback modes. & Match software to sensors, processors, and links. & Track queueing and sensor degradation. Reassign work if needed. & Compare versions under matched workloads and site conditions.\\\bottomrule
\end{tabularx}
\end{table*}

\begin{figure*}[!t]\centering
\includegraphics[width=0.93\linewidth]{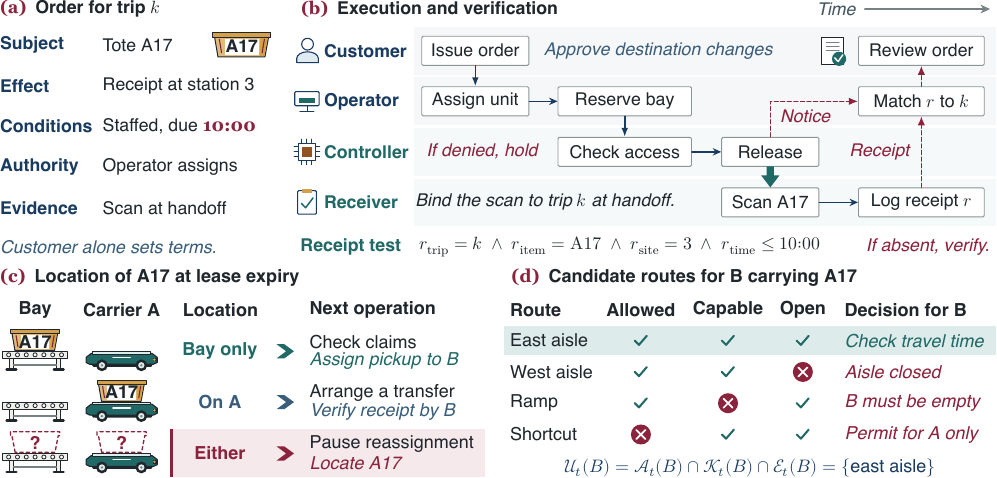}
\caption{A handoff under order-specific authority. (a) Trip $k$ specifies the terms. (b) The thick arrow denotes transfer and dashed paths carry reports. At a staffed station the authorized receiver binds receipt $r$ to the trip, item, site, and time. (c) Dashed outlines mark two possible locations of A17. (d) Only the east aisle meets the permission, capability, and availability tests for carrier B. Pickup, travel, and receipt must still fit the remaining time.}\label{fig:handoff}
\end{figure*}

For tote A17 (Fig.~\ref{fig:handoff}), the service description identifies the item and destination, the agreement establishes the deadline and authority to accept, and provenance links a receipt to the trip~\cite{owls,wot,g12agreement,g12prov}. As the end-to-end argument suggests~\cite{saltzer}, acknowledging a message establishes only the event observed by the acknowledging process. If contact with the carrier is lost, expiry of its pickup lease may authorize reassignment while leaving the tote's location and custody unresolved.

Consider how the placement clause changes over the life cycle in Table~\ref{tab:life}. At design time the parties choose whether orientation is guaranteed at release or through pickup. At deployment the integrator registers the camera to the transfer point and measures the time available to the gripper. During operation a delayed image may still settle the audit after the grasp is complete. When the operator introduces another placement mode, the review must cover the histories that mode adds.

An additional mode leaves the provider free to use the original policy if its authority, inputs, timing, and cost are unchanged. The auditor faces a different question. Suppose the original mode records the true orientation at release, whereas the new one can report a lengthwise placement even after a crosswise release. If the two modes share an indistinguishable record, the auditor can no longer certify a lengthwise release from that record. An authenticated indication of the original mode restores the old inference for executions in that mode. Certifying all executions also requires evidence for the new mode. The same distinction arises when a provider changes the features transmitted to a remote participant (Section~\ref{sec:compute}).

\section{Service Composition and Physical Feedback}\label{sec:physical}
\begin{figure*}[!t]\centering
\includegraphics[width=0.94\linewidth]{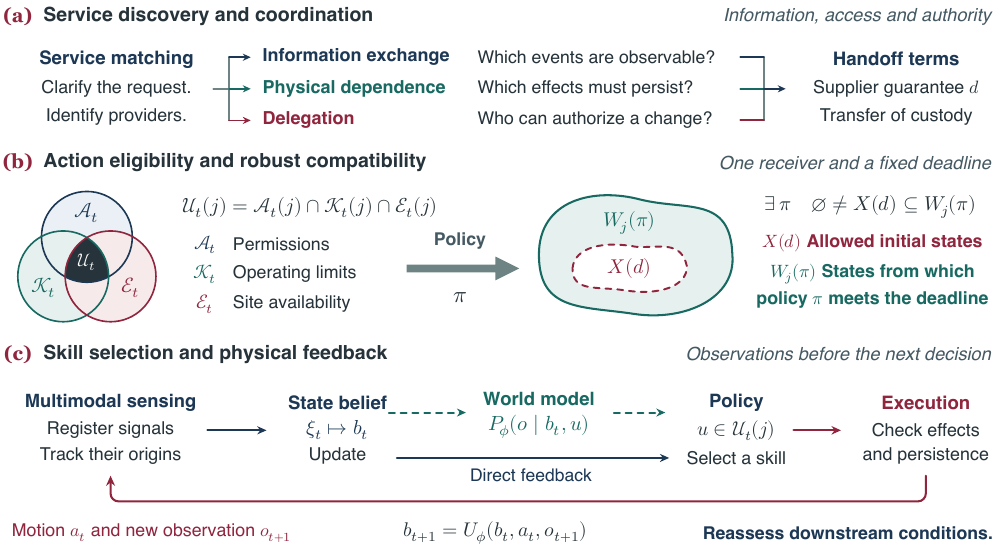}
\caption{Service composition under physical constraints. (a) The receiver may obtain information, physical access, and authority at different times. (b) One admissible policy covering all allowed initial states suffices for robust compatibility. (c) A world model can inform action selection (dashed arrows). Realized motion and new observations update the belief.}\label{fig:composition}
\end{figure*}

A supplier can satisfy a placement clause even when the next provider cannot pick up the load (Table~\ref{tab:separation}). A broker selecting a replacement needs to establish which pickup states the agreement permits and which of them the receiver can distinguish before acting. Figure~\ref{fig:composition} relates these two sets of conditions to the information, physical access, and authority available at handoff.

A loss of contact during pickup illustrates the dependence on physical state. If tote A17 remains in the bay and vehicle A can no longer collect it, the dispatcher can assign another vehicle to the bay. If A has already taken custody, the replacement needs a transfer from A. Both histories can produce the same timeout at the dispatcher.

The order of events depends on the relationship under consideration. A message may announce the reassignment before the replacement has access to the load. A can release the lane while retaining custody. Each dependency in the workflow thus has a physical or organizational condition for continuation and a participant who needs to ascertain that condition in time.

\subsection{Service Discovery and Physical Preconditions}
Service discovery can establish that a carrier has the equipment and qualifications for a class of loads. Deciding when to invoke its service requires evidence about this load on this trip.

The separation of discovery and invocation in Web service architectures~\cite{scwsa} allows a broker to perform much of this matching in advance. Semantic matching accommodates descriptions at different levels of specificity~\cite{scpaolucci}, input and output dependencies identify candidate sequences at registration~\cite{scdiscover}, and quality-aware selection compares costs and constraints across workflows~\cite{sczeng,g12zeng}. A broker could thus reuse a pairing between a carrier lacking a tag reader and a camera overlooking the bay. Each departure still calls for fresh evidence that the camera observed the tote on that carrier.

An unmet precondition calls for a change in the environment, whereas uncertainty about that precondition may be resolved by observation. We interpret delivery in the model of Yen et al.~\cite{yen} as making a resource available at a site. In the port model of Wiesmayr et al.~\cite{port}, a person or a camera-equipped vehicle locates a container already there. Even when a single provider performs both functions, a command and evidence of its effect remain distinct. The Web of Things exposes properties, actions, and events~\cite{wot}. In PROtEUS~\cite{seiger}, for instance, a controller can assess the effect of a lighting command by measuring illumination at the customer's work surface.

Shared resources can couple workflows even in the absence of messages. Gerkey and Matarić~\cite{cmGerkey} classify assignments by the number of tasks a robot can perform concurrently, the number of robots a task requires, and the time horizon of the assignment. Korsah et al.~\cite{cmKorsah} extend this analysis to dependencies within and across schedules. For mobile services, locations determine which partners can cooperate~\cite{scmobile,drone,energy}, while the persistence of each action's effects determines how long those effects constrain other services~\cite{ishikawa}. Staggering arrivals can resolve contention for a loading bay. The same approach fails when two groups sharing a meeting room require disjoint temperature bands throughout the meeting.

The coordination mechanism determines who needs to observe a change. In manufacturing, Monti et al.~\cite{monti} synthesize an orchestration policy over possible outcomes. The orchestrator needs reports that distinguish alternative branches of the plan. In resource choreography~\cite{choreo}, participants detect relevant events and notify others whose decisions depend on them. Both arrangements require care in specifying the event, since a receiver may be able to support an object before accepting responsibility for it.

\subsection{Custody and Compatibility at Handoff}

Human--robot handover studies distinguish preparation from the physical exchange, during which both parties may support the object~\cite{cmOrtenzi}. The cues that guide each phase serve different purposes. A distinct transition to the offering pose reduced premature attempts to take the object in the experiments of Cakmak et al.~\cite{cmCakmak}. Once contact begins, measured load can guide grip regulation, as in Chan et al.~\cite{cmChan}, and a haptic cue can signal that the robot can support the object, as in Costanzo et al.~\cite{cmCostanzo}.

Human responses also change over repeated handovers. In a study of pulling force and hand choice, Khanna et al.~\cite{zxKhanna} found that practice changed how people took objects. Human receivers often began planning and moving well before contact with a human giver~\cite{v4handover}. In the experiments of He et al.~\cite{zxHe}, participants judged a moving handover more predictable and better timed than one in which the robot stopped first. Comparing five robot reaction times, Leusmann et al.~\cite{v4hri} found a preference for early prediction and suggested adapting the timing to each user. These findings favor evaluating controllers in counterbalanced order and recording perceived predictability alongside the incidence of premature contact or release. The two outcomes capture different aspects of handover quality.

For a service provider, the choice of cue has contractual consequences. In Fig.~\ref{fig:handoff}(a) and (b), the authorized receiver accepts A17 by scanning it after securing the load. Observing A17 on another vehicle leaves that vehicle's authority to accept it unresolved. As in commitment protocols~\cite{cmYolum,commitment}, acceptance changes what the participants owe one another. Associating the acknowledgment with the trip at acceptance prevents a delayed receipt from closing a later order involving the same tote.

A transfer also changes the actions available to the receiver. For carrier $j$ at time $t$, fix the load and proposed traversal interval and define the eligible actions by
\begin{equation}
 \mathcal{U}_t(j)=\mathcal{A}_t(j)\cap\mathcal{K}_t(j)\cap\mathcal{E}_t(j).
 \label{eq:authority}
\end{equation}
The sets $\mathcal{A}_t$, $\mathcal{K}_t$, and $\mathcal{E}_t$ encode the operator's permissions, the vehicle's capabilities under load, and site availability during the interval, respectively. In Fig.~\ref{fig:handoff}(c) and (d), B lacks A's permit for the shortcut, can use the ramp only when empty, and faces a closure on the west aisle. The east aisle satisfies all three conditions, leaving travel time to determine whether delivery is feasible by the deadline.

The receiver's next operation also affects how the supplier should present the load. In 660 trials with 22 participants, Ortenzi et al.~\cite{cmGrasp} found that accounting for the next task reduced the fraction of handovers requiring grasp adjustment from 71\% to 21\%. Time from contact to completion fell significantly for four of five objects. In Qin et al.'s first experiment~\cite{cmQin}, 55 respondents favored task-specific tool presentations in 88\% of their choices. Such preferences help identify suitable poses, but budgeting time for reorientation requires timing the next operation for each object with and without grasp adjustment.

\begin{table}[!t]\centering\gridfont
\caption{Effect of Pickup Information for a Fixed Tool and Two Possible Poses}\label{tab:receive}
\setlength{\tabcolsep}{3.2pt}
\begin{tabularx}{\columnwidth}{@{}Y P{1.94cm} P{2.05cm}@{}}\toprule
Available mechanics & Pose hidden & Pose observed\\\midrule
One grasp fits both & Both & Both\\
Two distinct approaches & No guarantee & Both\\
Lengthwise approach only & No guarantee & Lengthwise only\\
Same, with an authorized turn & No guarantee & Both\\\bottomrule
\end{tabularx}
\par\smallskip\RaggedRight Each entry gives the poses for which pickup can be assured. Both poses are possible at the decision. A turn changes the pose by $90^\circ$ and takes time reserved in advance. Without a pose observation, a fixed turn leaves two possibilities.
\end{table}

To examine compatibility, fix the receiver $j$, the pickup deadline, the permissible disturbances, and the observations and permissions available to $j$. Let $d$ specify how the supplier agrees to place the load. Then $X(d)$ contains the pickup states consistent with fulfillment of $d$ and any subsequent changes allowed up to pickup (Table~\ref{tab:receive}). As in planning under partial observability~\cite{cmPomdp,cmBelief}, a policy $\pi$ selects actions, including inspections, from the history of observations and past actions. Write $W_j(\pi)$ for the set of initial states from which $\pi$ completes pickup by the deadline under (\ref{eq:authority}) for every modeled disturbance. A sufficient condition for robust compatibility is
\begin{equation}
 \exists\,\pi\quad \varnothing\ne X(d)\subseteq W_j(\pi).
 \label{eq:receive}
\end{equation}
A receiver that knows the initial state before acting can select a policy tailored to that state. Under partial observation, two poses that require opposite initial moves can yield identical records. Figure~\ref{fig:composition}(b) therefore calls for one policy that handles both poses. This policy may inspect and then branch if the remaining time permits.

The effect of weakening the guarantee is closely related to contract refinement~\cite{contract}. For a nonempty set $X$, write $\Pi_j(X)=\{\pi:X\subseteq W_j(\pi)\}$. If a relaxation of the placement clause from $d$ to $d'$ admits additional pickup states, then
\[
 X(d)\subseteq X(d')\ \Longrightarrow\
 \Pi_j(X(d'))\subseteq\Pi_j(X(d)).
\]
With observations, permissions, disturbances, and deadlines unchanged, every policy covering the larger set also covers the smaller one. The inclusion on the right is strict when an old policy fails on an additional state. Compatibility is lost if no policy remains. Allowing the supplier to choose a different tool while preserving $d$, the available observations, and all other conditions leaves the receiver's test unchanged.

The remedy depends on which condition can change. A fixture can restrict $X(d')$. A trusted pose report received before the first irreversible move can enlarge the set of states a single policy handles. Permission to turn the load can have a similar effect through (\ref{eq:authority}). When time permits, the receiver can also seek a view that distinguishes the poses, either by a fixed inspection routine or by consulting a world model (Fig.~\ref{fig:composition}(c)). These alternatives place the cost of compatibility on different parties.

Equation~(\ref{eq:receive}) concerns all modeled states. For a service sold with a pickup rate of at least 95\%, a policy that handles a single pose may suffice if that pose occurs on 99\% of eligible orders and all other steps succeed. Such a policy depends on the frequency of an outcome the supplier may have no obligation to reproduce. Two suppliers meeting the same placement clause can therefore support different pickup rates.

For a workflow sharing a bench, the joint schedule determines the admissible states. A second order may displace A17 and invalidate a pickup precondition~\cite{owls}. A reservation can exclude this disturbance, but two pickups may each need the same exclusive interval to meet their deadlines. Each then satisfies (\ref{eq:receive}) in isolation. The composition requires a common schedule under which both receivers can execute their policies. This coupling also arises when several otherwise independent policies rely on the same person to resolve ambiguity.

\subsection{Clarification and Authority in Agentic Services}

Clarification and amendment have different effects on the set of executable plans. A pointing gesture can resolve the reference to an item, and a shift roster can identify the intended destination. If the designated recipient is absent, a change of destination requires authorization from a party entitled to amend the order.

Language agents can reconstruct context through planning, memory, and action~\cite{cmWang}. ReAct interleaves reasoning and observations~\cite{cmReact}, Toolformer learns when to invoke tools~\cite{cmTool}, and Reflexion retains feedback across attempts~\cite{cmReflex}. LANCE extends coordination to heterogeneous physical services in smart homes using local language models~\cite{lance}. In a delivery service, a destination retrieved from memory may still be correct after a shift change has transferred authority to accept shipments. Table~\ref{tab:program} identifies the corresponding checks for each source of information.

\begin{table}[!t]\centering
\caption{Language Agent Capabilities and Proposed Checks for a Delivery}\label{tab:program}
\gridfont
\begin{tabularx}{\columnwidth}{@{}P{2.10cm}Y Y@{}}\toprule
Approach & Information used & Check before release\\\midrule
ReAct~\cite{cmReact} & Observations returned after actions & Does the report concern this trip?\\
Toolformer~\cite{cmTool} & Results of selected tool calls & Is the caller authorized to reroute?\\
Reflexion~\cite{cmReflex} & Feedback retained across trials & Is the prior destination still staffed?\\
LANCE~\cite{lance} & Capabilities of cooperating services & Which participant can accept custody?\\\bottomrule
\end{tabularx}
\end{table}

\begin{figure}[!t]\centering
\includegraphics[width=0.9\linewidth]{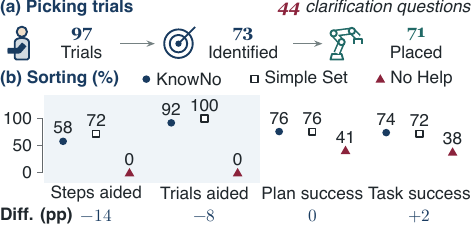}
\caption{Clarification on hardware. (a) The robot asked 44 clarification questions across 97 picking trials~\cite[Table III]{hhatori}. (b) Sorting with simulated preferences, 50 trials each for KnowNo and Simple Set~\cite[Table 1]{skknowno}. Differences are KnowNo minus Simple Set in percentage points (pp). No Help is the no-assistance baseline.}\label{fig:phy-questions}
\end{figure}

Studies of clarification differ in whether they measure interpretation, assistance, or delivery. In simulation, Hatori et al.~\cite{hhatori} flagged 21\% of test instructions as ambiguous. Substituting a second annotation for a user reply raised top-choice accuracy from 88.0\% to 92.7\%. Their robot study recorded 44 questions in 97 trials (Fig.~\ref{fig:phy-questions}(a)). Estimating how many additional deliveries these questions enabled would require matched trials without clarification.

KnowNo~\cite{skknowno} uses conformal prediction to calibrate sets of candidate actions and can request help when several choices remain. Because each action constrains the next, calibration covers entire sequences. The coverage analysis assumes independent, identically distributed calibration and test scenarios. With simulated food preferences, KnowNo and tuned Simple Set both achieved 76\% planning success (Fig.~\ref{fig:phy-questions}(b)). They required help on 58\% and 72\% of steps and achieved 74\% and 72\% task success, respectively. Even at the lower rate of assistance per step, 46 of 50 KnowNo trials required intervention. For staffing, the fraction of assisted steps indicates workload, whereas the fraction of orders requiring any help indicates how often an operator must be available. Intervention duration and concurrency also matter.

Shared control offers another way to act while the goal remains uncertain. Dragan and Srinivasa~\cite{cmBlend} arbitrate between human and robot policies. Javdani et al.~\cite{cmJava} instead evaluate assistance over a distribution of possible goals. In their grasping and feeding studies, users completed tasks faster and supplied less joystick input than with a predict-then-act baseline, yet a clear preference emerged only for feeding.

The distinction between performance and preference bears on delegation. Lee and See~\cite{cmTrust} examine when reliance on automation matches its capabilities. In a meta-analysis, Hancock et al.~\cite{cmHancock} identified robot performance and attributes as major contributors to trust. A supervisor who delegates route following may retain the right to choose a destination. For A17, the carrier can move along the segment common to two routes while awaiting approval. Beyond the last feasible diversion, a formally retained choice may be impossible to exercise. A useful measure of supervisory control is the time remaining for the supervisor to select either destination without violating the delivery terms.

\subsection{Skill Selection Under Downstream Constraints}

\begin{figure*}[!t]\centering
\includegraphics[width=0.9316\linewidth]{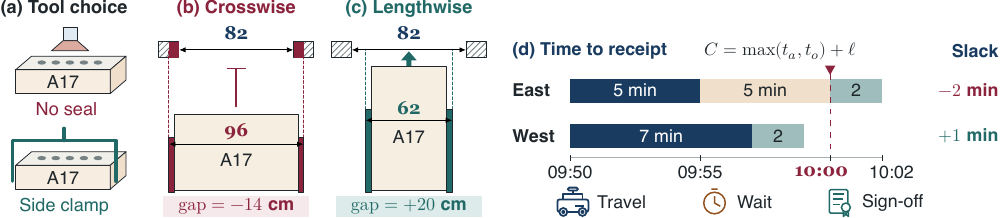}
\caption{Grasp selection and delivery. (a) The clamp adds 4~cm on each side of a perforated $54\times88$~cm tote. (b) and (c) Clearance is 82~cm minus loaded width for a narrower base traveling straight without rotation or regrasping. (d) East opens at the 10:00 deadline. Sign-off starts at the later of arrival $t_a$ and opening $t_o$ and takes $\ell=2$~min. Slack is the time remaining at completion $C$. The longer trip to West leaves one minute to spare.}\label{fig:grasp}
\end{figure*}

A grasp that succeeds locally can preclude the next operation. In Fig.~\ref{fig:grasp}(a)--(c), a perforated lid prevents a suction seal. Two side grasps can lift A17, but only one allows passage through the aisle. A planner that knows the loaded width can reject the other grasp before lifting. Both routes in Fig.~\ref{fig:grasp}(d) reach a station, but the opening time determines whether the receiver can sign for the load by the deadline (Section~\ref{sec:time}).

How early a planner can detect such conflicts depends on how it represents a skill. An \emph{option} specifies an initiation set, a policy, and a termination rule~\cite{skoption}. SkiROS2 checks skill conditions against a shared semantic representation of the environment~\cite{skskiros}, a function that requires no prediction of future observations. Where the grasp itself determines which paths remain feasible, integrated task and motion planning~\cite{cmTamp} searches over both choices jointly. PDDLStream~\cite{skpddl} does so with continuous samplers embedded in symbolic search. A fixture on a fixed product line could enforce orientation at lower planning cost, at the expense of accepting a narrower range of loads.

For open-vocabulary instructions, SayCan~\cite{sksaycan} weights a language model's assessment of skill relevance by an estimate of value in the current state. Adding the value function raised planning success from 67\% to 84\% on 101 instructions in the training environment. In an office kitchen, the full system achieved 81\% planning success and 60\% execution success. The first comparison varies the skill selection rule. The kitchen results quantify the gap between two stages at one site. For service selection, the latter gap indicates how much a comparison based solely on plans could overstate the fraction of orders executed successfully in that setting.

When a learned policy selects a grasp without exposing a plan, the provider can still test the resulting physical state. RT-1 predicts discretized actions from images and instructions~\cite{cmRTone}, whereas RT-2 encodes actions as tokens for joint training on Web and robot data~\cite{rttwo}. Providers can adapt OpenVLA's pretrained vision--language--action (VLA) model using demonstrations from a new site~\cite{cmOpenVLA}. Across these implementations, measuring the loaded width offers a common test of aisle clearance.

A further distinction concerns the interval over which a new observation can change the motion. Action Chunking with Transformers (ACT) learns from demonstrations on the low-cost, open-source ALOHA platform for bimanual teleoperation and can combine overlapping predictions at each step~\cite{cmAct}. Diffusion Policy predicts a sequence and executes a prefix before replanning~\cite{cmDiff}. Chi et al. found that an execution horizon of eight steps worked best on most of the tasks they tested. The duration of a step, however, depends on the platform.

Black et al.~\cite{cmPiZero} found that combining overlapping predictions degraded the performance of $\pi_0$, which generates actions by flow matching. They chose open-loop execution between updates. Their 20-Hz platforms executed 16 actions per update, whereas their 50-Hz platforms executed 25. The longer sequence thus occupied less time (0.5 versus 0.8~s). For a controller that learns of a newly occupied receiving bay only at the next update, the interval in seconds determines how long the change can go undetected. A local monitor with an independent stop command could respond sooner. Two controllers that reach identical poses in undisturbed trials may therefore differ in how late they can accommodate a change.

For the delegated trip in Fig.~\ref{fig:handoff}, a supervisor's instruction may arrive before the last feasible diversion and still take effect too late. The relevant time is the first control update that can incorporate the instruction. Comparing that update with the last diversion separates a delay in human authorization from a delay imposed by the execution policy.

\begin{table*}[!t]\centering\gridfont
\caption{Physical Constraints in Action Selection and Checks at Handoff}\label{tab:grounding}
\begin{tabularx}{\textwidth}{@{}P{3.05cm}P{3.36cm}YY@{}}\toprule
Approach & Output available to the next stage & How the world constrains the choice & Proposed check at handoff\\\midrule
SkiROS2~\cite{skskiros} & Skill with bound parameters & Shared facts support checks on skill conditions. & Has availability changed since binding?\\
PDDLStream~\cite{skpddl} & Plan with continuous parameters & Samplers supply grasps and paths. & Does the planned pose still hold?\\
SayCan~\cite{sksaycan} & Next skill in a repertoire & A value estimate weights the language proposal. & Is the substitute authorized?\\
Code as Policies~\cite{cap} & Executable control program & The program can call perception routines. & Does stopping establish receipt?\\
VoxPoser~\cite{vox} & Spatial value maps & The planner searches under spatial constraints. & Is the approach still clear?\\
RT-2~\cite{rttwo} & Actions encoded as tokens & Images and instructions condition predictions. & Who took possession after release?\\
KnowNo~\cite{skknowno} & Set of plausible choices & Calibration guides requests for assistance. & Can the respondent amend the order?\\
Inner Monologue~\cite{skinner} & Revised plan & Feedback describes action success or progress. & Have earlier effects persisted?\\\bottomrule
\end{tabularx}
\end{table*}

A program generated by Code as Policies~\cite{cap} could query bay occupancy through a function call, whereas VoxPoser~\cite{vox} could represent occupancy as a spatial cost (Table~\ref{tab:grounding}). For either implementation, an independent check of who took possession would test the same delivery condition. Progress scores measure a different aspect of performance. Black et al.~\cite{skpi} evaluated $\pi_{0.5}$ in unfamiliar homes by averaging progress over ten trials per task and environment. Moving some dishes to the sink earns partial credit even when the order to clear the counter remains unfulfilled.

\subsection{Feedback on Actions and Their Cumulative Effects}

\begin{figure}[!t]\centering
\includegraphics[width=0.89\linewidth]{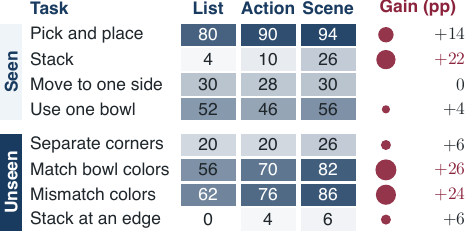}
\caption{Inner Monologue~\cite[Table I]{skinner}. Each cell reports success (\%) in 50 simulated episodes with noise. The planner receives an object list alone or with feedback on the latest action or scene progress. Darker cells indicate higher success. Dot area represents the gain from scene feedback over the list alone.}\label{fig:phy-feedback}
\end{figure}

Feedback about the latest action can miss damage to an earlier result. Placing the final block correctly may dislodge another block from the tower. In the simulated tabletop experiments of Inner Monologue~\cite{skinner}, the authors perturbed observations and actions and used scripts to supplement a planner's object list with reports of action success or scene progress (Fig.~\ref{fig:phy-feedback}).

For matching blocks to bowls, adding scene feedback raised success from 56\% to 82\%. For stacking at a specified corner or side, the planner succeeded in only three of 50 episodes even with that feedback. The gain on a physical system depends on whether it can acquire the information supplied by the scripts while leaving time to correct the scene.

For the A17 handoff, the supplier could agree to a narrow range of poses (Layer~I), or the receiver could accept a wider range if there is time to inspect and turn the tote (Layer~II). Moving inspection to a remote processor (Layer~III) could eliminate the latter option. A comparison of these alternatives turns on which states the receiver can distinguish from the signals available before pickup.

\subsection{Multimodal Perception at Handoff}\label{sec:multimodal}
Multimodal perception and cross-modal learning~\cite{mmSurvey} differ in where additional information enters a service. One modality can supervise training, supply a measurement during execution, or provide a record for a successor. These roles imply different substitution rules. Another sensor may supply a location estimate of the required accuracy, whereas only a specified camera can supply an image whose source forms part of the agreement.

\begin{figure*}[!t]\centering
\includegraphics[width=0.918\linewidth]{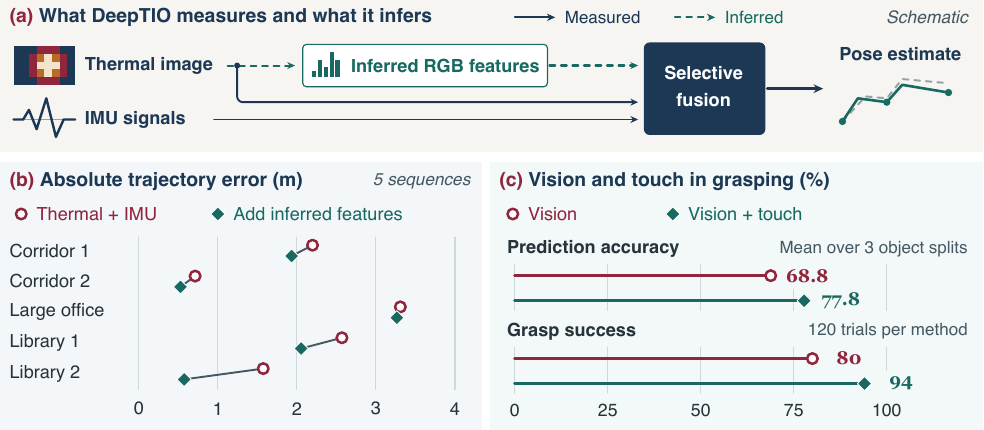}
\caption{(a) DeepTIO infers RGB features from thermal images. (b) Lines connect the two error estimates for each of five handheld sequences~\cite[Tables II and III]{mmThermal}. The office and both library sequences had timing offsets. (c) Markers show mean prediction accuracy over three object splits and grasp success in a separate physical test with 12 objects and ten trials per object per method~\cite[Tables 1 and 2]{mmTouch}.}\label{fig:modal}
\end{figure*}

In DeepTIO~\cite{mmThermal}, a red, green, and blue (RGB) camera supplies training targets. During operation, the network infers RGB features from thermal imagery and uses inertial measurement unit (IMU) data to estimate pose (Fig.~\ref{fig:modal}(a)). Of 19 handheld sequences in five buildings, 13 served for training and six for testing. Against the VINS-Mono reference, adding inferred features reduced absolute trajectory error from 0.7122 to 0.5267~m in Corridor~2 and from 3.3088 to 3.2648~m in the large office. The office and both library sequences had sensor offsets of about 1--2~s. Both office estimates exhibited scale error. The separate smoke comparison used scale adjustment and qualitative assessment in the absence of ground truth.

The information available to the receiver depends on what the supplier transmits. Let $H$ be a sensor history and $g(H)$ a feature extracted by a fixed deterministic model. An estimator with limited computing resources may benefit from the learned representation. For an observer with access to $H$, two physical histories that produce the same $H$ also yield the same $g(H)$. In particular, an inferred RGB feature supplies no independent exposure. Now suppose a remote receiver holds only a compressed record $z$. Even when two candidate histories give the same $z$, they can yield different values of $g(H)$. Transmitting the feature can then distinguish alternatives that require different actions. Section~\ref{sec:compute} examines which distinctions survive the choice of a communication interface.

By comparison, Calandra et al.~\cite{mmTouch} obtained new measurements from fingertip sensors at contact. Adding touch to vision raised grasp prediction accuracy from 68.8\% to 77.8\%. After retraining, the corresponding physical grasp success rates on new objects were 80\% and 94\% (Fig.~\ref{fig:modal}(c)). A single lift could follow several contacts. The time spent testing and rejecting candidate grasps thus enters the cost of exploiting touch under a deadline.

The benefit of an additional sensor also depends on how the estimator combines signals. In indoor mobile robot tests, milliEgo~\cite{mmRadar} reported a mean 3-D absolute trajectory error of 0.814~m with radar and inertial sensing. Adding a camera lowered the error to 0.702~m with mixed attention but raised it to 0.862~m without attention. Image quality can in turn change the relative performance of fusion methods. On EuRoC flight data, Chen et al.~\cite[Table~3]{mmVIO} reported mean absolute errors in relative translation of 7.65 and 8.48~mm for direct and soft fusion. Artificial image degradation reversed the ordering, with respective errors of 18.1 and 17.0~mm.

Lee et al.~\cite{mmFilter} learn to weight sensor estimates in a recursive filter. Skand et al.~\cite{mmMask} train with masked channels and inform the deployed policy which inputs are missing. For a broker comparing sensing services, the relevant interface therefore includes the time reference, calibration, and indication of missing samples. A missing reading, an undetected timing offset, and a valid reading of zero contact force can call for three different responses from a receiver preparing to release its grip.

\subsection{Physical Feedback and Predictive World Models}\label{sec:modelupdate}
In a service that permits active sensing, the provider can choose which measurement to acquire. Spatial registration relates a candidate observation to the load, the receiving tool, and the work site. An action-conditioned world model predicts the observations or effects that a permitted move could produce in this frame. The provider can use these predictions to select a move, then update the state from what the robot actually did and observed.

The distinction between accurate prediction and useful intervention is apparent in tactile prediction. Mandil and Ghalamzan-E~\cite[Table~3]{wmSpots} varied friction at different points on the contact surface of one 1.1-kg object. Their edge cases covered 550 pushes at unseen friction locations and 50 at seen locations. At step $i+5$, the SPOTS predictor's pixelwise mean absolute error was $0.0113\pm0.000549$ with live touch and $0.0131\pm0.000685$ with substitute no-contact readings (reported 95\% confidence intervals). To relate this improvement to pickup, the receiver would need the error in the predicted position relative to the boundary of its reach.

\begin{figure*}[!t]\centering
\includegraphics[width=0.918\linewidth]{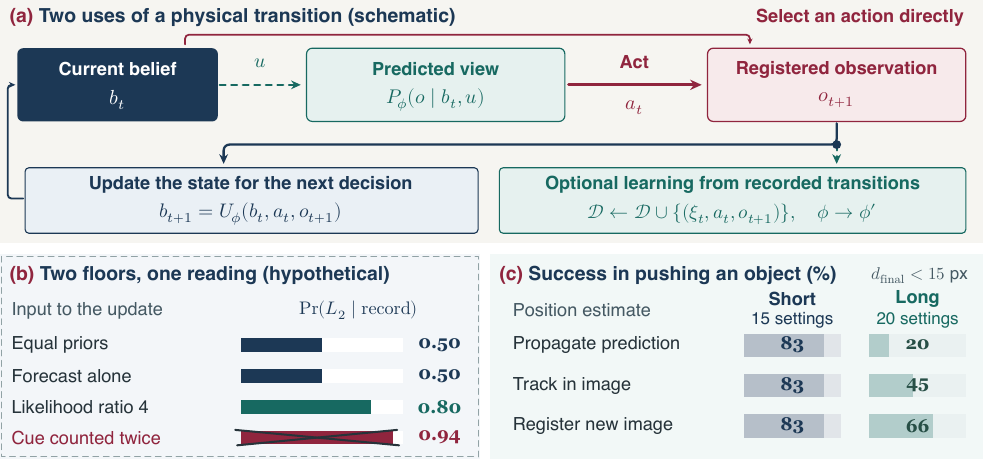}
\caption{Physical feedback in a predictive service. (a) The next decision can use a corrected state with fixed parameters. A separate learner may use accumulated transitions in $\mathcal D$. (b) A hypothetical observation with likelihood ratio four changes equal odds to four to one. Counting a deterministic copy as independent would give the crossed-out value. (c) Success rates reported by Ebert et al.~\cite[Table~1]{wmRetry} for 15 short and 20 long configurations. Configuration counts do not establish the number of independent trials. The criterion was a final distance of less than 15 pixels from the target in a $48\times64$ image.}\label{fig:correction}
\end{figure*}

\emph{State correction.} World models learn how the environment evolves under different actions~\cite{wmHa,wmSurvey}. A scene graph can encode spatial relations, and a digital twin can maintain a representation of a specific asset~\cite{frHydra,twin}. For view selection, let $b_t$ summarize the provider's information $\xi_t$ as a belief about the state~\cite{cmPomdp}. A predictor with parameters $\phi$ supplies $P_\phi(o\mid b_t,u)$ for each candidate move $u$. The measured or estimated displacement $a_t$ after execution and the registered observation $o_{t+1}$ enter the update in Fig.~\ref{fig:correction}(a),
\begin{equation}
 b_{t+1}=U_\phi(b_t,a_t,o_{t+1}) .\label{eq:beliefupdate}
\end{equation}
When the commanded and realized motions may differ, $U_\phi$ can retain uncertainty in $a_t$. Given only a command, the update can average over possible motions, including slippage, according to a motion model. PlaNet~\cite{wmPlanet} uses a latent state conditioned on observations to resume planning, whereas Navigation World Models~\cite{frNWM} rank trajectories by comparing predicted views with a goal image. The accuracy of such predictions for thermal imagery in smoke remains untested in these studies.

The effect of feedback can depend on the distance traveled. In Ebert et al.~\cite{wmRetry}, propagating a predicted object position, tracking it in the image, and registering the new image with a learned network all gave 83\% success on short pushes. For longer pushes, success was 20\%, 45\%, and 66\%, respectively (Fig.~\ref{fig:correction}(c)). The value of paying for registration thus depends on the mix of requests.

\emph{Evidence.} Reusing a prediction as evidence can distort the receiver's estimate of uncertainty. In Fig.~\ref{fig:correction}(b), suppose a signal is equally likely to originate on either of two floors and the observed cue is four times as likely given an upstairs source. The posterior probability of the upper floor is $4/5$. Treating a deterministic rendering of that cue as independent evidence would inflate it to $16/17$. Since even distinct sensors can share a registration error, the receiver needs the provenance of the estimates to assess their dependence.

\emph{Parameter and policy updates.} Equation~(\ref{eq:beliefupdate}) allows $\phi$ to remain fixed. GrBAL~\cite{wmAdapt} adapts dynamics parameters locally from recent transitions, starting from a learned prior. In the Dreamer family~\cite{wmDream1,wmDream2,wmDreamV3}, the learned model acts as a simulator for policy training. DayDreamer~\cite{frDream} learns from recorded transitions in $\mathcal D$ alongside physical execution and periodically transfers policy weights to the robot. The record of an action therefore needs to identify which policy was active at that time.

The common action condition in Section~\ref{sec:tests} gives a criterion for the value of an observation. With one grasp remaining, each possible observation must leave a set of poses for which the receiver can execute a common authorized grasp in time. A coarse orientation class can suffice. If one grasp already covers all poses, greater pose accuracy alone cannot improve that guarantee. A record received too late to reorient the tote may still establish how the supplier placed it. Section~\ref{sec:time} examines how to locate that last opportunity to act.

\section{Computing Performance and the Time Available for Action}\label{sec:time}
\begin{figure*}[!t]\centering
\includegraphics[width=0.94\linewidth]{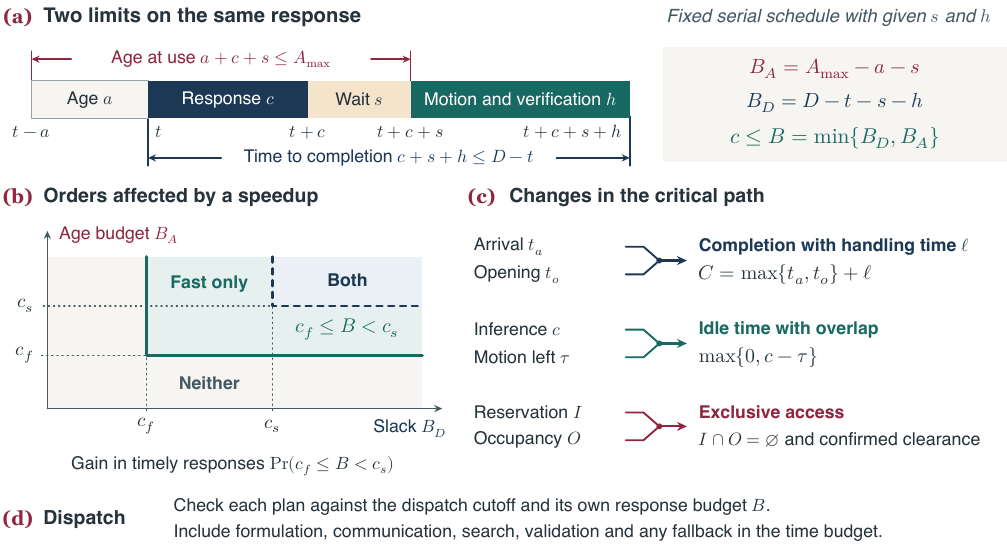}
\caption{Timing analysis for embodied services. (a) Observation age and the delivery deadline impose separate response budgets. (b) For equally usable outputs on a fixed schedule, reducing response time from $c_s$ to $c_f$ makes only the orders in the L-shaped region newly feasible. (c) Resource release, overlap with motion, and exclusive access can change the critical path. (d) A plan can affect dispatch only after validation.}\label{fig:timing}
\end{figure*}

An observation can reach an auditor in time to resolve a claim yet reach the controller too late to change a grasp. The useful response budget for each computation (Layer~II) follows from the last intervention compatible with the agreement (Layer~I). In Fig.~\ref{fig:framework}, the opportunity to move to another viewpoint can expire while there is still time to transmit a report. Figure~\ref{fig:timing} distinguishes the effect of accelerating a computation within a fixed schedule from the effect of changing the schedule itself.

\subsection{Deadlines and Observation Age}
Whereas service composition measures response time from invocation to completion~\cite{sczeng,g12zeng}, networked control also accounts for when samples were taken and which updates failed to arrive~\cite{closed}. Age of information measures the time since generation of the freshest update at a monitor~\cite{aoi}. The planner may be using an older sample if a newer frame is still being processed. Even in processing chains where maximum data age and reaction time coincide~\cite{cpchains}, the delivery deadline must leave time for the physical work that follows the decision.

The difference between freshness and accuracy is especially clear in the sampling literature. Sun et al.~\cite{cpwait} show that immediately generating the next update after each delivery can be suboptimal for average age under variable service times. For remote estimation of a Wiener process, minimizing mean squared error reduces to minimizing average age when sampling times are independent of the signal. A sampler that observes the signal can instead respond to deviations from the last sample~\cite{cpwiener}. A useful age limit for robot perception therefore depends on the process being observed and on how the estimate will be used.

Consider a planner called at time $t$ with a pose estimate already $a$ seconds old. Its response time $c$ includes queuing, communication, computation, and any suspension due to preemption. Let $s$ be the ensuing wait for motion to start and $h$ the duration of motion and subsequent verification. On a fixed serial schedule with a deadline $D$ and an age limit $A_{\max}$ at motion onset, the two tests are
\begin{equation}
 t+c+s+h\leq D,\qquad a+c+s\leq A_{\max}.
 \label{eq:two}
\end{equation}
Rearranging (\ref{eq:two}) gives the response time budget
\begin{equation}
 c\leq B=\min\{D-t-s-h,\;A_{\max}-a-s\}.
 \label{eq:budget}
\end{equation}
For $B\ge0$, $t+B$ is the latest time the planner can return a usable decision. This \emph{last opportunity for intervention} depends on the proposed action. Diverting a load changes the remaining travel time and may change the applicable appointment window. For $B<0$, the current action fails the timing test even with instantaneous computation. A new sample can restore freshness if the delivery deadline allows time to acquire it. A route change can reduce the travel time remaining after the decision.

This calculation assumes that changing $c$ leaves $s$ and $h$ fixed. A release slot, parallel checks, or feedback during motion can change the critical path. If validity matters at contact, the allowance for age also covers travel to contact.

When delays vary across requests, the two constraints in (\ref{eq:two}) have a joint distribution. Congestion on a shared link, for instance, can delay several stages simultaneously. Estimating the 99th percentile of the total delay from paired timestamps preserves this dependence. If only marginal violation probabilities are available and each constraint fails on at most 1\% of requests, at least 98\% meet both by the union bound. If the two failure events coincide, at least 99\% qualify. The corresponding delivery rate also depends on recognition and execution errors among the timely requests.

\begin{figure}[!t]\centering
\includegraphics[width=0.9\linewidth]{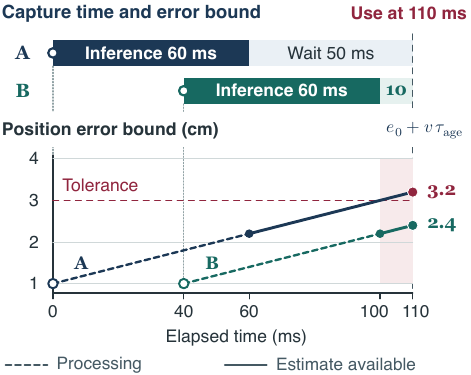}
\caption{In this example, two 60-ms inferences start at capture. A waits 50~ms after inference and B waits 10~ms. At 110~ms, only B guarantees a position error within 3~cm under the assumed motion bound.}\label{fig:window}
\end{figure}

A conservative age limit follows from a motion bound. For a part moving at speed at most $v$ relative to a camera, an uncompensated position estimate with initial error at most $e_0$ has error at most $e_0+v\tau_{\rm age}$ after $\tau_{\rm age}$ seconds. For tolerance $e_{\max}\ge e_0$ and $v>0$, an age of at most $A_{\max}=(e_{\max}-e_0)/v$ suffices. With $e_0=1$~cm, $e_{\max}=3$~cm, and $v=20$~cm/s, this allowance is 100~ms. Figure~\ref{fig:window} holds the inference time and time of use fixed. Delaying capture by 40~ms reduces the age at use from 110 to 70~ms and the error bound from 3.2 to 2.4~cm. The first estimate might still be accurate. Its bound no longer establishes that fact.

Extrapolating a position with a world model leaves the time stamp of the last measurement unchanged. A longer validity interval would need an error bound for the compensated estimate under the applicable motion conditions. If clock uncertainty can understate age by $\delta_t$, the usable allowance shrinks by $\delta_t$. This margin provides a criterion for comparing clock synchronization methods under the wireless delay conditions surveyed by Seliem et al.~\cite{clock}.

\subsection{From Processor Speedup to Service Quality}
\begin{figure}[!t]\centering
\includegraphics[width=0.9\linewidth]{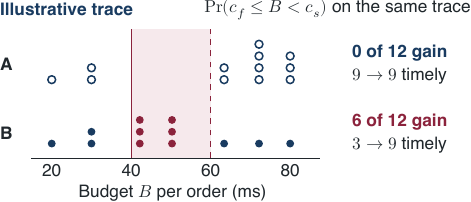}
\caption{Each dot represents one hypothetical order. Reducing response time from 60 to 40~ms benefits only orders with budgets in the shaded interval $[40,60)$~ms. Workload B contains six such orders and workload A contains none.}\label{fig:gain}
\end{figure}

With a fixed schedule and equally usable outputs, shortening the response time from $c_s$ to $c_f<c_s$ makes a request newly feasible precisely when $c_f\le B<c_s$. Both budgets in Fig.~\ref{fig:timing}(b) must reach $c_f$ and at least one must fall short of $c_s$, which gives the shaded region its L shape. The gain in timing coverage over the offered requests is the probability mass $\Pr(c_f\le B<c_s)$ in this region. Figure~\ref{fig:gain} illustrates two workloads with identical speedups and identical final coverage. The gain is zero for the workload with no orders in this interval.

When the change also affects accuracy or dispatch, let $Y_s$ and $Y_f$ indicate successful delivery of the same offered request under the original and accelerated designs, respectively. Hold the acceptance rule fixed. The net change in delivery rate is
\[
 \Pr(Y_f{=}1,Y_s{=}0)-\Pr(Y_f{=}0,Y_s{=}1).
\]
For the timing test alone under the fixed schedule, the second term vanishes. With a change of schedule, an earlier start on one order may delay another. Marginal rates still give the net change. Identifying which orders gained or lost requires joint outcomes under a specified pairing, for example in a simulation with common arrivals and initial states.

For recurring services, coverage alone obscures the sequence of missed deadlines. Under Liu and Layland's periodic task assumptions~\cite{cplliu}, each deadline must be met. An $(m,k)$-firm requirement admits misses provided at least $m$ of every $k$ consecutive requests finish on time~\cite{cpmk}. Weakly hard models can further limit consecutive misses~\cite{cpwh}. Two adjacent misses, for instance, can conceal an excursion that two isolated misses would expose. Maggio et al.~\cite{cpcontrol} relate bounds on consecutive misses to stability, providing a basis for selecting the permitted pattern.

\subsection{Scheduling Access to Shared Facilities}
Reservations can invalidate the fixed-wait assumption. Time saved in transit may reappear in the queue at the destination. When a vehicle arrives at $t_a$, the station opens at $t_o$, and receipt takes $\ell$ minutes, the handoff ends at $C=\max(t_a,t_o)+\ell$. In Fig.~\ref{fig:grasp}(d), the vehicle reaches East two minutes sooner but completes the transfer at West three minutes earlier. Reaching East any earlier would merely extend the wait.

Time saved upstream can also change the response budget of a different order. Suppose two vehicles queue for the same bay, and an earlier release by the first shortens the second vehicle's wait by $\delta$. With $t$, $h$, $a$, and the applicable limits fixed, both terms in (\ref{eq:budget}) for the second vehicle increase by $\delta$. Its response can now meet both constraints even if its processor is unchanged. Estimating this effect requires following the queue under each dispatch rule.

\subsection{Overlapping Policy Inference With Motion}
Execution can hide part of the inference delay when the actuator already has work to do. In Robot Operating System 2 (ROS~2), a deadline can flag missing updates and a lifespan limits how long a sample remains deliverable~\cite{rtQos}. Analysis of callback chains under reservation-based scheduling addresses another source of delay, contention for execution resources~\cite{rtCasini}. Neither measure alone gives the actuator's idle time.

\begin{figure}[!t]\centering
\includegraphics[width=0.9\linewidth]{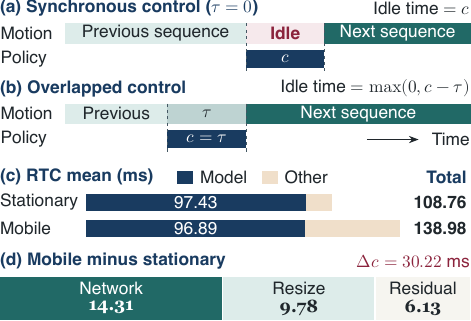}
\caption{(a) Synchronous and (b) overlapped execution for response time $c$ and remaining committed motion $\tau$. (c) Measured mean latency of real-time chunking (RTC)~\cite[Table 2]{rtRTC}. (d) Differences in component means. Model computation ($-0.54$~ms) and other overhead ($+6.67$~ms) account for the residual.}\label{fig:async}
\end{figure}

Suppose a policy computes a new sequence of actions while $\tau$ seconds of motion remain committed. With an instantaneous switch, the actuator waits $\max(0,c-\tau)$ after finishing the committed motion (Fig.~\ref{fig:async}). A frame captured at the start of inference, however, is already $\max(c,\tau)$ seconds old at the switch. Increasing $\tau$ beyond $c$ can therefore increase age with no further reduction in idle time. This distinction matters when the state predicted at the switch diverges from the trajectory the robot actually followed.

Real-time chunking (RTC) conditions the new prediction on actions already committed during inference~\cite{rtRTC}. On an NVIDIA RTX 4090, Black et al. measured 97~ms of model computation with RTC and 76~ms for the underlying $\pi_{0.5}$ policy. Despite this extra work, RTC achieved the highest mean throughput across six bimanual tasks in tests that included added delays of 100 and 200~ms. Throughput here averages the fraction completed per unit of episode time. The metric rewards progress on unfinished assemblies, which a recipient accepting only complete assemblies would count differently.

Implementation details also affect how much motion can cover the delay. Subtracting the stationary system's mean end-to-end latency (108.76~ms) from the mobile system's (138.98~ms) gives 30.22~ms. Of this difference, 14.31~ms comes from the network and 9.78~ms from image resizing, calculated from the component means in~\cite[Table 2]{rtRTC}. The mobile robot used an Intel Next Unit of Computing (NUC) mini PC and the stationary robot a desktop workstation. Both used wired Ethernet to the inference workstation, so this comparison confounds mobility with a change in host hardware.

SmolVLA illustrates how a timing gain can coexist with a loss in task success (Table~\ref{tab:smol}). Shukor et al.~\cite{smol} timed ten pick-and-place trials across five cube positions from motion onset. Asynchronous inference saved 4.05~s on average, and a separate fixed-time test yielded 19 successful transfers versus nine. Across tasks, however, reported success improved for pick and place, held steady for stacking, and fell for sorting.

\begin{table}[!t]\centering\gridfont
\caption{Synchronous and Asynchronous SmolVLA Execution in Separate Timing, Output, and Success Tests~\cite[Fig.~5]{smol}. Differences are in seconds, counts, or percentage points (pp)}\label{tab:smol}
\begin{tabularx}{\columnwidth}{@{}Yrrr@{}}\toprule
Measure & Sync. & Async. & Change\\\midrule
Pick and place, mean time (s) & 13.75 & 9.70 & $-4.05$ s\\
Cubes placed successfully, fixed time & 9 & 19 & $+10$\\\midrule
Pick and place, success (\%) & 75 & 80 & $+5$ pp\\
Stacking, success (\%) & 90 & 90 & $0$ pp\\
Sorting, success (\%) & 70 & 50 & $-20$ pp\\\bottomrule
\end{tabularx}
\end{table}

For an illustrative order mix with shares $w_p$ for pick and place, $w_s$ for sorting, and $1-w_p-w_s$ for stacking, weighting the reported differences gives the change in success fraction per attempt
\begin{equation}
 \Delta_{\mathrm{async}}=0.05w_p-0.20w_s.\label{eq:smol}
\end{equation}
At these point estimates the gain on four pick-and-place attempts offsets the loss on one sorting attempt. Thus, two service providers using the same model can reach opposite conclusions about asynchronous execution solely because their request mixes differ. The settings were tuned for pick and place and reused across tasks. Retuning could shift this threshold. For a commitment measured in completed orders per shift, the appropriate weights also depend on task durations, retries, and the resulting queues. Section~\ref{sec:outlook} examines the conditions under which directional success rates can be reused when demand changes.

\subsection{Rescheduling Under Physical Interdependence}
\begin{figure*}[!t]\centering
\includegraphics[width=0.93\linewidth]{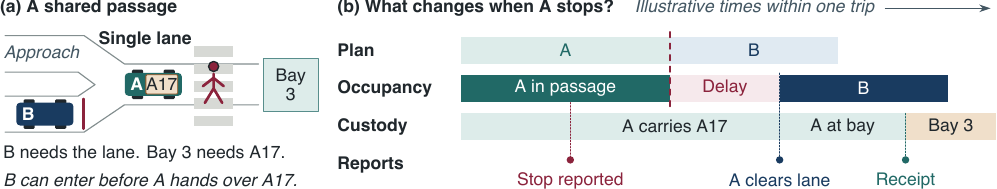}
\caption{Occupancy and custody. (a) Vehicle A yields to a pedestrian. (b) B waits beyond the planned release of the lane (dashed line) and may enter once A leaves, even though A still carries A17.}\label{fig:lane}
\end{figure*}

In a fleet, the event that permits one robot to proceed may have little to do with completion of another robot's order. When vehicle A yields to a pedestrian in Fig.~\ref{fig:lane}, a report alerts B to the delay, departure releases the lane, and a later handoff transfers custody of A17. These three dependencies have different consequences. Entering on schedule risks a conflict, but waiting for the receipt leaves a clear lane idle.

Warehouse systems illustrate how the choice of event affects scalability. Kiva coordinates mobile storage pods and workstations~\cite{kiva}. Ma et al.~\cite{cplife} incorporate motion constraints into online pickup and delivery planning. With rolling-horizon collision resolution, Li et al.~\cite{rtRHCR} simulated up to 1,000 agents with successive goals. The planner resolves conflicts within a finite window and executes a prefix of the plan before replanning. Hönig et al.~\cite{cprobust} address delays during execution by recording dependencies among actions. The methods address complementary sources of delay. Looking farther ahead can anticipate a queue, while tracking actual clearance allows traffic in unrelated aisles to continue after an unexpected stop.

For an exclusive lane, a dispatcher can check that the proposed reservation $I$ avoids the revised occupied intervals $O$ by testing $I\cap O=\varnothing$. A separate observation establishes clearance at entry. Open-RMF interfaces illustrate how different fleets coordinate tasks and share resources~\cite{rtRMF}. The cost of changing a schedule can extend to people already waiting at the destination. Wu et al.~\cite{orWu} quantify disruption through changes in job sequences and start times. Joint scheduling of people and devices~\cite{rtHe} and field observations of hospital staff recovering mobile robots~\cite{rtHospital} place a further limit on substitution. A feasible route for a replacement can still waste an appointment if nobody is available to receive the load.

\subsection{Solver Comparisons at the Dispatch Deadline}
An anytime search can produce a feasible solution early and improve it as time permits~\cite{cpany}. At dispatch, only plans validated in time to complete the remaining work are eligible for comparison. The formulation, stopping rule, and validation cost all influence which plan is available.

At a BASF laboratory, a robot carries samples from a rack to machines and picks them up immediately after processing. To minimize the sum of return times, Leib et al.~\cite{orLeib} compared two integer programs with a penalty formulation submitted to a hybrid cloud service using a D-Wave Advantage 4.1 annealer. Across 161 smaller instances, Gurobi's sequence formulation matched or improved on the hybrid service's final objective in under one second in the first four groups and under ten seconds in the remaining five. The hybrid service returned in 50--100~s, yet often reached comparable quality sooner than the time-indexed formulation for six or more samples~\cite[Fig.~5]{orLeib}.

The relative performance of the hybrid service therefore depends on the classical formulation. The timing conventions also differed. The study measured time to a target objective for Gurobi and time to a returned solution for the hybrid service, excluding model construction in both cases. Some penalized solutions were infeasible, and the service reported aggregate timings for the hybrid computation. A dispatch comparison would include model construction, communication, validation, and fallback within the same budget.

A dispatch cutoff gives the solver an outer time limit. Each candidate also has its own response budget in (\ref{eq:budget}). Suppose the latest dispatch is at 5~s, fulfillment is due at 10~s, and two plans pass validation at 4~s. With no further waiting, plans requiring 8 and 3~s of work would finish at 12 and 7~s, respectively. Only the latter remains feasible. A comparison should retain the best qualifying plan at each decision, record the fallback if none qualifies, and follow the effects of each dispatch on later orders. A reduction in solution time can then be credited to the orders for which it preserved an executable choice.

\section{Deployment on Heterogeneous Computing Platforms}\label{sec:compute}

\begin{figure*}[!t]\centering
\includegraphics[width=0.94\linewidth]{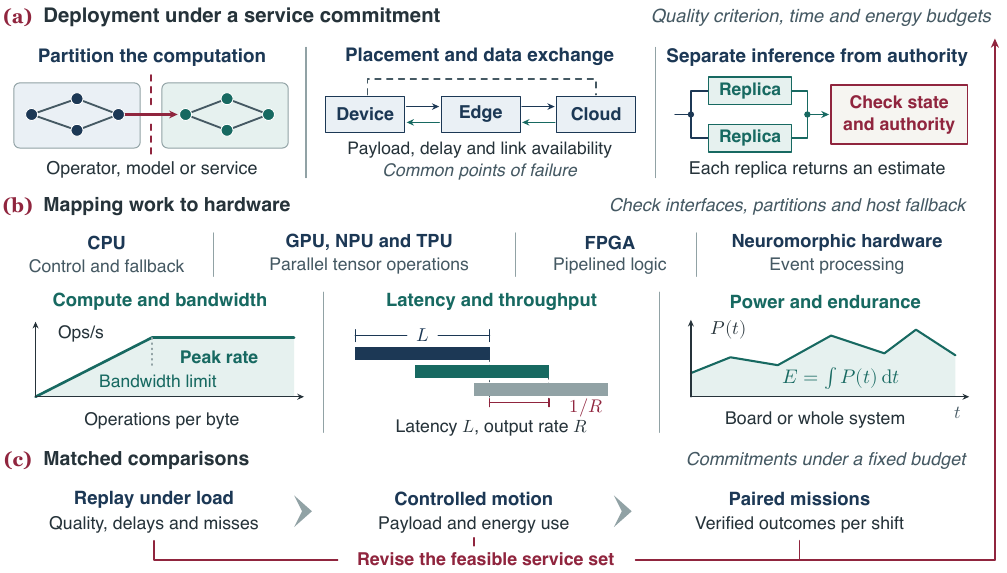}
\caption{Deployment on heterogeneous platforms. (a) The partition determines what crosses a link. Replicating inference leaves the authority to act a separate decision. (b) The schematics distinguish compute and bandwidth limits, request latency $L$ and mean output spacing $1/R$ in steady operation, and energy measured at different system boundaries. (c) Matched comparisons inform which commitments a deployment can support.}\label{fig:deployment}
\end{figure*}

An inspection service may need a blur estimate while the camera can still take another exposure, a reading by the end of a shift, and the original image for a subsequent audit. The same observation then has three uses with different deadlines. The agreement (Layer~I) assigns those uses to participants, the timing and energy constraints (Layer~II) limit the available schedules, and the choice of platform and communication interface (Layer~III) determines which schedules are feasible (Fig.~\ref{fig:deployment}). Local rejection of a blurred image can preserve the option to retake it while a server is processing earlier images.

Table~\ref{tab:expansion} distinguishes three consequences of changing the deployment. A new schedule can make another deadline feasible, a permanent payload can cost the vehicle an existing route, and an undocumented interface can leave the fate of an earlier guarantee unknown. To distinguish these cases one needs to follow the complete path from acquisition to use, including any data the recipient will need to retrieve later.

Even a timely reply can refer to a state that has since changed. In the location service of Fig.~\ref{fig:framework}, an edge server ranks candidate views using $b_t$ while the robot updates its belief from new observations. If the server includes the initial pose, timestamp, and map revision in its reply, the robot can check the prediction against its measured motion. It can then discard an obsolete ranking while retaining the local observation.

\subsection{Computation and Communication Across Sites}
The consequences of a network outage depend on what a robot shares and when it needs the result. Hu et al.~\cite{cpcloud} distinguish cooperation among robots from computation delegated to infrastructure. RoboEarth enabled robots to represent and reuse knowledge~\cite{cprob}, whereas Rapyuta provided isolated computing environments that could communicate with one another~\cite{rtRapyuta}. An outage during a grasp may interrupt a request for a pose estimate while leaving a map downloaded before the shift available. Even when providers optimize redundant placement across demand scenarios, as in the edge service chains of Zhao et al.~\cite{zhaoplacement}, dispatchers still need to determine which replicas can respond in time.

The choice of partition determines both the volume of traffic and the frequency of remote calls. Neurosurgeon partitions a neural network at a layer boundary~\cite{neurosurgeon}. A layer that is inexpensive to execute locally may enlarge the tensor sent to the server. Distributed deep neural networks can make an early local prediction and invoke remote layers selectively~\cite{cpdd}, trading communication savings against the risk of errors on locally resolved inputs. FogROS2 instead places an entire ROS~2 node remotely and lets the integrator choose the message encoding~\cite{rtFog}. Model size alone therefore reveals little about the cost of transmitting activations, images, or requests for remote verification.

\begin{figure}[!t]\centering
\includegraphics[width=0.92\linewidth]{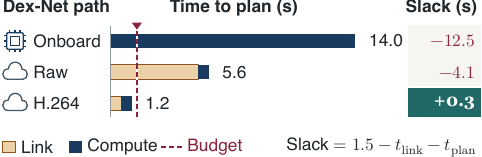}
\caption{Dex-Net grasp planning with FogROS2~\cite[Table III]{rtFog}. Mean times over ten trials exclude arm motion. Subtracting each mean from a hypothetical 1.5-s budget gives the slack shown at right.}\label{fig:comp-fog}
\end{figure}

The Dex-Net measurements in Fig.~\ref{fig:comp-fog} quantify the effect of encoding. An Intel NUC with two cores enabled communicated over a 10-Mb/s link with a cloud server equipped with an NVIDIA T4 GPU. H.264 reduced mean communication time from 5.0 to 0.6~s, with a further 0.6~s for remote planning~\cite[Table III]{rtFog}. Suppose a fixture holds a part stationary for 2~s and the arm needs 0.5~s to initiate motion. The resulting 1.5-s budget accommodates both the 1.2-s mean for H.264 and the separately reported 1.3-s mean for compressed images. Estimating the probability of a timely grasp requires trial-level delays and evidence that the encoding preserves the features needed for grasping.

\begin{figure*}[!t]\centering
\includegraphics[width=0.93\linewidth]{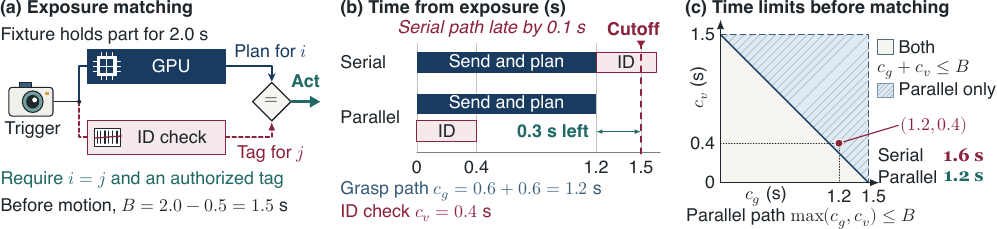}
\caption{Parallel verification. (a) A fixture holding one part permits matching by exposure identifier ($i=j$). (b) The example combines rounded FogROS2 measurements~\cite[Table~III]{rtFog} with a hypothetical local check. (c) Hatching shows the additional feasible region when matching and dispatch take negligible time. At the marked point their combined allowance is 0.3~s.}\label{fig:parallel}
\end{figure*}

A requirement to check the serial number changes which schedules meet the budget (Fig.~\ref{fig:parallel} and Table~\ref{tab:coupled}). Let $c_g$ include the transfer and grasp planning, and let $c_v$ denote the time to verify identity. With negligible matching and dispatch overhead, serial execution requires $c_g+c_v\le B$. A 0.4-s check following the H.264 transfer and planning would bring the total to 1.6~s. If image capture triggers both operations and neither slows the other, the time available for matching and dispatch is $B-\max(c_g,c_v)$.

At the reported mean of 1.2~s, parallel execution leaves 0.3~s for matching and dispatch. With one part per exposure, the exposure identifier can link its serial number to the grasp plan. When two parts share the field of view, successful matching also requires the correspondence between each tag and the part bearing it.

The fraction of requests that benefit depends on the distribution of $c_g$. If both schedules return equally usable results and matching and dispatch take negligible time, serial execution meets the 1.5-s budget for $c_g\le1.1$~s and parallel execution for $c_g\le1.5$~s. Thus, the increase in timing coverage is $\Pr(1.1<c_g\le1.5)$, with $c_g$ in seconds. Consider two hypothetical workloads with the same mean of 1.2~s. With constant $c_g=1.2$, every request gains eligibility. With equal shares at 0.8 and 1.6~s, neither group changes status. The means in Fig.~\ref{fig:comp-fog} are consistent with both outcomes. Measuring the gain requires timestamps for individual requests and an association check on the corresponding plans and identities.

\begin{table}[!t]\centering
\caption{Illustrative Selection Under a 1.5-s Budget Using Rounded FogROS2 Times~\cite{rtFog} and a Hypothetical Identity Check}\label{tab:coupled}
\gridfont
\begin{tabularx}{\columnwidth}{@{}Y P{1.33cm} P{2.52cm}@{}}\toprule
Execution choice & Time (s) & Decision\\\midrule
Raw image, then check & 6.0 & Too late\\
H.264, no check & 1.2 & Identity missing\\
H.264, then check & 1.6 & Too late\\
H.264, parallel check & 1.2 & Candidate if records match\\\bottomrule
\end{tabularx}\par\smallskip\RaggedRight All times include transmission and grasp planning. With H.264 these take 0.6~s each. The separate identity check takes 0.4~s.
\end{table}

\begin{figure}[!t]\centering
\includegraphics[width=0.92\linewidth]{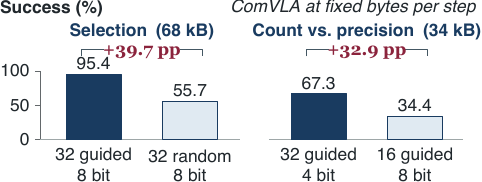}
\caption{ComVLA on four simulated LIBERO suites, ten tasks per suite and 50 episodes per task~\cite[Tables I and IV]{compVLA}. At 68~kB the selection rule varies. At 34~kB both token count and precision vary. Differences are in percentage points (pp).}\label{fig:comp-token}
\end{figure}

A communication interface can change the records available to a receiver even at a fixed payload size. ComVLA~\cite{compVLA} selects visual tokens according to the instruction for remote VLA inference. Across four simulated suites of the LIBERO lifelong robot learning benchmark~\cite{vfLibero}, instruction-based selection had its largest advantage over random selection at 68~kB per step, with mean success rates of 95.4\% and 55.7\%, respectively (Fig.~\ref{fig:comp-token}). At 102, 136, and 272~kB, the advantage narrowed to 11.1, 4.5, and 0.8 percentage points. At 34~kB, selecting 16 tokens by instruction yielded 34.4\% success, 26.7 percentage points above random selection. At the same payload, 32 selected tokens at half the precision yielded 67.3\%, a gain of 32.9 points over the 16-token configuration. The 68-kB comparison isolates the selection rule. The latter 34-kB comparison varies both precision and token count. The study modeled communication constraints and measured inference time separately from transmission.

The distinction in Section~\ref{sec:multimodal} applies in both directions. DeepTIO~\cite{mmThermal} derives additional features from the same observations, while a split deployment selects which features to retain for a remote user. Suppose two parts differ only in their serial numbers and admit the same grasp. If selection preserves the grasp geometry but maps their identifiers to the same record, a remote controller can choose the grasp while an auditor with that record alone cannot identify the part. A provider could retain a registered image locally and transmit it on demand. This option introduces a storage requirement and a separate deadline for retrieval.

Even lossless transmission can leave the recipient unable to interpret a measurement. In the decentralized service-oriented architecture of Siefke et al.~\cite{siefke}, robots share sensor data at runtime. A receiver that transforms a point cloud using the moving sensor's current pose in place of its pose at acquisition may assign the points to the wrong location. The required registration accuracy depends on the downstream operation. An error small enough to preserve a floor assignment may exceed a gripper's tolerance.

\subsection{Replicated Inference and Authority to Act}
Replication reduces exposure to slow servers. A hedged request limits additional load by delaying the second copy~\cite{cptail}. FogROS2-FT replicates a stateless request across servers and accepts the first response~\cite{rtFT}. In one demonstration, two cloud instances estimated the pose of a tagged object from images captured on a UR10e arm. An edge computer used MoveIt~2 to plan and execute the motion. When one instance terminated, the other continued to supply estimates, although both depended on the same camera and access link.

For a stateless pose query, the first valid response can end the wait. For a repeated lift request, the first execution may already have changed the physical state. After a communication failure, the controller at the fixture may need an independent observation of the part and evidence of custody before admitting another lift. In that case replication reduces the delay to a pose estimate while leaving the time to authorize recovery unchanged. The relevant recovery metric is the time until a designated participant can resume the operation under (\ref{eq:authority}).

\subsection{Portability Across Execution Platforms}
The ability to run the same program on a replacement processor establishes only one condition for service migration. The inspection example also requires the new interface to preserve sample identity and timing, and the system under load to meet the deadline for a retake.

These conditions involve several interfaces. The optional exact-width integer types in C99 specify sample width~\cite{hxC}, while the device interface determines byte order. Reusing RISC-V binaries requires compatible instruction extensions and an application binary interface that preserves conventions such as the passing of floating-point arguments~\cite{hxISA,hxABI}. High-level synthesis for a field-programmable gate array (FPGA) accepts a subset of C or C++~\cite{hxHLS}. A bounded camera line buffer maps readily to hardware, whereas unbounded allocation may require redesign.

On a neural processing unit (NPU), data movement can limit the arithmetic capacity available to an application. In production workloads on a first-generation data-center tensor processing unit (TPU), memory bandwidth and response deadlines constrained utilization of a matrix unit rated at 92 trillion int8 operations per second~\cite{hxTPU}. Two accelerator designs illustrate how the workload shapes the remedy. Eyeriss reused weights, activations, and partial sums within the accelerator~\cite{eyeriss}. Navion used compression and sparsity to reduce on-chip storage for visual--inertial odometry~\cite{cpnav}. An integrator still needs to measure the traffic crossing the host interface under the intended workload.

Even a small model update can shift much of the computation to the host. Under the documented single-partition rule of Coral's Edge TPU compiler, the CPU executes the first unsupported operation and all subsequent operations, including those the accelerator could execute individually~\cite{hxCoral}. A change near the input can thus affect most of the network. The partition report identifies the new execution path, whose response time under load can then be tested against (\ref{eq:budget}).

\subsection{Limits on Action Generation at the Edge}
Local inference eliminates a network round trip, yet the cost of generating actions still depends on memory traffic and the execution environment. Vishwanathan et al.~\cite{nxMolmo} attribute up to 75\% of MolmoAct-7B step latency to autoregressive generation, including reasoning. In VLA-HWBench~\cite{nxBench}, compiling SmolVLA reversed the ordering of two platforms by median latency (Table~\ref{tab:nxplatform}). These timings include host preprocessing and transfer, both of which consume part of the response budget in (\ref{eq:budget}).

\begin{table*}[!t]\centering\gridfont
\caption{Recent Edge Measurements and the Decisions They Inform}\label{tab:nxplatform}
\begin{tabularx}{\linewidth}{@{}P{3.15cm}Y Y Y@{}}\toprule
Platforms & Workload and boundary & Reported result & Implication for deployment\\\midrule
Jetson AGX Orin and Jetson AGX Thor~\cite[Fig.~2 and Table~1]{nxMolmo} &
MolmoAct-7B characterization, from visual encoding through the action transformer &
Thor delivered a $1.4\times$ speedup despite a $5\times$ ratio of peak BF16 throughput. &
Profile generation separately before allocating more arithmetic capacity.\\
Jetson AGX Thor and Ryzen AI Max+ PRO 395~\cite[Table~12]{nxBench} &
SmolVLA, calls from host observation to action chunk on one LIBERO-10 observation &
Median latencies in platform order were 191 and 140~ms in eager mode, then 66.4 and 109~ms with the reduce-overhead compiler mode. &
Compare the deployed binaries and check action quality over new observations.\\
Raspberry Pi~5 with Hailo-8~\cite[Sec.~5]{nxHailo} &
Recorded 1080p30 video, batch one, MobileNetV2 backbone, CSV-only output &
LinkNet processed 49.30 pipeline frames/s and U-Net 37.95. Recording annotated video reduced throughput with little change in inference time. &
Include the recipient's evidence requirements in the workload.\\
Intel Loihi~2, 2--3 of 8 chips on a Kapoho Point board~\cite[Sec.~4.1 and Table~1]{nxLoihi} &
Recorded events from a plug-insertion pipeline, one on-chip timestep &
The cores took 88~ms per timestep. Mean energy per inference was 78~mJ, including 59~mJ above background. &
Measure acquisition, selection, and insertion separately; the real-arm test used simulated LAVA.\\\bottomrule
\end{tabularx}
\par\smallskip\RaggedRight Each row describes a separate experiment; full conditions are in the cited sources. Table~\ref{tab:nxprotocol} gives the protocol needed for comparison.
\end{table*}

A roofline calculation~\cite{nxRoof} can rule out infeasible placements for a decoder operating at batch size one (Fig.~\ref{fig:deployment}(b)). The operation count divided by peak arithmetic throughput and the minimum transfer volume divided by peak bandwidth each bound kernel latency from below. Even perfect overlap cannot reduce latency below the larger bound. Streaming one billion weights once per token through a hypothetical 100-GB/s interface requires at least 20~ms in BF16, 10~ms in FP8, or 5~ms in packed INT4, excluding scale factors and unpacking. Quantizing weights leaves the attention key--value cache as a separate source of traffic~\cite{nxKV}. The estimate per output changes if weights remain on chip or a single pass produces a chunk of actions.

The cost of retaining evidence can make the host processor a bottleneck. Podbucki and Szalwach~\cite{nxHailo} found that recording annotated video for airport monitoring increased the load on the host even when the accelerator kept pace. An inspection service that retains meter images for audit faces a similar constraint. If storage can complete after departure, the robot can write the image while traveling. Requiring a receipt before departure places storage latency on the critical path.

The measurements thus inform different deployment decisions. The decoder profile identifies work that could be reduced, the compiler comparison tests the choice of an execution path, and video recording adds work whose necessity depends on the agreement (Table~\ref{tab:nxplatform}). Timing each stage under a common input stream can locate the limiting resource. The next two comparisons show how the preferred design also depends on whether the constraint applies to a single request, a sustained stream, or a complete route.

\subsection{Throughput and Latency in an FPGA Pipeline}
\begin{figure*}[!t]\centering
\includegraphics[width=0.91\linewidth]{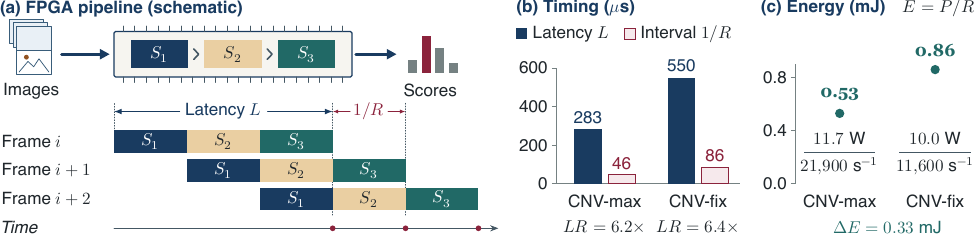}
\caption{(a) Three-stage pipeline schematic. (b) FINN~\cite[Table 3]{hxFINN} single-image latency $L$ exceeds the mean output interval $1/R$ by a factor of $LR$ at sustained rate $R$ over 10,000 preloaded images. (c) Dividing measured wall power $P$ by $R$ gives energy per classification for each implementation.}\label{fig:comp-finn}
\end{figure*}

A controller awaiting a single response and a service processing a continuous stream require different measures of performance. MLPerf Inference distinguishes single-stream latency from offline throughput~\cite{cpperf}. RobotPerf extends benchmarking to ROS~2 components and pipelines, supporting both external tests and observation of internal stages~\cite{cprobot}. The pipeline in Fig.~\ref{fig:comp-finn} illustrates the distinction. Each image traverses every stage, but successive images can occupy different stages concurrently.

FINN compared two implementations of the same binarized convolutional network on a ZC706 board~\cite{hxFINN}. In the maximum-throughput configuration (CNV-max), 21,900 classifications per second correspond to a mean output interval of about 46~$\mu$s. A single classification took 283~$\mu$s, more than six times that interval. The fixed-target configuration (CNV-fix) exhibits a similar disparity between output interval and latency, at 86 and 550~$\mu$s, respectively.

The ranking also depends on whether the criterion is power or energy per result. CNV-max drew 11.7~W at the wall, compared with 10.0~W for CNV-fix at 11,600 classifications per second. Dividing by the respective sustained rates gives 0.53 and 0.86~mJ per classification. With one camera supplying six frames per second, however, either pipeline would be idle for most of the interval between frames. Energy use would then depend on idle power and the opportunities to share the pipeline across cameras.

\subsection{From Processor Efficiency to Vehicle Endurance}
\begin{figure*}[!t]\centering
\includegraphics[width=0.91\linewidth]{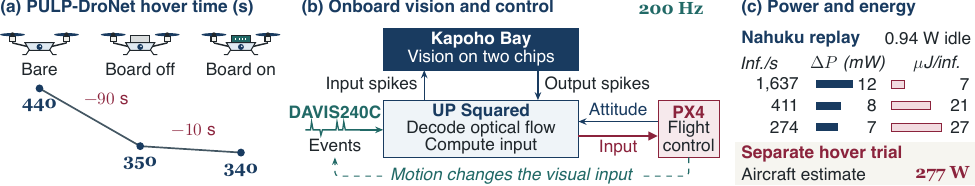}
\caption{(a) PULP-DroNet hover tests at 0.5~m with the network disconnected from control~\cite[Table IV]{hxDronet}. (b) Kapoho Bay in a second aircraft. (c) Nahuku replay rates (slow, medium, and fast motion from top to bottom), power $\Delta P$ above idle and incremental energy above idle per inference. Power and energy retain the precision reported for each quantity. The 277-W estimate concerns the aircraft during a separate flight~\cite[Table 2 and Discussion]{rtLoihi}.}\label{fig:comp-hover}
\end{figure*}

For event cameras, acquisition time itself depends on the scene. Each pixel reports changes in brightness~\cite{cpevent}, and a detector may need to accumulate events before identifying a target~\cite{compLi}. Sparse input can therefore reduce processing load while delaying identification. Paredes-Vallés et al.~\cite{rtLoihi} demonstrated a 200-Hz vision and control loop on a quadrotor equipped with an event camera and a Kapoho Bay device (Fig.~\ref{fig:comp-hover}). In the dimmest test, too few events were available for successful landing.

Eames et al.~\cite{nxLoihi} timed processing after event acquisition. During replay on Loihi~2, the neuromorphic cores took 88~ms per pipeline timestep. In a separate experiment, a physical arm driven by a simulation in LAVA completed insertion in 70\% of trials, each lasting about one minute. The interval from the first event to insertion includes target selection and motion. A ratio of these durations would conflate differences in platform with differences in the work measured.

The flight study~\cite{rtLoihi} also illustrates how the measurement boundary affects energy estimates. In a separate replay on a Nahuku board, power above idle fell from 12 to 7~mW as the input changed from slow to fast motion. Because the replay rate fell from 1,637 to 274 inferences per second, the incremental energy per inference rose from 7 to 27~$\mu$J~\cite{rtLoihi}. These rates describe replay, whereas the published 277-W hover estimate refers to the entire aircraft in a separate flight~\cite[Discussion]{rtLoihi}.

PULP-DroNet isolated the contributions of payload mass and electrical load to endurance. At its most energy-efficient setting, a GAP8 with RISC-V cores ran the navigation network at about six frames per second while the PULP-Shield drew 64~mW~\cite{hxDronet}.

The authors varied mass and electrical load separately while a nano-drone hovered independently of the network output. Carrying the unpowered board reduced endurance by about 90~s, and running the network cost another 10~s. A processor benchmark would miss the larger of these two costs. The hover experiment, in turn, excluded any change in trajectory attributable to the network.

Closed-loop evaluations account for the effect of computation on the flight path. MAVBench links applications to a flight simulator to study performance, energy use, and reliability~\cite{cpmav}. In hardware-in-the-loop trials with Air Learning, trajectories changed when execution moved from a desktop to an embedded processor. Training with sampled delays narrowed the difference in flight time in those trials~\cite{cpair}.

\subsection{Assessing Changes in the Service Space}
The scale of an evaluation determines which substitution claim it can support (Table~\ref{tab:nxprotocol}). Fixed-input replay measures how quickly each design can act on the same observations. Once a different action changes the next camera view, replay of the original trajectory ceases to represent the alternative policy's inputs. In paired missions, initial conditions and demand can be matched while each design generates its own observations. Controlled motion provides a separate estimate of the effect of carrying a new processor.

\begin{table*}[!t]\centering\gridfont
\caption{Proposed Protocol for Comparing Platforms Under a Common Service Commitment}\label{tab:nxprotocol}
\begin{tabularx}{\linewidth}{@{}P{3.20cm}Y Y@{}}\toprule
Comparison & Controls and procedure & Measurements and decision rule\\\midrule
Replay at matched quality &
Fix the trace, sensor rates, deadlines, and a held-out criterion measurable on that trace, such as action error or consistency with a labeled grasp. Start at batch one. Record model and compiler versions, precision, graph partitions, and host fallback. &
Compare latency for configurations meeting the same criterion. Report unmatched configurations separately. Vary offered rate and batch size independently.\\
Replay under sustained load &
Log ambient and device temperatures, cooling, power mode, and clocks. Separate cold start and peak throughput from sustained operation after a stated drift threshold over a stated window. &
Report sample counts, p50/p95/p99 capture-to-decision delays for completed requests, and misses, drops, and timeouts over all offered requests. Flag throttling and any failure to stabilize.\\
Controlled hover or fixed motion &
Repeat with no board, the unpowered payload, and the powered system. Match motion, battery state, and environment. Weigh the board, mount, and cooling assembly. &
Integrate synchronized voltage and current at the board input and battery separately. Report gross joules and board joules above matched idle, with the idle interval and sampling rate.\\
Paired missions &
Randomize platform order within matched routes and shifts. Prespecify the route count and blind the assessors. Match cargo and tool, record installed mass, and fix the acceptance rule, demand, and energy budget. Include communication, storage, and recovery. &
Report paired differences and uncertainty across routes in verified deliveries per shift and total battery energy. Retain failures, retries, and routes with zero deliveries.\\\bottomrule
\end{tabularx}
\par\smallskip\RaggedRight For policies that generate actions, assess closed-loop task success and constraint violations in paired missions. Use the route as the unit of analysis. Here p50, p95, and p99 denote the 50th, 95th, and 99th percentiles.
\end{table*}

For a fixed set of candidate offers, the service spaces of two deployments can be compared by identifying what each can guarantee under the same operating conditions (Table~\ref{tab:expansion}). Consider an illustrative fixture with exactly one planning procedure and one identity check, both necessary to return a plan matched to the identified part. Both can start at exposure. Assume fixed durations of 1.2 and 0.4~s, correct matching, negligible dispatch cost, and no contention. Under serial execution the earliest joint result arrives at 1.6~s. A deployment that also permits parallel execution meets a 1.5-s deadline and, by retaining the serial schedule with unchanged resources, records, and audit guarantees, preserves all earlier offers for the fixture. Thus $\mathcal{S}_0\subsetneq\mathcal{S}_1$ for this catalog. The distinction between a duration bound and a sample mean explains why the FogROS2 measurements alone leave this comparison open.

\begin{table*}[!t]\centering\gridfont
\caption{Comparing Service Spaces at a Fixed Site, Workload, and Resource Budget}\label{tab:expansion}
\begin{tabularx}{\textwidth}{@{}P{2.85cm}Y Y Y@{}}\toprule
Design change & Additional service under consideration & Effect on previous commitments & Inference under the stated conditions\\\midrule
Optional parallel check &
Identity-verified plan by 1.5~s. The only serial procedure takes 1.6~s. Parallel execution takes 1.2~s. &
The old schedule remains available with identical timing, resource costs, and records. &
Strict expansion. A new commitment is feasible and every previous one is preserved.\\
Permanently mounted processor &
A short route requiring immediate retakes becomes feasible only with the new processor. &
The previous long route exceeds the energy budget even with the board off and under the best feasible route plan. &
Incomparable sets. Each design meets a commitment that the other cannot meet.\\
Selective transmission of visual features &
A faster response may allow corrective action before the last feasible turn. &
A verifier may need an identifier omitted from the message. Local retention and retrieval times are unknown. &
Undetermined. Both timing and the ability to establish identity require further evidence.\\\bottomrule
\end{tabularx}
\par\smallskip\RaggedRight Conditions in this table are illustrative. The studies in Figs.~\ref{fig:comp-fog}, \ref{fig:comp-token}, and~\ref{fig:comp-hover} measure individual components of these conditions.
\end{table*}

A permanently installed processor illustrates why retaining an earlier algorithm can be insufficient. The hover measurements in Fig.~\ref{fig:comp-hover} show a cost even when the board is unpowered. To attribute the loss of a route to that cost, one could show that a lower bound on energy over all admissible plans exceeds the battery budget. Conversely, any plan completing the route within budget while meeting the other terms suffices to establish that the route remains feasible.

The unit of delivery matters even with complete timing data. Suppose two routes each require three verified readings. A design returning two readings on each route delivers more readings than one returning three on the first and none on the second. Only the latter completes a route. Thus a comparison of deployments depends on the obligations that must be fulfilled together and on the evidence the recipient can use to count them.

\section{Verification of Service Fulfillment}\label{sec:evidence}

A service agreement assigns responsibility for an outcome. Its implementation determines who can establish that the outcome occurred. WS-Agreement identifies the party responsible for each guarantee and the conditions under which it applies~\cite{g12agreement}. The Web Service Level Agreement framework separates measurement from the assessment of compliance~\cite{g12wsla}. In a physical handoff, a dispatcher can have a complete log of messages and still lack the observation that distinguishes arrival from transfer of custody.

\begin{figure*}[!t]\centering
\includegraphics[width=0.94\linewidth]{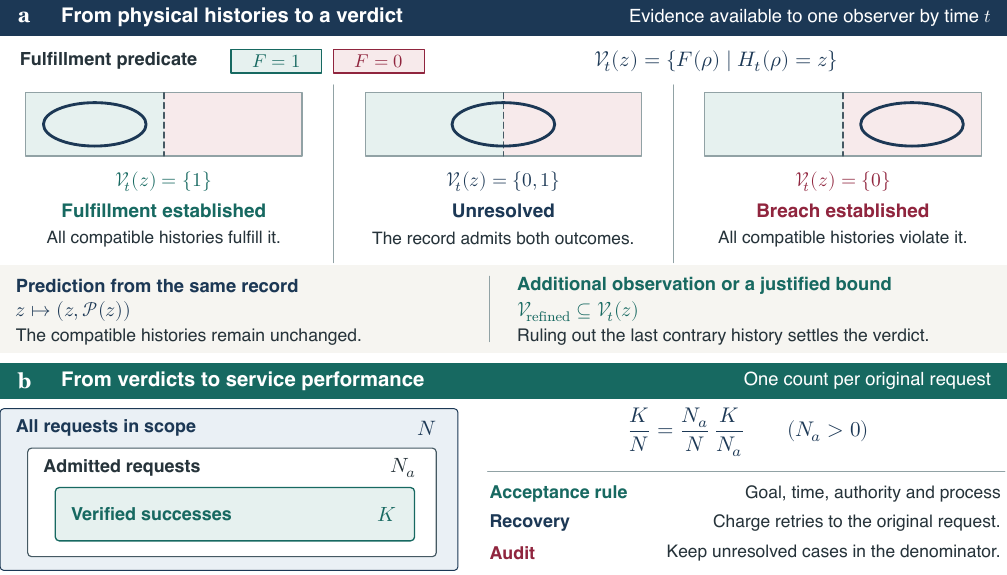}
\caption{Verification from individual commitments to service performance. (a) Each ellipse encloses the histories compatible with an observed record $z$. Only an ellipse crossing the boundary between fulfillment and breach leaves the verdict unresolved. A fixed predictor using $z$ alone preserves that ambiguity. (b) Rates can refer to admitted or eligible requests. An evaluator with independent ground truth may confirm more successes than a recipient can verify from the delivered records.}\label{fig:partition}
\end{figure*}

Two decisions follow from this distinction (Fig.~\ref{fig:partition}). At the level of an order, the agreement determines which physical histories a verifier needs to distinguish and by what time. Across orders, the choice of which requests to admit, verify, and count can change the relative performance of two providers. An intervention that obtains stronger evidence for one request may also consume the time needed to complete another.

\subsection{Observability of Fulfillment}

Formal verification examines whether executions of a model satisfy a specification~\cite{vfFormal}. Auditing a particular order requires reasoning in the opposite direction, from the record to the executions that could have produced it. As in the diagnosis of discrete-event systems~\cite{vfDiag}, several histories may yield the same observation. They matter for the audit only if they differ in the truth of the clause under review.

Fix a commitment $d$ and a verifier. Let $\rho$ range over complete histories consistent with the initial conditions, dynamics, observation model, and possible failures. In contrast to the assumption of a conforming handoff in (\ref{eq:receive}), this set includes breaches of $d$. Write $F(\rho)$ for fulfillment of $d$ and $H_t(\rho)$ for the evidence available to the verifier by time $t$. A deterministic rule can return the correct verdict for every history if and only if
\begin{equation}
 H_t(\rho)=H_t(\rho')\ \Longrightarrow\ F(\rho)=F(\rho')
 \quad\text{for all }\rho,\rho'.
 \label{eq:distinguish}
\end{equation}
Necessity follows because a rule gives identical verdicts on identical records. For sufficiency, associate with each attainable record $z$ the set $\mathcal V_t(z)$ of values of $F$ among histories yielding $z$. Under (\ref{eq:distinguish}), each set contains one value, which defines the rule. The argument establishes that the record contains enough information. Computing this value within a deadline is a separate constraint. Where a set contains both values [Fig.~\ref{fig:partition}(a)], a randomized decision still risks error on at least one history. A recipient who accepts a specified error rate can instead assess the frequency of such errors against an independent reference in the agreed population.

For a fixed predictive model whose only input is $H_t$, two indistinguishable histories induce the same distribution $\mathcal P(H_t)$. Appending this prediction to the record leaves $\mathcal V_t(z)$ unchanged, even when the prediction helps a controller select a better viewpoint (Fig.~\ref{fig:correction}). The observation acquired there may distinguish the histories. Conversely, a remote verifier may receive only a projection of the robot's map. Two landings that the robot could tell apart may then coincide in the verifier's record.

\begin{figure*}[!t]\centering
\includegraphics[width=0.9316\linewidth]{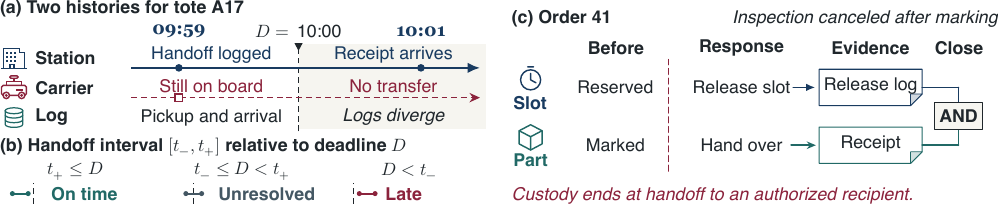}
\caption{Evidence needed to close an order. (a) A late receipt can establish an earlier transfer. (b) The interval of possible handoff times determines the verdict. (c) Canceling an inspection frees the reservation. Closing the order also requires handing over the part. A marked part still in custody needs a separate handoff record.}\label{fig:record}
\end{figure*}

In Fig.~\ref{fig:record}(a) and (b), the dispatcher receives the same arrival report whether station 3 has accepted A17 or the tote remains aboard. The transfer remains \emph{unresolved} until a receipt or another observation distinguishes these histories. A trusted receipt may simultaneously establish fulfillment of one clause and breach of another. Acceptance at 09:59 meets a 10:00 handoff deadline, but a receipt arriving at 10:01 misses a notification deadline of 10:00. Response time~\cite{g12zeng} measures the delay in notification. If clock uncertainty limits the acceptance time to an interval $[t_-,t_+]$, the transfer is timely for $t_+\le D$ and late for $t_->D$. For $t_-\le D<t_+$, the record leaves timeliness unresolved.

Table~\ref{tab:separation} isolates the effect of the verifier's information while keeping the placement clause fixed. An image captured at release can establish orientation at release even when the object subsequently turns. By the time the auditor sees the image, the receiver may already have committed to a grasp. Conversely, a gripper that works in both orientations allows pickup to proceed with the original placement still unresolved. A useful design criterion for the retained record follows from (\ref{eq:distinguish}). A reduction in data preserves verifiability if it merges only histories with the same verdict, assuming the original record resolved every case.

\emph{Trust and disclosure.} The evidential value of multiple records depends on their provenance~\cite{g12prov}. Two sensing devices may rely on the same erroneous station map. Tamper-evident logs can reveal later alterations~\cite{vfLogs}, but the map error precedes both entries. A separate observation can help the recipient corroborate the event~\cite{commitment}. Whereas operators may base their trust in a robot on past performance~\cite{cmHancock}, an audit of a particular transfer requires identifying the observers, their shared information sources, and the parties able to alter the evidence.

Preserving every frame for occasional disputes would expose bystanders and their surroundings to the privacy and security risks documented in research on household robots~\cite{vfSecurity}. Butler et al. showed that an intermediate visual filter could retain information useful for teleoperation while limiting the private details available to operators~\cite{vfPrivate}. Windl et al. examined how domestic robots communicate their sensing practices~\cite{vfPrivacy}. A handoff service could similarly extract the trip identifier and acceptance event locally while restricting access to the original images. Applying (\ref{eq:distinguish}) to the retained fields identifies the disputes that such a policy would leave unresolved.

\subsection{Verification Between Observations}

A receipt can establish a transfer at a particular instant. A maintenance commitment, such as a limit on container tilt throughout a trip, also requires evidence about what occurred between observations. Runtime verification evaluates a trace against stated conditions~\cite{vfRV}, with recent guidelines addressing ROS-based systems and field tests~\cite{v4rosrv}. Online monitors for signal temporal logic bound the verdicts consistent with a partial trace~\cite{stl}. Under regularity assumptions, robust temporal semantics relate discrete observations to continuous motion~\cite{vfSample}.

\begin{figure}[!t]
\centering
\includegraphics[width=\linewidth]{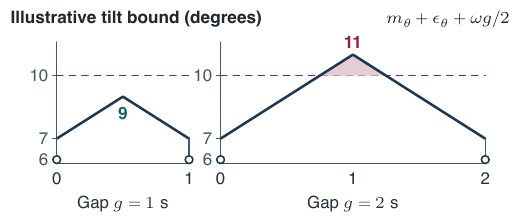}
\caption{Tilt between two $6^\circ$ readings (open circles) on a common time scale. Allowing $1^\circ$ measurement error and $4^\circ$/s of motion, the upper bound peaks at $9^\circ$ for a 1-s gap and $11^\circ$ for a 2-s gap. Shading indicates a possible violation of the $10^\circ$ limit.}\label{fig:ev-gap}
\end{figure}

Consider a container whose tilt magnitude $\theta(t)$ satisfies $|\theta(t)-\theta(u)|\le\omega|t-u|$ throughout a trip. Let $m_\theta$ be the largest measured tilt and $\epsilon_\theta$ a bound on absolute measurement error. If the log includes both endpoints of the trip and the longest gap is $g$, every instant lies within $g/2$ of a reading. The entire trip then satisfies
\begin{equation}
  \max_t\theta(t) \leq m_\theta+\epsilon_\theta+\omega g/2 .
  \label{eq:ev-tilt}
\end{equation}
With $m_\theta=6^\circ$, $\epsilon_\theta=1^\circ$, and $\omega=4^\circ$/s, (\ref{eq:ev-tilt}) certifies a $10^\circ$ limit for any gap of at most 1.5~s. Figure~\ref{fig:ev-gap} shows the change in the bound from $9^\circ$ to $11^\circ$ as the gap grows from 1 to 2~s. The larger bound warrants examining the individual readings.

An auditor with two readings $y_0$ and $y_g$ can bound tilt at elapsed time $s\in[0,g]$ from both ends of the gap,
\[
 \theta(s)\le\epsilon_\theta+\min\{y_0+\omega s,\ y_g+\omega(g-s)\}.
\]
For two $6^\circ$ readings 2~s apart, a violation is possible only between 0.75 and 1.25~s. A constant $6^\circ$ trajectory fits the same record. If the second reading is $0^\circ$, the upper bound peaks at $8^\circ$ and certifies compliance throughout the gap. The two records have identical $m_\theta$ and $g$. Retaining the time-stamped pair can therefore resolve an audit at the original sampling rate.

\emph{From monitoring to intervention.} While waiting for the second reading, the controller has only the bound $y_0+\epsilon_\theta+\omega s$. With $y_0=6^\circ$, that observation certifies compliance for 0.75~s. A fallback that needs time to take effect must begin correspondingly earlier if it relies on this guarantee. The relevant delay includes the age of the reading, communication, computation, and actuation, as in (\ref{eq:budget}).

Runtime assurance evaluates proposed commands before execution~\cite{vfRTA}. Simplex switches to a trusted controller while recovery remains feasible~\cite{vfSimplex}. A shield restricts discrete choices under a temporal specification~\cite{vfShield}. For continuous motion, a control barrier function constrains the input to preserve an invariant set~\cite{vfBarrier}, whereas a predictive filter checks for a feasible return to a safe set~\cite{vfPredict}. The ability to intervene in time depends on the fidelity of the shield's abstraction, the availability of an admissible control input, or the time needed to complete the predictive search.

A protective stop can avert a hazard while causing a missed delivery. IEC~\mbox{61508-1} addresses the functional safety of electrical, electronic, and programmable electronic safety-related systems~\cite{vfIEC}. For autonomous vehicles, UL 4600 organizes evidence around a safety argument~\cite{vfUL}. Neither the number of stops nor the delivery rate alone establishes such an argument. Recording the triggering condition and fallback action alongside the subsequent service outcome lets an auditor examine both the intervention and its effect on delivery.

\subsection{Goal Attainment and Process Compliance}

A contract that combines attainment and maintenance changes which trials count as successes. In SafeVLA-Bench, Fan et al.~\cite[Sec.~4.2 and Fig.~6]{evsafevla} contrast the goal and safety rankings of policies on simulated LIBERO tasks~\cite{vfLibero}. Their \emph{Safety} measure credits any episode satisfying all active rules, including one in which the robot misses the goal. For a recipient requiring both outcomes, the relevant event is \emph{compliant success}. Its rate $C=\mathrm{SR}-\mathrm{SBU}$ subtracts from the goal success rate (SR) the fraction of all episodes that succeed despite a violation (SBU). We use this joint criterion to examine how much a change in the acceptance rule affects policy selection.

Consider the two policies compared by Fan et al. In the Spatial suite, $\pi_{0.5}$ and InternVLA-M1 (M1) reached the goal in 198 and 196 of 200 trials per policy, respectively. Violations accompanied 47 and 15 of these completions, yielding compliant success rates of $151/200=75.5\%$ and $181/200=90.5\%$. One additional M1 episode satisfied the rules but missed the goal, accounting for its Safety rate of $91.0\%$~\cite[Table~6 and Appendix~E]{evsafevla}.

\begin{figure}[!t]\centering
\includegraphics[width=\linewidth]{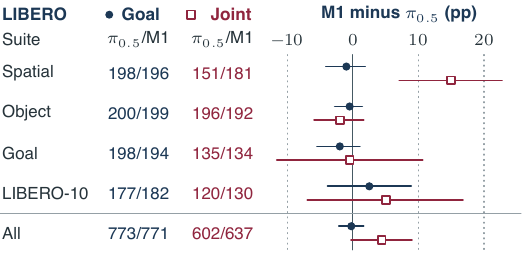}
\caption{SafeVLA-Bench~\cite[Table 6, v3]{evsafevla}. Each policy ran 20 simulated episodes per task across ten tasks per suite (200 per suite, 800 total). Markers show M1 minus $\pi_{0.5}$ in percentage points for goal attainment (circles) and compliant success (squares). Bars span compatible nominal 95\% paired intervals.}\label{fig:ev-process}
\end{figure}

The disparity in compliant success is concentrated in Spatial (Fig.~\ref{fig:ev-process}). Across four equally weighted suites, goal attainment averaged 96.6\% and 96.4\%, while compliant success averaged 75.3\% (602/800) and 79.6\% (637/800), respectively. Spatial accounts for 30 of M1's 35 additional compliant successes. Over the remaining 600 trials per policy, the difference is $5/600$, or 0.83 percentage points. One rule illustrates the sensitivity to the operating environment. Displacing a bystander object beyond the benchmark threshold of 5~mm triggered a violation in 23.5\% of all Spatial episodes for $\pi_{0.5}$ and 7.0\% for M1~\cite[Table 7]{evsafevla}. The practical consequences of such displacement depend on the objects present and the work that follows.

\emph{Uncertainty in paired trials.} The two policies faced the same 20 initial states for each of ten tasks per suite~\cite[Table~6 and Appendix~E]{evsafevla}. The reported percentages determine the number of positive outcomes for each policy, but leave their overlap unknown. For either endpoint, let $a$ and $b$ count positive outcomes for M1 and $\pi_{0.5}$, respectively, among $n=200$ pairs. If $h$ pairs are positive for both policies, then
\[
 \max(0,a+b-n)\le h\le\min(a,b).
\]
The two discordant counts are $a-h$ and $b-h$. In Spatial, the goal counts of 196 and 198 give $194\le h\le196$, hence two, four, or six discordant pairs. For compliant success, the counts of 181 and 151 give $132\le h\le151$, or 30 to 68 discordant pairs in steps of two.

For each feasible integer $h$, we estimate a paired 95\% interval for $(a-b)/n$ using Newcombe's method~10, which combines Wilson score limits by the method of variance estimates recovery (MOVER)~\cite{vfWilson,vfNewcombe}. Taking the smallest lower and largest upper limits over all compatible pairings gives the envelopes in Fig.~\ref{fig:ev-process}. In Spatial, they span $[-4.1,1.9]$ percentage points for goal attainment and $[7.1,22.7]$ for compliant success. To preserve the four suite constraints in the pooled comparison, we add the suite-specific lower bounds on $h$ and separately add the upper bounds, then enumerate all integer totals between them. Each suite has equal weight. The pooled envelopes, $[-2.1,1.6]$ and $[-0.3,9.0]$ percentage points, both include zero.

Under the null hypothesis of the exact McNemar test~\cite{vfMcNemar,vfPaired}, pairs are independent and policy labels are exchangeable within discordant pairs. The number of discordances favoring M1 is then binomial with $a+b-2h$ trials and probability $1/2$. Doubling the lower tail through $\min(a-h,b-h)$ and capping the result at one gives $p_{\rm exact}\ge0.50$ for goal attainment and $p_{\rm exact}<0.0004$ for compliant success under every compatible pairing in Spatial. The latter difference is discernible under this model. The tests are exploratory, with no adjustment for selection across comparisons.

\emph{Dependence within tasks.} The 20 trials of a task may respond similarly to its geometry. Consider a hypothetical allocation consistent with the two compliant success totals alone. M1 has 20 successes on each of the first two tasks, while $\pi_{0.5}$ has zero and ten. Both policies have 18 successes on each of seven other tasks and 15 on the last. This gives 181 and 151 successes. If labels are independently exchangeable by whole task, the only nonzero task differences are 20 and 10. Two of the four sign assignments give an absolute sum of 30, for a two-sided probability of 0.5. This example shows why enumerating possible trial pairings still leaves the evidence for generalization across tasks dependent on how the differences are distributed among tasks.

\emph{Consequences for policy selection.} Table~\ref{tab:ordering} extends the comparison to all 18 policies. Among the $\binom{18}{2}=153$ unordered pairs, we count a reversal when the two policies differ in both SR and $C$ and the two criteria prefer different policies. We also repeat the count after requiring both absolute differences to reach a specified size. The same policies enter multiple pairs, so the fractions describe the observed rankings.

\begin{table*}[!t]\centering\gridfont
\caption{Rank Reversals and Compliant Success After Policy Selection Across 18 SafeVLA-Bench Policies~\cite[Table~6]{evsafevla}}\label{tab:ordering}
\begin{tabular*}{\textwidth}{@{\extracolsep{\fill}}lrrrrrr@{}}\toprule
& \multicolumn{3}{c}{Reversals / eligible pairs} & \multicolumn{2}{c}{Compliant success (\%)} & \\
\cmidrule(lr){2-4}\cmidrule(lr){5-6}
Suite & No ties & Both gaps $\ge1$ pp & Both gaps $\ge2$ pp & At highest SR & Highest $C$ & Loss (pp)\\\midrule
Spatial & $34/137$ & $23/103$ & $5/55$ & 89.5 & 91.5 & 2.0\\
Object & $34/136$ & $15/100$ & $4/53$ & 90.0, 93.5, 95.0, 98.0 & 98.0 & 0.0--8.0\\
Goal & $41/133$ & $28/104$ & $8/67$ & 67.5 & 75.0 & 7.5\\
LIBERO-10 & $15/146$ & $11/137$ & $5/118$ & 67.0, 68.0 & 70.0 & 2.0--3.0\\\midrule
Four suites, equal weights & $19/150$ & $3/104$ & $0/85$ & 80.375 & 80.625 & 0.25\\\bottomrule
\end{tabular*}\par
\smallskip\RaggedRight A tie on either criterion excludes a pair from the reversal count. The 1- and 2-percentage-point (pp) cutoffs illustrate sensitivity to small gaps. Selection uses all policies. Loss is the highest $C$ minus $C$ for a policy attaining the highest SR. Where several policies tie for highest SR, the table gives all attained values of $C$ and the range of losses. The last row uses counts from 800 episodes per policy.
\end{table*}

The Spatial comparison between M1 and $\pi_{0.5}$ has the largest gap in $C$ among reversed pairs in that suite. The consequences of selecting a policy from the full set are different. In Goal, the SR leader $\pi_{0.5}$ attains $C=67.5\%$, compared with $75.0\%$ for X-VLA. Across all four suites the SR leader MolmoAct2 achieves 643 compliant successes and the $C$ leader VLA-Adapter achieves 645, a difference of only two in 800 episodes. Thus the choice of criterion can have a substantial effect within a suite even when it has little effect on the best aggregate score. A service evaluation also needs the frequency of each task and the applicable rules at the site. For instance, ForesightSafety-VLA distinguishes 13 categories of physical, language, and visual safety~\cite{v4safetyvla}. A field incident rate requires exposure data for the corresponding hazards.

Even a fixed selection criterion can leave the outcome open. In Object, four policies tie for the highest SR. Choosing among them by compliant success changes the result by up to eight percentage points. A procurement rule that specifies how ties are resolved can therefore affect delivered performance. These scores use the benchmark's record of the trajectory. If a field deployment retains only the final goal state, the same scores may be available to an evaluator with independent instrumentation while the recipient remains unable to verify compliance.

\subsection{Recovery Under Uncertain Physical State}

An unresolved outcome can pose a more difficult recovery problem than a known failure. Generative policies can anticipate failure from out-of-distribution observations and action uncertainty~\cite{v4failpred}. A recovery policy also needs to distinguish effects that have already occurred from those still outstanding. Under the Hypertext Transfer Protocol (HTTP), repeating an idempotent request has the same intended effect on the server as issuing it once~\cite{g12http}. A machine that loses power between engraving a part and logging completion may leave the same request record as a machine that stopped before engraving. A request identifier detects retransmission. The decision to engrave again depends on the presence of the mark.

Compensation faces a related difficulty. A saga provides compensating actions for completed transactions~\cite{sagas}. In the Web Services Business Process Execution Language (WS-BPEL), a scope's compensation handler becomes available upon successful completion of that scope~\cite{g12bpel}. In the engraving example, a scope that fails may already have left a permanent mark. Even when compensation releases a resource, other obligations can persist. Canceling the inspection in Fig.~\ref{fig:record}(c) frees the slot while the provider retains custody until an authorized handoff.

REFLECT summarizes observations to explain failures and plan corrections~\cite{reflect}, whereas FLARE distinguishes actions that can be retried from those requiring a reset~\cite{flare}. On a Piper arm, the FLARE authors report increases in success from 62.5\% to 75\% for stacking and from 45\% to 55\% for insertion, with 40 trials per task. In production, another order may already occupy the fixture needed for a reset. RoboGuard checks proposed actions against semantic maps and temporal specifications~\cite{roboguard}. A replacement vehicle also needs authority to act under (\ref{eq:authority}).

The compatibility test in (\ref{eq:receive}) applies again at recovery, with one change. The possible starting states now include partial effects of a failed execution. When the same recovery action would succeed in one such state and damage the part in another, the retry decision needs an additional observation, a device guarantee, or a different action admissible in both states. The cost of resolving the uncertainty belongs to the original order.

\subsection{Interpreting Benchmark Results}

A common record permits a paired comparison of two verifiers, provided that independent judgments are available for scoring. Replaying the same record to two controllers has a different interpretation. Once their actions diverge, the next frame records the consequence of only one choice. A closed-loop evaluation allows each policy to determine its subsequent observations. SIMPLER compares policy rankings in simulation and on hardware, weighting discrepancies by performance gaps on hardware~\cite{evsimpler}. Agreement is useful for selecting a policy. Specifying its expected fulfillment rate at a site requires information about that site's orders and operating conditions.

Even within a single task, the role assigned to a person changes how success should be interpreted. HRIBench~\cite{zxHri} distinguishes an instructor, a collaborator, and an intruder. HARP-Bench~\cite{zxHarp} separates cueing, contribution, interruption, and co-presence, in which a person uninvolved in the task constrains safe motion. If a collaborator moves an object within reach, a subsequent grasp can count toward joint fulfillment but reveals little about unaided performance. During an interruption, pausing may itself be the required behavior. Interpreting either outcome requires a record of the intervention and of who was responsible for the next action.

\begin{figure}[!t]\centering
\includegraphics[width=\linewidth]{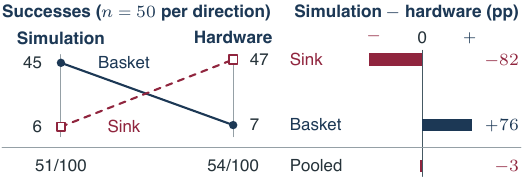}
\caption{AutoEval results for Open $\pi_0$~\cite[Tables 2 and 3]{evautoeval}. Each direction has 50 simulated trials and 50 human-judged hardware trials. The errors of $+76$ and $-82$ percentage points nearly cancel under equal weighting.}\label{fig:ev-direction}
\end{figure}

The direction of a transfer is another condition that can change the comparison. In AutoEval~\cite{evautoeval}, Open $\pi_0$ moved a plastic eggplant between a sink and a basket. With 50 trials per direction, it achieved 51 successes in simulation and 54 on hardware by human judgment (Fig.~\ref{fig:ev-direction}). Simulation overestimated successful transfers to the basket by 38 and underestimated those to the sink by 41. The two errors nearly cancel at equal weights. Section~\ref{sec:outlook} examines the consequences for choosing a policy when the request mix changes or when the provider can choose a policy separately for each direction.

The sampling unit similarly limits the inferences a benchmark supports (Table~\ref{tab:ev-external}). Open X-Embodiment, DROID, and AutoRT vary the platforms, scenes, and tasks that supply experience~\cite{oxe,droid,autort}. Comparisons of learned policies also differ in what they hold fixed. TOTO uses shared robots~\cite{evtoto}, RoboDojo standardizes simulated and physical tasks~\cite{evrobodojo}, and RoboArena pairs policies on tasks chosen by evaluators~\cite{evroboarena}. Human assistance introduces another source of variation. In PARTNR, human--agent teams took about 1.5 times as many simulation steps as human pairs~\cite{evpartnr}. Estimating labor from those trials would require measurements of time spent on interruptions, waiting, and corrective work.

\begin{table*}[!t]\centering\gridfont
\caption{Sampling Units and Limits of Inference Across Embodied Intelligence Studies}\label{tab:ev-external}
\begin{tabularx}{\textwidth}{@{}P{3.26cm}YYY@{}}\toprule
Study & Population sampled & Main source of variation & Additional evidence for a service decision\\\midrule
Open X-Embodiment~\cite{oxe} & Trajectories from 22 embodiments covering 527 skills & Transfer of behavior across robot platforms & Results for the intended tool, load, and operating range\\
DROID~\cite{droid} & About 76,000 trajectories in 564 scenes & Diversity of physical settings & Frequency and consequences of unusual requests at the site\\
AutoRT~\cite{autort} & About 77,000 robot episodes & Tasks proposed in situ and executed by operators or policies & Which customer orders the task generator would omit\\\midrule
TOTO~\cite{evtoto} & Offline policies tested on shared robots & Closed-loop behavior on common hardware & Outcomes under production resets and staffing\\
PARTNR~\cite{evpartnr} & 100,000 instructions in simulated homes & Spatial, temporal, and role constraints on teams & Time people spend waiting or intervening\\
RoboArena~\cite{evroboarena} & Over 600 paired evaluations at seven institutions & Preferences over selected real tasks & Absolute rates of fulfillment under a common rule\\
RoboDojo~\cite{evrobodojo} & 42 simulated and 18 physical tasks in the 2026 preprint & Capabilities under standardized testing and resets & Effects of carrying state from one order to the next\\
STRANDS~\cite{evstrands} & Continuous operation in four deployments & Time autonomous and time engaged & Demand the system could have served during interruptions\\\bottomrule
\end{tabularx}
\end{table*}

\subsection{Coverage and Recovery in Continuous Operation}

Declining difficult orders can increase success among accepted requests even as the provider serves fewer customers. Let $N$ count all requests within a prespecified scope, $N_a$ those admitted, and $K$ the admitted requests independently verified to meet the goal, deadline, authorization, and process requirements. For $N_a>0$, the accounting identity
\begin{equation}
  \frac{K}{N}=\frac{N_a}{N}\,\frac{K}{N_a}
  \label{eq:ev-coverage}
\end{equation}
separates the admission rate from verified performance after admission. Requests rejected during congestion remain in $N$, and admitted orders that time out, abort, or lack a receipt remain in $N_a$. Resources consumed by retries accrue to the original order. A recipient signing for a shipment performs an agreed role, whereas a worker completing the carrier's route intervenes to rescue the order. Distinguishing these roles permits separate assessments of delivery and of the agreed degree of automation.

\begin{figure}[!t]\centering
\includegraphics[width=0.91\linewidth]{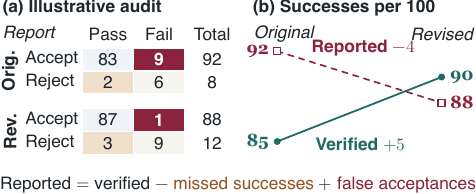}
\caption{Hypothetical audit of 100 requests per version. (a) Rows give system reports and columns give audit judgments. (b) Eight fewer false acceptances and one more missed success turn a verified gain of five into a reported loss of four.}\label{fig:audit}
\end{figure}

Independent review determines $K$ in Fig.~\ref{fig:partition}(b). In the hypothetical audit in Fig.~\ref{fig:audit}, verified successes increase from 85 to 90 per hundred orders while reported successes decline from 92 to 88, largely because the system makes fewer false acceptances. Reviewing complaints alone could miss this change. A stratified audit samples reported successes, failures, and unresolved cases and weights each group by its size.

\emph{What the records identify.} Suppose an audit of the entire cohort leaves $U$ admitted orders unresolved. If settled judgments are correct and refusals count as unfilled, the actual fulfillment fraction lies in $[K/N,(K+U)/N]$. A missing receipt can leave the transfer unresolved while constituting a definite breach of a separate duty to provide a receipt. Thus $U$ depends on the clause being assessed.

For versions 1 and 2 assessed under the same terms, a sufficient condition for version 2 to have fulfilled a larger fraction of offered orders, regardless of the unresolved cases, is
\[
 \frac{K_2}{N_2}>\frac{K_1+U_1}{N_1}.
\]
A higher verified rate alone could reflect better documentation of unchanged physical outcomes. When the intervals overlap, it is useful to locate the unresolved cases most likely to change the comparison. Reviewing a sample of orders introduces an additional source of uncertainty if the aim is to infer rates for the entire cohort.

A common trace and reviewers blinded to the original verdict allow an operator to compare two verifiers. A live comparison can also reveal the cost of acquiring evidence. Turning a tote to read its tag, for example, occupies a bay and may delay subsequent orders. Under a common limit on false acceptances, an operator can measure these effects through labor and deadline misses per hundred arrivals.

\begin{figure}[!t]\centering
\includegraphics[width=0.9\linewidth]{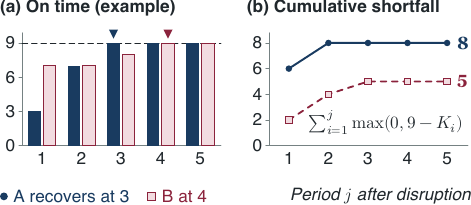}
\caption{(a) Recovery in this example begins with the first of two consecutive periods in which at least nine of ten orders arrive on time. Triangles mark that onset. (b) A recovers one period earlier, yet its cumulative shortfall is eight orders versus five for B.}\label{fig:ev-recovery}
\end{figure}

A failed reset may distort an individual score, while a prolonged disruption can affect subsequent orders (Fig.~\ref{fig:ev-recovery}). The AutoEval authors reported three false successes involving failed resets in a 50-trial analysis of the sink scene~\cite{evautoeval}. They reran trials affected by motor failures and excluded the failed attempts from policy scores. This procedure isolates performance under functioning hardware. A capacity estimate, however, must include time lost to those attempts. The authors attributed a decline after approximately eight hours to motor heating. Interleaving policies across comparable shifts and equipment states would help distinguish policy effects from equipment history.

Repeated attempts at the same request, as in $\tau$-bench~\cite{xstaubench}, measure consistency. Continuous service also involves dependencies across orders. Over 43 runs totaling 104 days and 7 hours in four deployments, STRANDS recorded task execution during 18.27\%--53.51\% of the time permitted for autonomous operation~\cite{evstrands}. Without a record of demand, idle time could reflect either an interruption or an absence of requests.

Assigning each order to its original due period separates recovery time from cumulative shortfall. In Fig.~\ref{fig:ev-recovery}, recovery begins in the first of two consecutive periods meeting the target and is confirmed at the end of the second. For a target of nine timely orders in ten per period, the cumulative shortfall is $\sum_j\max(0,9-K_j)$, where $K_j$ counts verified on-time deliveries for period $j$ after disruption. A recovers one period earlier yet falls eight orders short of the target, compared with five for B. If recovery draws on another line's capacity, the evaluation also needs the orders displaced there.

Recovery can change a pending obligation and verification can change what is known about a past one. The two processes have distinct deadlines. A late receipt may settle whether a transfer occurred in time. Clearing a backlog cannot turn a late transfer into a timely one. The distinction determines which interruptions a successor can remedy in the field.

\section{Field Deployments and an Integrative Design Case}\label{sec:applications}
An interruption can leave an order unfinished, its outcome uncertain, or both. The distinction affects the choice of a successor. A second robot may complete a delivery by taking custody of the same item. A second inspector arriving after a transient event may be able to verify a recording, but has lost the opportunity to acquire it. We compare the physical effects and records that survive a change of provider across several applications (Fig.~\ref{fig:compose}). A proposed location service for fire response then illustrates how the choice of observation affects both the action available to a crew and the evidence it can independently assess.

\subsection{Recovery Under the Original Commitment}
In the Kiva warehouse system, mobile robots bring storage units to human pickers~\cite{kiva}. Arrival at the station can complete the transport assignment while the customer's order still awaits picking. For a replacement carrier to resume an interrupted transfer, the dispatcher needs the identity and location of the unit and the authority to transfer custody. The location of an interchangeable empty vehicle is relevant to scheduling, whereas the location of the specific load determines which transfer remains to be made.

\begin{figure*}[!t]\centering
\includegraphics[width=0.93\linewidth]{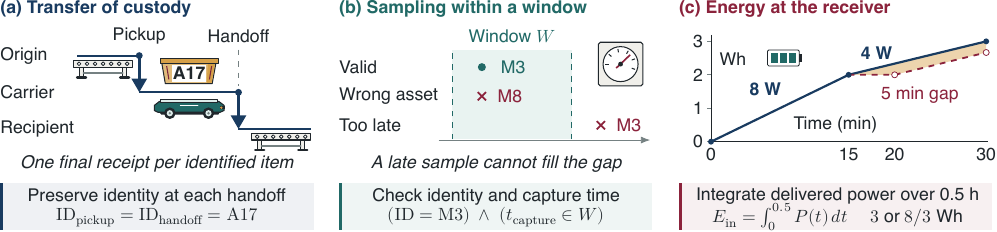}
\caption{Three rules for combining work. (a) Custody follows an identified item. (b) A sample qualifies by identity and capture time under fixed measurement conditions. (c) Integrating receiver-side power gives gross energy before consumption. The five-minute gap (dashed) at 4~W costs $1/3$~Wh by the deadline.}\label{fig:compose}
\end{figure*}

In inspection, the identity of the instrument and the acquisition window jointly determine which observations count. A reading of meter M8 cannot discharge an order for M3, even within the prescribed window (Fig.~\ref{fig:compose}(b)). If a valid sample of M3 already exists, a successor may still retrieve and deliver it after the window closes, provided the reporting deadline permits. Once the window closes without a sample, revisiting the meter produces an observation for a different time.

The composition of wireless energy services studied by Lakhdari et al.~\cite{energy} admits a different form of recovery. At a common metering point, successive contributions add. In Fig.~\ref{fig:compose}(c), the planned supply is 3~Wh in 30~min. A five-minute interruption at 4~W removes $1/3$~Wh. Recovery requires at least that much additional energy above the remaining schedule by the deadline, subject to the receiver's current limit. If the agreement instead specifies an increase in stored energy, even uninterrupted delivery of 3~Wh yields only 2~Wh for a device consuming 1~Wh under lossless conversion. The successor then needs a measure of consumption or stored energy. The contractual choice of metering point changes both the remaining work and the information needed at handoff.

\subsection{Actions and Missions in Field Inspection}
\begin{figure}[!t]\centering
\includegraphics[width=0.88\linewidth]{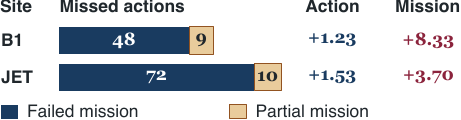}
\caption{Missed inspection actions at B1 and JET~\cite{autoinspect}. The rightmost columns give the gains in percentage points if recovering the missing actions alone completed every partial mission (seven at B1, three at JET). The denominators include failed missions, four of which coincided with planned downtime at JET.}\label{fig:missed}
\end{figure}

The value of a repeat measurement depends on what the recipient ordered. AutoInspect~\cite{autoinspect} groups inspection actions into missions (Fig.~\ref{fig:missed}). If the plant accepts individual readings, each successful retake contributes one reading to action coverage. If it accepts only a complete mission, that same retake contributes one mission only when it discharges the last outstanding obligation. These two criteria weight the same routes differently and can give different priorities to the next inspection stop.

Table~\ref{tab:inspection} applies both criteria to one hypothetical intervention. Suppose $f$ of $M$ missions failed outright and $q$ were partially complete. Recovering every missed action on the partial missions would raise the number of complete missions from $M-f-q$ to $M-f$ if all other obligations on these missions had been met and all other missions were unaffected. The increase in the completion rate would be $100q/M$ percentage points.

\begin{table*}[!t]\centering\gridfont
\caption{Estimated AutoInspect Coverage Under Hypothetical Recovery of Missed Actions on Partial Missions~\cite{autoinspect}}\label{tab:inspection}
\begin{tabular*}{\textwidth}{@{\extracolsep{\fill}}lrrrrr@{}}\toprule
& \multicolumn{3}{c}{Actions} & \multicolumn{2}{c}{Fully completed missions}\\\cmidrule(lr){2-4}\cmidrule(lr){5-6}
Population & Completed initially & Recovered & Gain (pp) & Before and after & Gain (pp)\\\midrule
B1, all & $673/730$ & 9 & 1.23 & $72/84\to79/84$ & 8.33\\
JET, all & $571/653$ & 10 & 1.53 & $70/81\to73/81$ & 3.70\\
JET, downtime excluded & $571/(653-u)$ & 10 & $1000/(653-u)$ & $70/77\to73/77$ & 3.90\\\bottomrule
\end{tabular*}\par
\smallskip\RaggedRight Gains are in percentage points (pp). The last row excludes four missions during planned downtime at the Joint European Torus (JET) and their $u$ scheduled actions. The published totals do not identify $u$.
\end{table*}

At B1, the 84 missions included unscheduled demonstrations for visitors. Seven partial missions, each with at least one failed action or traversal, accounted for nine misses. The remaining $730-673-9=48$ misses belonged to five missions that never ran. The investigators attributed these failures to camera and storage problems.

\emph{Allocating one additional inspection.} The B1 totals permit a sharper comparison under a stronger assumption. Suppose each of the seven partial missions lacked at least one action and had no other outstanding obligation. Nine misses then admit just two allocations up to permutation. One mission lacks three actions and six lack one each, or two missions lack two actions each and five lack one each. If any single miss can be remedied at the same cost before its deadline, choosing uniformly among the nine would complete a mission with probability $6/9$ or $5/9$, respectively. A dispatcher who knows the remaining actions by mission can select a mission lacking exactly one action and complete it with certainty under either allocation. Both rules recover exactly one action. The benefit of retaining mission identifiers appears only under the second acceptance criterion.

Under the stated assumptions, recovering nine actions would raise coverage from $673/730$ to $682/730$, a gain of 1.23 percentage points, while the completion of seven additional missions would raise the mission rate by 8.33 points.

At the Joint European Torus (JET), three partial missions accounted for ten missed actions. Eight failed missions accounted for the remaining $653-571-10=72$ misses. Four of these eight failures coincided with planned downtime. Excluding those four missions under a prespecified eligibility rule raises the estimated gain in mission completion from $100(3/81)\approx3.70$ to $100(3/77)\approx3.90$ percentage points. The gain in action coverage depends on how many actions $u$ belonged to the excluded missions. For $0\le u\le72$, the gain ranges from 1.53 to 1.72 points. Equal action counts across the eight failed missions would give $u=36$, initial coverage of $571/617\approx92.54\%$, and a gain of $1000/617\approx1.62$ points.

In the field a failed traversal may preclude a retake, and an attempt to revisit one station can displace later work. Replacing a faulty camera may avert the loss of an entire mission, whereas a site closure can disable both the primary and the backup vehicle. The B1 interventions associated with thermal throttling and localization problems~\cite{autoinspect} and the prolonged STRANDS deployments~\cite{evstrands} illustrate the value of recording which actions were attempted, which remained unverified, and which were infeasible for the rest of a route or shift.

\emph{Time available for a retake.} The three layers of Fig.~\ref{fig:framework} relate the recovery decision to the design of an inspection service. Consider a hypothetical order for a reading of meter M3 during a shift. At Layer~I, the agreement specifies admissible evidence and limits the probability of misidentification among accepted readings to $\epsilon_{\rm ID}$. An independently verified camera installation may establish identity when a pipe obscures the tag. A mobile inspector passing several identical meters may instead need another image showing both tag and dial.

At Layer~II, suppose the inspector can remain at M3 for 12~s, and repositioning the camera and capturing another image takes 8~s. If verification of the new image can continue in transit, the initial check of duration $c_1$ has 4~s to trigger a retake. Requiring the second check of duration $c_2$ on site tightens the condition to $c_1+c_2\leq4$~s. With a 3-s check per image the inspector can meet the first timing requirement but misses the second by 2~s.

At Layer~III, a local CPU could check the tag while an edge GPU estimates the dial reading. Either check can reject the exposure in time for a retake. Acceptance requires both results and evidence that they refer to the same exposure. The value of local processing can therefore be measured by how often it advances a rejection to within the 4-s window, even when the time to accept a valid reading changes little.

The route budget constrains how often this intervention can be used. On a route with reference energy $E_0$, let $n$ checks cost an average of $e_c$ additional joules each, including retakes, and let $n_d$ avoided detours save an average of $E_d$ joules each. Other costs held fixed, the total is $E_0+ne_c-n_d E_d$. For 1,000 checks at 3~J and two avoided detours at 1.5~kJ, the changes cancel. A delayed reading may lead to both a retake and a detour, so assessing the probability of exceeding $B_{\rm route}$ requires their joint distribution. A false acceptance can also avert a detour. The service benefit is the additional number of complete, independently verified missions within budget, including the effect on later stops.

\subsection{Manufacturing and the History of an Assembly}
\begin{figure*}[!t]\centering
\includegraphics[width=0.89\linewidth]{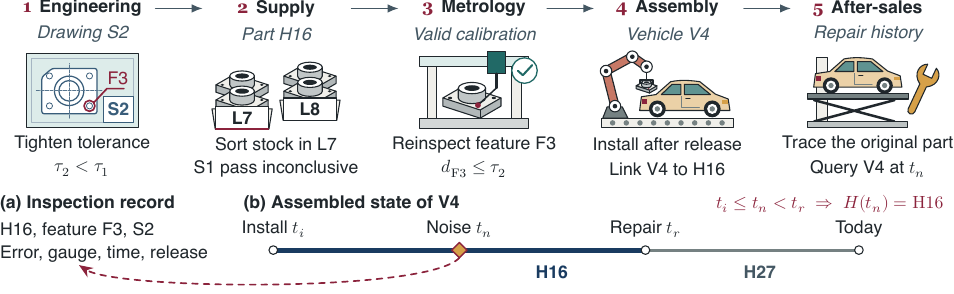}
\caption{Illustrative change of tolerance. (a) Release under drawing S2 requires positional error $d_{\mathrm{F3}}\le\tau_2$. (b) Tracing a noise report back to the housing installed at that time (dashed path) requires the link to its inspection record.}\label{fig:manufacture}
\end{figure*}

A cloud manufacturing service can select production resources at different plants~\cite{mfg}. In ADACOR, cooperating controllers redistribute decision authority during disruptions~\cite{mfgadacor}. Whether a replacement plant can accept work already performed depends on how the previous plant recorded the result. In Fig.~\ref{fig:manufacture}(a), a new cooling pump reduces the tolerance on mounting hole F3 from $\tau_1$ to $\tau_2$. The old pass flag groups housings with $d_{\mathrm{F3}}\leq\tau_2$ together with those for which $\tau_2<d_{\mathrm{F3}}\leq\tau_1$. It determines release under S1 but leaves the two verdicts under S2 indistinguishable. For lot L7 the scheduler can request reinspection or await new stock. Only the designated engineer may approve a change in procedure.

A second ambiguity concerns the identity of the housing. Following the emphasis on manufacturing performance in Jung et al.~\cite{xsnist8108}, consider the time needed to identify assemblies affected by the change. Digital twin research distinguishes the content of a representation from the direction and frequency of its updates~\cite{twin,twinc,twinb}. An up-to-date model in Fig.~\ref{fig:manufacture}(b) identifies H27 as the installed housing. At the time of an earlier noise report, H16 occupied that position. More frequent updates to a model that retains only the latest state would still return H27 after the repair.

This difference in purpose helps reconcile the information requirements of online simulation and historical verification. Zhang et al.~\cite{zxZhang} use runtime simulation to study warehouse safety and productivity. Another warehouse twin uses the Asset Administration Shell (AAS) for integration~\cite{v4whdt}. The AAS metamodel provides asset identifiers~\cite{zxAAS}, and an earlier OPC Unified Architecture mapping~\cite{zxOPC} distinguishes a local browsing name from a cross-system identifier. To answer the historical query, the verifier needs the housing identifier linked to an installation interval and to the F3 measurement, drawing revision, and gauge calibration that applied at inspection.

Electronic Product Code Information Services (EPCIS) can record association and disassociation events~\cite{mfgepcis}. The remaining difficulty is linking those events to a particular inspected feature. In a study involving the Standard for the Exchange of Product Model Data, Application Protocol 242 (STEP AP242), Hedberg et al.~\cite{mfgthread} found inconsistent feature names across representations. Their machine's MTConnect implementation lacked position data, requiring manual alignment by program block number. An evaluation of traceability would count unresolved links among all affected assemblies and include the time spent on manual reconciliation.

Two records play complementary roles in this example. A versioned installation history can recover the identity of H16. A retained measurement can support a new tolerance check if its uncertainty and the authorized procedure permit a decision. Together they allow a plant to offer retrospective verification even when the part is no longer accessible. Under the inclusion criterion of Section~\ref{sec:framework}, the service space expands only if the original commitments remain feasible after accounting for the cost and retention limits of both records.

\subsection{Maintaining a Condition Over Time}\label{sec:maintain}
For a building operator, the history required at handoff depends on how the contract treats excursions. Suppose the room is above the prescribed temperature and each excursion may last at most five minutes. At handoff the successor needs the onset time of the current excursion to determine the remaining intervention time. A cumulative limit would also require the duration of earlier excursions. Under either clause, two rooms at the same temperature can leave their controllers very different margins for recovery.

\begin{figure}[!t]\centering
\includegraphics[width=0.91\linewidth]{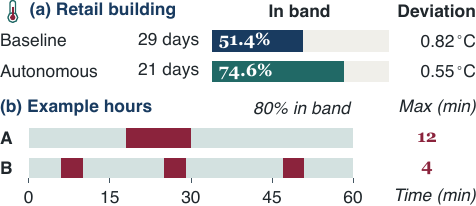}
\caption{(a) Fraction of time in the temperature band and mean deviation during excursions in a retail building~\cite{leecontrol}. (b) Two hypothetical one-hour records each contain 12~min outside the band. Red segments mark excursions. Only B meets a five-minute limit per excursion.}\label{fig:maintain}
\end{figure}

In a Seoul retail building, Lee et al.~\cite{leecontrol} observed a larger fraction of time within $21$--$23\,^\circ$C and smaller mean deviations outside the band under autonomous control (21 days) than under conventional control (29 days) (Fig.~\ref{fig:maintain}). The periods covered different operating days, so comparisons across control regimes also depend on occupancy and weather. Even with identical loads and exact measurements, time in band alone leaves the five-minute clause unresolved. One 12-min excursion and three 4-min excursions give the same total, but only the latter meet the clause. The onset of the current excursion suffices to compute the remaining time for intervention. Verification over a completed shift requires evidence about every excursion, including possible breaches between samples (Section~\ref{sec:evidence}).

\subsection{Locating a Thermal Source in a Multistory Building}\label{sec:fire}
A crew asks a quadruped robot to report the floor of a specified thermal source in a smoke-filled building (Fig.~\ref{fig:framework}). The source might be visible through a stairwell from a different floor. Locating the camera and locating the source therefore pose distinct inference problems. The design below examines how the integration of heterogeneous observations, a concern in firefighter information systems~\cite{frWeidinger}, affects the service the crew can request.

The crew specifies a landmark, a floor numbering convention, and a deadline $D$ for receipt. The report concerns the source location at a designated acquisition event. A definitive report names one floor. An inconclusive report lists the remaining possibilities. The agreement separately requires the acquisition time, sensor identity, pose estimate, and map version. A missing field breaches that clause while leaving a received floor label in the accuracy assessment. The crew can request supporting measurements separately. This arrangement accommodates the differing needs of remote and on-site personnel~\cite{frGuard} and concerns about information overload in drone field trials~\cite{frLiHRI}. The time required to retrieve the measurements then affects what the crew can verify by $D$.

\begin{figure*}[!t]\centering
\includegraphics[width=0.91\linewidth]{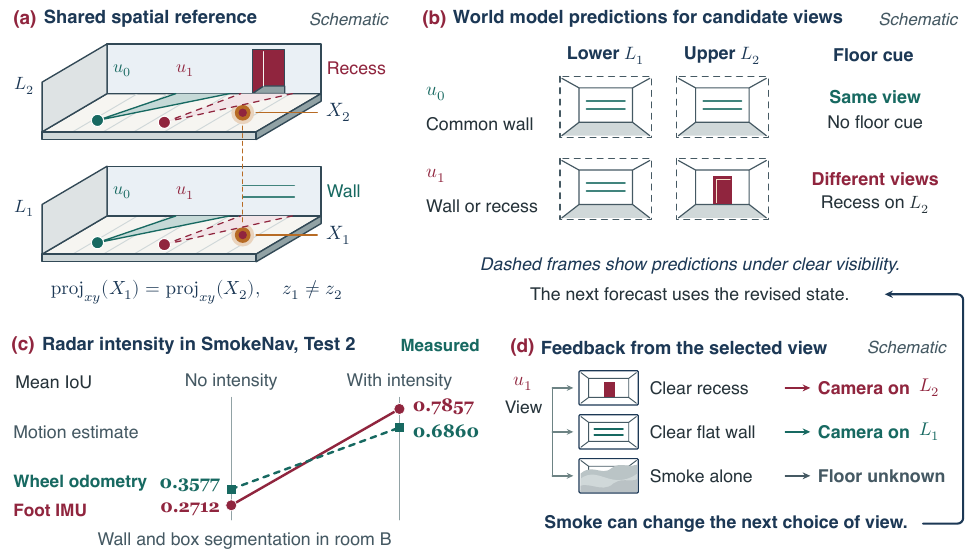}
\caption{Proposed thermal source location service. (a) Two vertically aligned landings. (b) The predicted views coincide at $u_0$ and differ at $u_1$. (c) SmokeNav~\cite[Table~3, Test~2]{frSmokeNav} measured mean intersection over union (IoU) for walls and boxes using a foot-mounted IMU or wheel odometry. (d) At $u_1$, a clear view of the wall or recess identifies the camera's floor. To verify the report, the crew must also be able to identify the reported floor as the only possible source location from the evidence received by $D$. Only (c) reports measurements.}\label{fig:rescue}
\end{figure*}

\emph{From camera pose to source location.} The landings $X_1$ and $X_2$ on floors $L_1$ and $L_2$ coincide in plan (Fig.~\ref{fig:rescue}(a)). From $u_0$ the robot sees a wall on either landing. A clear view from $u_1$ reveals a recess only on $L_2$. This observation can resolve the camera's floor. If the building geometry confines all visible sources to that floor, it also resolves the source floor. Near an open stairwell, however, the same thermal bearing can intersect admissible source positions on two levels. Even a perfectly localized camera can then yield an ambiguous report.

Let $z$ contain the evidence available to the crew by $D$, including local information. Write $\ell_s(\rho)$ for the floor of the designated source at acquisition in history $\rho$. If the crew lacks independent assurance that the source exists, allow the value $\mathsf{absent}$ as well. Applying (\ref{eq:distinguish}) gives
\[
 \mathcal L_D(z)=\{\ell_s(\rho):H_D(\rho)=z\}.
\]
The histories account for timing and calibration errors, camera motion, occlusion, and the association between a detection and the designated source. They include erroneous reports. The label itself therefore supplies no guarantee of its truth. Only information available to the crew can exclude a history, even when the evaluator knows which history occurred.

For a report naming $L_2$, the singleton $\mathcal L_D(z)=\{L_2\}$ confirms the floor. A nonempty set excluding $L_2$ refutes it. If the set contains $L_2$ and an alternative, the verdict remains open. An empty set indicates that the observation model and the record conflict.

This criterion specifies which spatial distinctions a map needs to preserve. A 3-D scene graph~\cite{frKimera,frHydra,frHOV} can represent vertical relations and visibility. Floor-indexed plans can also suffice when they encode the relevant openings and restrict each possible line of sight to one floor. Conversely, detailed geometry has limited value for verification if the transmitted record omits the link between a range measurement and the thermal detection. The robot may then be able to exclude the upper floor even when the crew cannot.

\emph{Action and physical feedback.} A world model can predict which observations each candidate motion in Fig.~\ref{fig:rescue}(b) would make available. The belief $b_t$ includes the robot pose, source location, data associations, and visibility. The robot may seek the recess to resolve its pose or a second bearing to constrain the source range. These actions compete for the same time budget. A policy optimized for pose accuracy may use the remaining time to locate the recess even when only the second bearing could resolve the source floor.

In the proposed service, incident command authorizes access. Conditions at the site further restrict admissible movements under (\ref{eq:authority}). A useful viewpoint must leave enough time for acquisition, inference, and delivery under (\ref{eq:budget}). Among feasible choices, the policy could use the world model to rank motions by the predicted probability of a correct, timely report subject to an agreed error limit. The state update in (\ref{eq:beliefupdate}) uses the motion actually executed and the resulting observation (Fig.~\ref{fig:rescue}(d)). If obscuration is equally likely on both landings given the prior record and motion, observing obscuration alone leaves their odds unchanged. The revised visibility estimate can nevertheless alter the next choice of viewpoint. A predicted recess provides no independent observation to update those odds (Fig.~\ref{fig:correction}(b)).

\emph{What the sensing studies establish.} Spot carried a thermal camera in outdoor extinguishing trials~\cite{frSpot}. The CERBERUS team deployed robots equipped with multiple sensors in underground environments~\cite{frCERB} (Table~\ref{tab:smoke}). In a stairwell, a common pose error could assign images from several cameras, thermal data, and light detection and ranging (LiDAR) returns to the same incorrect floor. Starr and Lattimer~\cite{frStarr} observed LiDAR ranging errors at indoor visibilities below 4~m. DaLiTI~\cite{frDaLiTI} adjusts the relative weights of sensing modalities as their quality changes. The duplicate wall in FirebotSLAM~\cite{frFirebot} illustrates a different source of uncertainty. A landmark can remain ambiguous even after loop closure, making it difficult to establish which of two apparent openings the camera observed.

\begin{table*}[!t]
\centering\gridfont
\caption{Evidence for a Proposed Location Service and Limits of Each Inference}\label{tab:smoke}
\begin{tabularx}{\textwidth}{@{}P{3.14cm}P{2.05cm}P{6.46cm}Y@{}}\toprule
Study & Type & Setting and result & Remaining question\\\midrule
Baird and Nokleby~\cite{frSpot} & Fire test & Spot used a front thermal camera in three outdoor extinguishing trials. & Can the crew identify the floor indoors?\\
CERBERUS~\cite{frCERB} & Exercise & Underground, ANYmal C used LiDAR and seven cameras. Explorer carried a thermal imager. & How does smoke affect this configuration?\\
FirebotSLAM~\cite{frFirebot} & Garage test & In light haze (set 1), a wall appeared twice despite loop closure. Tracking failed in dense smoke (set 3). & Does the same landmark retain its identity?\\
DaLiTI~\cite{frDaLiTI} & Smoke test & In indoor and outdoor smoke trials, an iterated error-state Kalman filter weighted LiDAR and thermal data by quality alongside inertial measurements. & Do improved poses resolve which landing was observed?\\
Indoor FireRescue Radar~\cite[Sec.~III-F]{frIFR} & Dataset & Ten buildings, 35 layouts and 27\,000 frames, including 900 in dense smoke. & Does pooled detection accuracy apply to a particular door in dense smoke?\\
Surmann et al.~\cite{frDRZ} & Deployment & Essen fire. Live drone video and reprocessed data submitted a week later. & Which product met the deadline?\\\bottomrule
\end{tabularx}
\end{table*}

In SmokeNav~\cite{frSmokeNav}, a model trained in room A segmented walls and boxes in room B under smoke. Retaining millimeter-wave radar intensity reversed the ranking of the two motion estimates by mean IoU (Fig.~\ref{fig:rescue}(c)). With intensity and a foot-mounted IMU, the mean reached 0.7857, averaging 0.9028 for walls and 0.6685 for boxes. The change in ranking shows how the choice of sensor inputs affects a particular estimation task. To evaluate the proposed report, the corresponding experiment would measure whether the change resolves competing floor assignments. Pooled door detection results~\cite[Table~IV]{frIFR} likewise leave the relation between a detected opening and the specified source to be tested.

\emph{What the crew received.} Fix a rule for corrections. For example, among revisions received by $D$ on the crew's clock, use the one with the highest sequence number. Let $Y_D$ be its single floor label, or $\bot$ if no definitive revision is in force. Refusal, abstention, and failure to deliver any reply on time all yield $\bot$.

Among $N_+>0$ eligible requests with the designated source present, let $M_D$ count those with $Y_D\ne\bot$. An independent evaluator links each request to the acquisition event through a separate log and counts $W_D$ wrong answers among these $M_D$ reports using reference locations. For $M_D>0$, coverage and conditional error jointly determine the fraction of requests answered correctly on time,
\[
 \frac{M_D-W_D}{N_+}=
 \frac{M_D}{N_+}\left(1-\frac{W_D}{M_D}\right).
\]
Ten incorrect answers received on time and 90 correct ones received late give 10\% coverage and 100\% conditional error. With no timely answer, coverage and the timely correct fraction are zero and conditional error is undefined. Requests with no source form a separate population for estimating false alarms.

\emph{What the crew can verify.} Let $\mathcal C_D$ index the $M_D-W_D$ timely answers that agree with the reference. The number independently verifiable from the crew's records is
\[
 K_D=\sum_{i\in\mathcal C_D}
 \mathbf{1}\!\left\{\mathcal L_D(z_i)=\{Y_{D,i}\}\right\}.
\]
The difference $(M_D-W_D-K_D)/N_+$ measures the fraction of requests for which a correct, timely answer still lacks conclusive support at the receiving end. A reviewer who always selects the more likely floor can be right in most cases even when both floors remain possible.

In a finite model one can enumerate the histories compatible with each record. In a continuous model, one can exhibit a compatible history and compute a region enclosing every possible source location under the agreed tolerances. If this region lies entirely on the reported floor and the evidence also rules out absence, the record qualifies. An enclosure spanning two floors may simply be loose. Counting only the proven cases then gives a lower bound on $K_D$. This assessment can take place later with the evidence frozen at $D$. A requirement to complete the check by $D$ would also constrain computation time.

\emph{How ambiguity limits coverage.} In the population with the designated source present, write $c_L=\Pr(Y_D\ne\bot)$ and, for $c_L>0$, let $r_L$ be the probability of an incorrect floor conditional on $Y_D\ne\bot$. The agreement in Fig.~\ref{fig:framework} requires $c_L\geq c_{\min}>0$ and $r_L\leq\epsilon_L<1/2$. Suppose a fraction $\eta$ of requests consists of pairs of scenes, each with two equally likely source floors. Within each pair assume that every admissible adaptive policy induces the same distribution of $Y_D$ under both floor hypotheses. This condition concerns delivery as well as sensing. Even with identical local observations, a robot always reporting $L_2$ would make no errors among timely reports if only messages from scenes with the source on $L_2$ reached the crew by $D$.

Under the stated equality, conditioning on any delivered label of positive probability leaves the two floors equally likely within a pair. The conditional error probability is thus at least one half. At most $1-\eta$ of all requests can receive a definitive answer outside the pairs. Consequently,
\[
 c_L r_L\geq\tfrac12\max\{0,c_L-(1-\eta)\},
\]
so any policy satisfying the risk limit must meet
\[
 c_L\leq \min\!\left\{1,\frac{1-\eta}{1-2\epsilon_L}\right\}.
\]
If the full record available to the crew in each paired scene also admits both floors, no answer from these pairs can contribute to $K_D$. The probability of a timely, correct, independently verifiable answer is then at most $1-\eta$, even when the risk allowance permits higher coverage.

Consider 90 equiprobable requests. In 72 cases the robot delivers a correct answer with conclusive evidence. The other 18 form nine indistinguishable pairs. The robot can identify the pair, but neither the robot nor the crew can distinguish its two floors. Suppose the robot reports $L_2$ on time for both members of four pairs and abstains on the other five. Coverage reaches the bound $80/90=8/9$ at $\epsilon_L=5\%$, with four errors among 80 answers. Of the 76 correct answers, only 72 are verifiable. This construction relies on observable pair membership. The bound alone excludes a 90\% coverage commitment at this risk level, irrespective of whether the pairs can be identified.

\emph{Consequences for the next operation.} Suppose the crew has time for one database query. A request for a building record shared by both floors can proceed while the floor is unresolved. If each floor requires a different query and only the matching record is usable, the two candidate states have no common action (Section~\ref{sec:tests}). A second bearing can resolve the ambiguity if it arrives before the query deadline. When the robot already has both bearings, transmitting their association with the source can enable the crew to verify a label without changing its accuracy.

In the Essen deployment, operators needed live drone video while investigators could use later reconstructions~\cite{frDRZ}. Likewise, a later pose correction could resolve a disputed floor assignment without restoring the crew's earlier opportunity to act. An update clause can specify when the provider owes a correction. A viewpoint visit and continuous communication are ordinarily means of obtaining the report. If promised separately, arrival at $u_1$ and maintenance of the link become additional obligations assessed using arrival records and outage logs, respectively. Limiting access and retention to the agreed purpose determines which thermal records remain available for review. Personnel safety and the use of thermal imagers fall within the distinct scopes of National Fire Protection Association (NFPA) standards 1550 and 1930~\cite{frNF1550,frNF1930}.

\subsection{Evidence of Recovery in Field Deployments}
The deployments in Table~\ref{tab:sites} differ in who can complete an interrupted order and who can confirm completion. At Tartu University Hospital~\cite{tartu}, touchscreen confirmation of sample removal records a staff member's role in the handoff. When several robots arrive together, the transfer may depend on a staff member shared across the incoming orders.

\begin{table*}[!t]\centering\gridfont
\caption{Field Evidence and Unresolved Questions About Continued Service}\label{tab:sites}
\begin{tabularx}{\textwidth}{@{}P{3.02cm}YYY@{}}\toprule
Setting and source & Division of responsibility & Evidence reported & Further evidence needed\\\midrule
AutoInspect, B1 and JET~\cite{autoinspect} & The robot visits scheduled points. Staff diagnose some failures. & Reported counts separate whole missions lost from individual observations missed. & Valid readings after revisits, elapsed staff time, and interruptions shared across vehicles.\\
Tartu University Hospital~\cite{tartu} & Staff load samples. A mobile robot travels to the laboratory. A recipient confirms sample removal. & A field test documents the workflow and a completed transport. & Time spent awaiting receipt and the share of delayed requests recovered in time.\\
BMW, Spartanburg~\cite{bmw} & Figure 02 positions sheet metal for a subsequent welding operation. & BMW reports over 90,000 parts handled in a ten-month pilot. & Compliant placements per scheduled cycle, including intervention and rework by shift.\\
Data center cooling~\cite{dc} & Operators supervise a controller that can adjust cooling directly. & The developers describe a change from advice to actuation and a five-minute decision cycle. & Duration of excursions and frequency of operator takeover under each load regime.\\
Seoul retail building~\cite{leecontrol} & A controller adjusts cooling as conditions change. & In-band time and deviation during 50 operating days. & Longest excursions and recovery times for comparable occupancy and weather.\\\bottomrule
\end{tabularx}
\end{table*}

A vehicle held in reserve can advance an arrival without advancing acceptance if staff availability determines the handoff time. Comparing arrival and signed receipt times on the same orders would reveal which delay changed. To estimate the benefit per unit of reserve capacity, the comparison would also need to count displaced orders, idle time, and the labor required to complete the transfers. BMW's manufacturing volume~\cite{bmw} and the control cycle reported by DeepMind~\cite{dc} describe operating scale and decision frequency, respectively. Neither measures the change in verified deliveries attributable to a backup. Industry studies of productivity and employment~\cite{robotswork,econ} address a different unit of analysis.

Across these deployments, a successor can recover an obligation only while the original terms still permit the missing effect or evidence to be obtained. Additional capacity can offset an energy deficit, but it cannot recreate a missed observation. A later record can settle a historical question even after the opportunity for physical recovery has passed. A comparison of providers therefore depends on when a failure is detected, which remedies remain admissible, and whose records support the final judgment.

\section{Research Priorities for Transferring Service Guarantees}\label{sec:outlook}
A service can lose its value at a second site for three distinct reasons. The new orders may concentrate on tasks for which the selected policy performs poorly. A receiver may need an action that its predecessor never used. The recipient may also lose access to records that previously settled disputed outcomes. All three can reduce the verified delivery rate. They call for different comparisons because they change, respectively, the distribution of requests, the physical response to a request, and the inferences available after execution.

\subsection{Policy Selection Under a Change in Demand}
If a provider must select one policy for a site, how much does the hardware success rate fall when simulation guides the choice? If the agreement allows the provider to wait for a request, how much can the provider gain by choosing a policy separately for each direction of transfer? We examine both decisions using the directional success counts that Zhou \emph{et al.}~\cite[Tables~1--3]{evautoeval} report for SIMPLER simulation~\cite{evsimpler}, human-run robot trials, and autonomous robot trials. We use the human-run trials as the reference throughout.

\emph{Selecting one policy in advance.} In the sink scene, a robot transfers a plastic eggplant to a basket or a sink. Among six candidates, Open $\pi_0$ (an open reproduction of $\pi_0$) and MiniVLA attained the highest hardware success rates in opposite directions (Table~\ref{tab:autoeval}). The simulation errors for Open $\pi_0$ nearly cancel at equal weights (Fig.~\ref{fig:ev-direction}).

\begin{table}[!t]\centering\gridfont
\caption{AutoEval Success Counts and Wilson Limits by Destination~\cite[Tables~2 and~3]{evautoeval}}\label{tab:autoeval}
\setlength{\tabcolsep}{1pt}
\begin{tabular*}{\columnwidth}{@{\extracolsep{\fill}}lrrrr@{}}\toprule
 & \multicolumn{2}{c}{Simulation} & \multicolumn{2}{c}{Hardware}\\\cmidrule(lr){2-3}\cmidrule(lr){4-5}
Policy & To sink & To basket & To sink & To basket\\\midrule
Open $\pi_0$ & $6\ [5.6,23.8]$ & $45\ [78.6,95.7]$ & $47\ [83.8,97.9]$ & $7\ [7.0,26.2]$\\
MiniVLA & $2\ [1.1,13.5]$ & $10\ [11.2,33.0]$ & $0\ [0,7.1]$ & $38\ [62.6,85.7]$\\\bottomrule
\end{tabular*}\par
\smallskip\RaggedRight Each cell gives successes in 50 trials and marginal 95\% Wilson limits in percent~\cite{vfWilson}. Human assessors judged the hardware trials.
\end{table}

\begin{figure}[t]\centering
\includegraphics[width=0.845\linewidth]{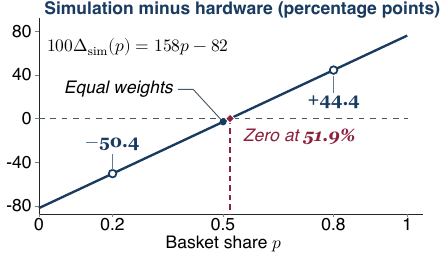}
\caption{Open $\pi_0$ in AutoEval~\cite{evautoeval}. The solid dot uses the published equal allocation. Open circles reweight the same directional rates to untested demand mixtures. At a 51.9\% basket share (diamond), the estimated errors cancel.}\label{fig:mix}
\end{figure}

Let $p$ denote the share of attempts directed toward the basket in a hypothetical workload. Holding the reported rates for each direction fixed, we obtain the difference between simulated and hardware success rates for Open $\pi_0$,
\begin{equation}
 \Delta_{\rm sim}(p)=p\,\frac{45-7}{50}+(1-p)\,\frac{6-47}{50}
           =1.58p-0.82.\label{eq:mix}
\end{equation}
The fitted errors cancel at a basket share of 51.9\% (Fig.~\ref{fig:mix}). Reweighting to hypothetical shares of 20\% and 80\% gives errors of $-50.4$ and $+44.4$ percentage points, respectively.

\begin{figure}[!t]\centering
\includegraphics[width=\linewidth]{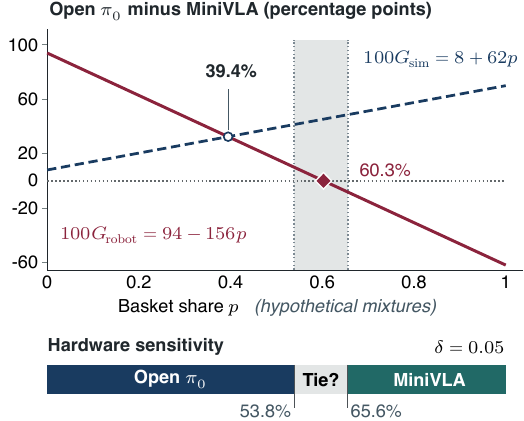}
\caption{AutoEval~\cite{evautoeval}. Estimated policy differences agree at 39.4\% and the hardware difference changes sign at 60.3\%. For perturbations of up to five percentage points per hardware rate within $[0,1]$, a tie is possible only at 53.8\%--65.6\% (shaded). The sufficient test in (\ref{eq:robust}) remains inconclusive up to 66.7\%.}\label{fig:ranking}
\end{figure}

Subtracting MiniVLA's weighted success rate from that of Open $\pi_0$ in each environment gives the estimated policy differences
\begin{equation}
 \begin{aligned}
 G_{\mathrm{sim}}(p)&=(4+31p)/50,\\
 G_{\mathrm{robot}}(p)&=(47-78p)/50 .
 \end{aligned}\label{eq:gains}
\end{equation}
The simulated and hardware estimates of the advantage coincide at $p=43/109$ (39.4\%). The two estimates favor the same policy over a wider range (Fig.~\ref{fig:ranking}). The simulation estimate favors Open $\pi_0$ for every $p$, whereas the hardware estimate favors MiniVLA above $p=47/78$ (60.3\%). At an untested share of 80\%, the estimated advantages are 57.6 percentage points for Open $\pi_0$ in simulation and 30.8 points for MiniVLA on hardware. Thus reproducing one success rate, estimating the gain from replacement, and selecting a policy impose different requirements on a simulator.

\emph{Uncertainty in the two-policy comparison.} The aggregate counts omit trial order and dependence induced by resets or shared conditions. For reference, we model the eight cells of Table~\ref{tab:autoeval} as independent binomials. At fixed $p$, each contrast $T=\sum_i w_i\hat p_i$ combines cell proportions $\hat p_i$ with signed weights of magnitude $p$ or $1-p$. Given Wilson limits $[l_i,u_i]$, take $(a_i,b_i)=(l_i,u_i)$ for nonnegative weights and reverse the limits for negative weights. The method of variance estimates recovery (MOVER)~\cite{vfWilson,zhouci} gives the limits
\[
 T-\sqrt{\sum_i w_i^2(\hat p_i-a_i)^2},\quad
 T+\sqrt{\sum_i w_i^2(\hat p_i-b_i)^2}.
\]
Table~\ref{tab:uncertainty} reports pointwise 95\% intervals. At $p=0$, the estimated advantage of Open $\pi_0$ in simulation is eight percentage points, with limits of $-3.4$ and $+20.2$. Although the fitted difference stays positive throughout, either ordering is plausible at the sink endpoint under this model.

\begin{table}[!t]\centering\gridfont
\caption{AutoEval Sensitivity to the Direction of Transfer}\label{tab:uncertainty}
\setlength{\tabcolsep}{2.5pt}
\begin{tabular*}{\columnwidth}{@{\extracolsep{\fill}}lrrr@{}}\toprule
Basket share & $\Delta_{\rm sim}$ & $G_{\rm sim}$ & $G_{\rm robot}$\\\midrule
20\% & $-50.4$ & $20.4$ & $62.8$\\
& $[-57.3,-37.8]$ & $[10.6,30.3]$ & $[52.5,67.6]$\\
50\% & $-3.0$ & $39.0$ & $16.0$\\
& $[-12.1,6.0]$ & $[28.6,47.0]$ & $[7.4,25.3]$\\
80\% & $44.4$ & $57.6$ & $-30.8$\\
& $[31.0,52.3]$ & $[43.6,66.3]$ & $[-40.7,-16.3]$\\\bottomrule
\end{tabular*}\par
\smallskip\RaggedRight Estimates and pointwise 95\% intervals in percentage points from the counts in~\cite{evautoeval}. The 50\% row uses the original equal allocation. The other rows are hypothetical.
\end{table}

For each of the three crossings, we retain the shares at which the corresponding contrast interval contains zero and locate the endpoints by bisection. The approximate 95\% intervals are 45.9\%--58.4\% for the zero of $\Delta_{\rm sim}$, 33.6\%--45.5\% for equality of the two policy differences, and 54.7\%--68.2\% for the zero of $G_{\rm robot}$. These reference intervals treat the pair of policies as fixed. They do not account for selecting the two directional leaders from six candidates.

A change in site conditions may alter the rates themselves. If each directional hardware rate changes by at most $\delta$, each weighted mean changes by at most $(1-p)\delta+p\delta=\delta$. The choice between these two policies is therefore preserved whenever

\begin{equation}
 \left|0.94-1.56p\right|>2\delta .\label{eq:robust}
\end{equation}
With $\delta=0.05$, (\ref{eq:robust}) leaves the choice unresolved from 53.8\% to 66.7\%. MiniVLA's rate toward the sink is already zero. Enforcing the unit interval therefore bounds the perturbed hardware difference between $0.84-1.56p$ and $0.99-1.51p$, narrowing the range of possible ties to 53.8\%--65.6\% (Fig.~\ref{fig:ranking}).

\emph{Loss from selecting a policy in simulation.} As the demand weight varies within one environment, a pairwise crossing affects the best fixed choice only if both policies attain the maximum there. For all six candidates, write $r_{k0},r_{k1}$ for policy $k$'s observed rates in one environment. At weight $w$ for the second direction, the best fixed rate is
\[
 \max_k \big[(1-w)r_{k0}+wr_{k1}\big].
\]
Table~\ref{tab:choice} compares choices at common weights in the two scenes for which both simulation and human-run hardware results are available.

\begin{table*}[!t]\centering\gridfont
\caption{Selection Among Six AutoEval Policies Using Directional Success Counts~\cite[Tables~2 and~3]{evautoeval}}\label{tab:choice}
\begin{tabular*}{\textwidth}{@{\extracolsep{\fill}}lllrlll@{}}\toprule
& & & & \multicolumn{3}{c}{Hardware success at equal weights (\%)}\\
\cmidrule(lr){5-7}
Scene & Weight $w$ & Best fixed policy in simulation & Best fixed policy on hardware & From simulation & Best fixed & By direction\\\midrule
Sink & To basket & Open $\pi_0$ & Open $\pi_0$ to MiniVLA at $47/78$ & 54 & 54 & 85\\
Drawer & Closing & Open $\pi_0$ to SuSIE at $2/3$ & OpenVLA to MiniVLA at $8/11$ & 69 & 86 & 89\\\bottomrule
\end{tabular*}\par
\smallskip\RaggedRight The six candidates are OpenVLA, Open $\pi_0$, Octo, SuSIE-LL, SuSIE, and MiniVLA. Each switch occurs as $w$ increases from zero to one, with a tie at the stated fraction. The last three columns use the same human-run hardware counts to score the simulation choice, the best fixed hardware policy, and the best hardware policy for each direction. Directional selection assumes free switching and unchanged success rates.
\end{table*}

In the sink scene the best fixed policy on hardware still changes at $47/78$, while simulation favors Open $\pi_0$ throughout. For the drawer, let $w$ be the closing share. The maximum weighted scores per 50 attempts are
\[
\begin{aligned}
 \text{Simulation}\quad &\max\{34-10w,\ 41w\},\\
 \text{Hardware}\quad &\max\{40+6w,\ 32+17w\}.
\end{aligned}
\]
At equal weights, simulation selects Open $\pi_0$, which scores 69\% on hardware against 86\% for OpenVLA. The loss is 17 percentage points at equal weights and at least 12 points over all common weights in this sample. For $w\leq 2/3$ the simulation leader Open $\pi_0$ scores $24+21w$ on hardware, trailing OpenVLA by $16-15w\geq 6$ per 50. For $w\geq 2/3$, SuSIE leads in simulation but scores $2+11w$ on hardware, trailing the hardware maximum by more than 34 per 50. At the tie, selecting Open $\pi_0$ attains the minimum loss of $6/50$.

\emph{Sensitivity of the choice.} The identity of the leading policies is more sensitive than the size of the observed loss might suggest. OpenVLA and MiniVLA each trail the simulation maximum by at least four percentage points at every weight. All four other candidates trail the hardware maximum by at least eight points. By the argument for (\ref{eq:robust}), changing each directional rate in each environment by less than two points can narrow any gap by less than four. Hence the two sets of maximizers remain disjoint. A perturbation of exactly two points suffices for overlap. For opening alone, changing the simulated counts for OpenVLA and Open $\pi_0$ from 32 and 34 successes to 33 each makes OpenVLA optimal in both environments. This threshold measures sensitivity to changes in the counts. Estimating the loss on future orders would require separating selection from evaluation on new trials.

The same study permits a comparison with autonomous evaluation on hardware~\cite[Table~1]{evautoeval}. The drawer maximum becomes $\max\{40+6w,33+16w\}$ per 50. Autonomous and human-run evaluations have disjoint sets of maximizers only for $7/10<w<8/11$, with a common maximizer at each endpoint. The largest loss on the human-run data is 0.6 percentage points, attained if the provider selects MiniVLA at the tie in the autonomous evaluation ($w=7/10$). The protocols differ in both scene reset and scoring, precluding attribution to the success classifier alone.

\emph{The value of observing the request.} If the agreement permits a separate choice by direction, switching is free, and the directional rates persist, the estimated success rate is
\[
 (1-w)\max_k r_{k0}+w\max_k r_{k1}.
\]
For $0<w<1$, a fixed policy attains this rate if and only if it maximizes both terms. At equal weights, selecting a fixed policy in simulation costs 17 percentage points for the drawer and none for the sink relative to the best fixed policy on the human-run hardware trials (Table~\ref{tab:choice}). Against that same baseline, choosing a policy after learning the direction adds three points for the drawer and 31 for the sink.

If the agreement specifies a common minimum success rate for both directions, the smaller of the two rates determines compliance. In the sink scene the best fixed policy scores 54\% on average at equal weights but only 14\% in its weaker direction. Suppose the provider can draw a policy independently for each request before learning the destination. Open $\pi_0$ and MiniVLA dominate the remaining choices, so a draw assigning probability $a$ to Open $\pi_0$ and $1-a$ to MiniVLA suffices. The rates toward the sink and basket are $0.94a$ and $0.76-0.62a$. Equalizing them at $a=19/39$ maximizes the lower rate at 45.8\%. If the provider knows the destination before selection, the corresponding rates are 94\% and 76\%. On these estimates, a target of 50\% in each direction lies outside the range of all fixed and randomized choices made before the destination is known. Direction-specific selection is a candidate for independent testing against this target.

\emph{Physical constraints on demand.} The two transfers in the simulated sink scene form a reset-free pair~\cite[Appendix~D]{evautoeval}. For a single object moving between two locations without outside intervention, completed crossings in opposite directions differ in count by at most one. Failures and retries can still produce unequal attempt counts. Sustaining four completed outward deliveries per return would require replenishment or a separate reset. Reweighting answers the selection question as long as the directional rates persist. When switching or resetting alters the initial state of subsequent orders, the comparison requires complete sequences that charge switching, queuing, and reset costs to the orders served.

\subsection{Information for Action and Verification}\label{sec:valuerecord}
\emph{Separating release from pickup.} Consider the lengthwise release clause in Table~\ref{tab:separation}. A test of this clause requires two measurements tied to different events. A reference camera records the part at release. The turntable then remains stationary or rotates through $90^\circ$. After the table stops, a second camera measures the pose before the arm commits to an approach. Thereafter, only the receiver may turn the part, and only in the last configuration of Table~\ref{tab:receive}. Both cameras operate on every trial. The controller's access to the second image before the grasp is chosen and the auditor's access to the first image at review are assigned independently. Each image identifies the part and event. In the absence of the first image the auditor sees only a receipt without orientation. No other channel reveals turntable motion to the controller.

For the pickup comparison, use only compliant releases and test both turntable settings with each configuration in Table~\ref{tab:receive}. Choose independently on each trial whether to rotate, with probability $1/2$, and keep the choice hidden until the assigned observation. If one grasp works in both poses, masking the second image leaves that grasp feasible. With two mutually exclusive approaches and no other pose cue, the probability of a correct choice is at most $1/2$ without the image. A timely, unambiguous image permits the correct choice on every trial in the model. The contrast concerns the selected approach, so mechanical failures after selection are scored separately. An arm restricted to the lengthwise approach may learn when to refuse, yet still cannot pick up a crosswise part. Each trial reserves time for the authorized motion, including any corrective turn. Delaying the second image until after the choice tests the timing assumption without changing the camera.

For the audit, include controlled crosswise releases that violate the clause. Cross each release orientation with each turntable setting. Before any corrective turn, a lengthwise pose can follow either a compliant release or a breach. Even a perfect measurement at this point cannot distinguish the two histories. If the auditor knows that the turntable was locked, the same image identifies the release orientation. This control tests whether the information loss arises from intervening motion. Report pickup failures and unnecessary refusals on compliant trials separately from false acceptance of breaches, false rejection of compliant releases, and unresolved audits. An accurate audit of every release can coexist with a low pickup rate.

\emph{Estimating state and choosing a view.} In the location service of Section~\ref{sec:fire}, a paired replay could compare registration from commanded motion with registration from onboard odometry, holding frames, maps, calibration, and model parameters fixed. Separate buildings would be reserved for training, calibration, and evaluation. Surveyed poses and source coordinates would be available only to the evaluator. Replay measures how well the same observations are interpreted. Once viewpoint choices diverge, each policy needs measurements from the path it follows.

A closed-loop study could cross a 3-D or floor-indexed map with a fixed or model-selected viewpoint. All four conditions would start from the same survey, observations, admissible motions, and resource budgets. In one set of scene pairs, the two source floors produce the same initial view but differ from a reachable second view. Measure how often the controller selects that view, reaches it in time, and delivers the discriminating observation. This separation locates losses due to prediction, mobility, and communication.

\emph{A negative control for discrimination.} In a second set of pairs, couple the two simulations so that, for every common history and admissible action, the distributions of the next available observation, metadata, timing, and delivery events agree. Include corrections, packet loss, and arrivals after $D$. With identical initial information, the same policy then induces identical distributions of successive histories and hence of $Y_D$ on the two floors. Equal prior probabilities and a choice confined to the paired floors give a conditional error rate of one half at positive coverage. A systematic departure would call for checking both the simulator and the channel for information about the floor. Changing the share of such pairs varies a known lower bound on $\eta$. Energy saved by declining a futile move is a separate outcome.

\emph{Independent evidence and human judgment.} Freeze each received record at $D$. An evaluator with reference coordinates scores the answers. A second analysis uses only evidence available to the crew and the agreed physical model to compute $\mathcal L_D$ or a conservative enclosure. On the same requests, blinded reviewers record whether they confirm the reported floor, reject it, or remain undecided. Compare their decisions with the reference and, separately, with the conclusions supported by the record. In the 90-request construction, confirming every delivered label gives 76 correct confirmations and four errors. Only 72 confirmations have conclusive support. The difference persists even for a reviewer who correctly interprets every informative observation.

To isolate the contribution of a field such as range, mask it in copies of the received records without altering the delivered labels or receipt times. This comparison holds $M_D$ and $W_D$ fixed. Removing information can enlarge the set of compatible floors, so the exact $K_D$ can only stay constant or fall. Comparing two certified lower bounds alone need not recover this ordering. A live experiment with smaller messages would also change the delivery process and would require new estimates of all three counts. Thresholds chosen on separate calibration data permit comparisons at matched coverage, with uncertainty assessed across independent buildings. A subsequent study with crews would require ethics review, consent, exposure controls, and debriefing.

\subsection{Provider Substitution Across Sites}
\begin{figure}[!t]\centering
\includegraphics[width=0.93\linewidth]{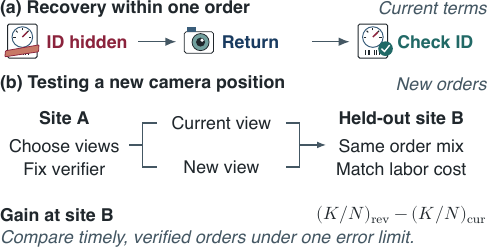}
\caption{Recovery and evaluation. (a) A revisit retains the original order and deadline. (b) At site B, count $K$ verified on-time deliveries among all $N$ offered orders, including those displaced by retakes. A reduction in false acceptances achieved by declining more orders can lower $K/N$.}\label{fig:trial}
\end{figure}

A return visit to meter M3 may recover the current order. Relocating the camera changes the probability of requiring such visits on subsequent orders (Fig.~\ref{fig:trial}). A provider could select a new position at site A and compare it with the original position at a held-out site B. With a common verification rule and false acceptance limit, the comparison would count the labor of adapting the installation, retakes, and orders displaced by retakes.

\emph{Unwritten operating conventions.} A successful deployment can conceal an incompatibility that is already present in the agreement. Unlike the turntable experiment, assume here that the part keeps its orientation through pickup. Suppose the placement guarantee $d$ permits both lengthwise and crosswise orientations. The incumbent supplier always places parts lengthwise. A replacement that places them crosswise still honors $d$. If the receiver handles only lengthwise parts, the substitution exposes the gap between the observed placements and $X(d)$ in (\ref{eq:receive}). Neither the written guarantee nor the receiver changed.

A crossed comparison would pair each supplier with both the original receiver and one capable of handling either pose. Hold the part, inspection rule, pickup deadline, and access to pose records fixed. If performance falls only for the replacement paired with the original receiver, repeat the comparison with both suppliers delivering matched orientations. Disappearance of the supplier effect within orientations would support the explanation that the old arrangement relied on a placement convention. A residual difference would direct attention to release timing, pose precision, or the transfer of authority. A supplier unable to produce a matched pose leaves that comparison unidentified.

Three remedies allocate the burden differently. A tighter placement guarantee restricts the supplier's output. A more capable gripper increases the range of states the receiver can handle. A timely pose message enables a choice between grasps if the receiver already has both actions available. The message cannot compensate for a mechanically infeasible grasp. The test of transfer is whether the revised combination preserves the agreed terms for the affected receivers, including those scarcely represented in the original workload.

\emph{Scope of the assessment.} A second plant also needs to identify which prior assessments cover its particular configuration. ISO 10218 distinguishes industrial robots from industrial robot applications and cells~\cite{isoA,isoB}. ISO/TS 15066 addresses collaborative industrial systems and their work environment~\cite{isoC}, and ISO 3691-4 addresses driverless industrial trucks~\cite{isoT}. A carrier serving a fixed cell connects equipment whose assessments can cover different stages of a transfer. Recording the intended use, installation, and division of control allows reviewers to identify which assumptions change with the handoff.

The 2014 edition of ISO 13482 concerns personal care robots~\cite{zx13482}. ISO/IEC 42001 concerns the organization's AI management system~\cite{zx42001}, while ISO/IEC TR 5469 examines AI in relation to functional safety~\cite{zx5469}. These distinctions affect what a record can substantiate. The same management procedures can govern two installations that impose different physical constraints on a receiver.

Article 12 of the EU AI Act addresses automatic event logging for high-risk AI systems~\cite{zxAct}. Annex III of the EU Machinery Regulation addresses traces of interventions and uploaded safety software versions~\cite{zxMach}. The applicable provisions depend on the system, its use, and the relevant dates. A version history can identify the controller active during a disputed handoff. Establishing who accepted the load additionally requires evidence of the transfer. This distinction bears on engineering investigations into the division of control among operator, manufacturer, and software provider~\cite{barfield,guerra}. Liability and insurance coverage involve separate judgments~\cite{insurance}.

\subsection{Limits of the Evidence}
Selection by service decision favors studies that identify a recipient, an outcome, or a failure. The three targeted searches that yielded 15 records supplement a purposive sample. This design supports comparisons of mechanisms under stated conditions. Estimating failure prevalence would require a sampling frame for deployments and their workloads. Evidence on computing costs is strongest for observation, whereas most maintenance studies address timing and verification.

The two inspection sites come from one study~\cite{autoinspect}. Our comparisons within AutoEval and SafeVLA-Bench reuse the same trials for several questions. Aggregate counts preserve marginal rates but omit much of the sequence of interventions, limiting inference about dependence and policy changes. The intervals describe sensitivity under the specified sampling and pairing assumptions. The Tartu workflow study~\cite{tartu} and company reports~\cite{bmw,dc} provide operational context for cost comparisons that still require matched observations. In Table~\ref{tab:smoke}, the studies cover separate components of a proposed system. A joint estimate of timely, correct, independently verifiable reports from a quadruped in smoke awaits a common evaluation.

The versions of SafeVLA-Bench, the MolmoAct-7B characterization, VLA-HWBench, HRIBench, HARP-Bench, and RoboDojo~\cite{evsafevla,nxMolmo,nxBench,zxHri,zxHarp,evrobodojo} reviewed here were preprints or workshop papers. A revision to the scoring rule or execution environment may change the corresponding comparison.

\subsection{Experimental Priorities for the Next Decade}
Testing whether guarantees transfer requires variation in three features that deployments often hold fixed together. The handoff specification determines what the supplier may change, the allocation of shared capacity determines which other orders a change can affect, and the retained evidence determines which prior decisions can be reassessed. Table~\ref{tab:protocol} proposes six comparisons organized around these dependencies.

\begin{table*}[!t]\centering\gridfont
\caption{Proposed Tests of Embodied Services With Illustrative Planning Assumptions}\label{tab:protocol}
\setlength{\tabcolsep}{3.5pt}
\begin{tabularx}{\textwidth}{@{}P{2.45cm}Y P{3.55cm}P{2.35cm}P{3.30cm}@{}}
\toprule
Decision & Proposed change and comparison & Primary outcome per unit & Rates (\%) and independent $n_1\,/\,n_6$ & Additional condition for adoption\\
\midrule
Specify a handoff & Compare descriptions with and without a receiver's admissible poses across tools and labeled placements. & Correct pickup or refusal for a presented part. & $70\to80$\newline $294\,/\,453$ & Bound false releases on incompatible poses.\\
Compose physical obligations & Randomize orders to joint custody and timing checks or separate step checks before release. & Order transferred on time with custody accounted for throughout. & $85\to90$\newline $686\,/\,1{,}059$ & Retain evidence at every change of carrier.\\
Place computation & Add local rejection to remote reading. Match routes on payload, access, and outages. & Verified on-time fulfillment per offered inspection order. & $80\to85$\newline $906\,/\,1{,}398$ & Stay within the route energy and labor budgets.\\
Reconstruct a delivery & Compare versioned installation events with current inventories at a held-out plant. & Affected serial number correctly traced by the recall deadline. & $60\to70$\newline $356\,/\,550$ & Cap false alarms on unaffected parts and count missing links.\\
Reassess a change & Compare linked and static assessment records for independently adjudicated revisions. & Correct decision to retain or reopen an assessment per revision. & $90\to95$\newline $435\,/\,671$ & Bound missed reviews for changes outside the assessed scope.\\
Price reserve capacity & Assign separate fleets to a standby retainer or payment per call at matched budgets and order mixes. & Verified on-time fulfillment per offered delivery order. & $70\to75$\newline $1{,}251\,/\,1{,}931$ & Cap cost per verified order and refusals by priority class.\\
\bottomrule
\end{tabularx}
\par\smallskip\RaggedRight Arrows connect assumed baseline and target rates. For each group, $n_1$ and $n_6$ denote independent observations for 80\% power per comparison with one or six primary tests, respectively. Paired designs in rows 1, 4, and 5 require discordance rates. Rows 3 and 6 give independent order counts before adjustment for clustering by route or fleet. With ten orders per route and intraroute correlation 0.10, row~3 requires 173 or 266 independent routes per group. For a claim of improvement, the adjusted lower confidence limit on the gain must exceed zero. Absolute requirements are assessed separately. The exploratory comparisons in Section~\ref{sec:valuerecord} lie outside this family.
\end{table*}

\emph{Handoff descriptions and joint acceptance (years 1--2).}
An initial study could use a Web of Things description~\cite{wot} to identify the receiving tool and an extension of WS-Agreement~\cite{g12agreement} to specify the handoff event and the interval of pose validity. Independent assessors would label admissible placements and record disagreements. The second test would follow custody and timing across a complete journey, including cases in which a carrier delivers on time but leaves the receiver too little time for pickup. The discrepancy between acceptance of individual steps and acceptance of their composition would identify missing conditions in the description.

\emph{Shared schedules and capacity (years 3--5).}
The effect of local image rejection depends on when the inspector can still intervene (Sections~\ref{sec:time} and~\ref{sec:compute}~\cite{rtRTC,rtFog}). A retake changes the time available at later stops. Randomizing routes within demand and access strata preserves this effect. Blinded reviewers would use independent records to assess identity, authority, timing, and process compliance. Each eligible request contributes once to $N$, and only verified on-time outcomes contribute to $K$. Reporting refusals, failures, and unresolved cases separately gives the fulfillment bounds in Section~\ref{sec:evidence}.

Standby pricing introduces interference across routes. A vehicle assigned to one order becomes unavailable to other orders sharing the fleet. Randomizing individual orders would expose both groups to the same changes in waiting time. Instead, independently dispatched fleets could be assigned to the two pricing rules. Randomized shifts are an alternative if capacity and backlogs carry no effects across shifts. The unit of assignment then follows the range of the interference, even though the outcome is still measured per order.

\emph{Longitudinal verification (years 5--10).}
Over several revisions, a plant could link inspection events to installation histories through EPCIS and provenance records~\cite{g12prov,mfgepcis,mfgthread}. A recall exercise at another plant would test reconstruction of the configuration, responsible party, and evidence available at acceptance. Distinguishing delays due to site access from those attributable to a provider would also inform the analysis of insurance claims~\cite{insurance}. For autonomous vehicles within the scope of UL 4600~\cite{vfUL}, the corresponding test is whether reviewers can identify which assumptions of a safety case a revision invalidates. A common set of independently adjudicated cases would distinguish unnecessary reassessment from failure to reopen an affected case.

\emph{Sample size and measurement cost.}
The rates in Table~\ref{tab:protocol} are planning assumptions. Let $p_0$ and $p_1$ be the reference and target rates, $\bar p=(p_0+p_1)/2$, and $z_q$ the standard normal quantile of order $q$. We consider one primary comparison ($J=1$) or six ($J=6$), using two-sided tests with a familywise level of 5\% and Bonferroni adjustment~\cite{agBonf}. For equal groups and 80\% power per contrast against a zero-gain null, the normal approximation gives
\[
 \begin{aligned}
 A_J &= z_{1-0.025/J}\sqrt{2\bar p(1-\bar p)},\\
 B &= z_{0.80}\sqrt{p_0(1-p_0)+p_1(1-p_1)},\\
 n_J^* &= (A_J+B)^2/(p_1-p_0)^2.
 \end{aligned}
\]
This yields $n_J=\lceil n_J^*\rceil$ independent units per group. When investigators randomize entire routes of $m_c$ orders with intraroute correlation $\rho_c$, the corresponding number of independent routes per group is~\cite{cluster,agCRT}
\[
 \left\lceil \frac{n_J^*\,[1+(m_c-1)\rho_c]}{m_c}\right\rceil .
\]
Confidence intervals for the primary contrast would reflect the assignment unit and multiplicity adjustment. A rare adverse outcome calls for a separate precision calculation. For example, zero events in $n$ independent trials with a common risk gives the one-sided 95\% binomial upper limit $1-0.05^{1/n}$. Even a single risk constraint of 0.1\% requires at least 2,995 such trials with zero events to place that limit below the constraint. Clustering or simultaneous bounds call for a different calculation.

For the inspection example, detecting an increase from 80\% to 85\% requires approximately 906 independent orders per group for one test or 1,398 for six. With ten orders per route and $\rho_c=0.10$, the design effect is 1.9. At four vehicle-hours per route, 173 or 266 routes per group would cost the two groups a total of 1,384 or 2,128 vehicle-hours, respectively, before setup and review. Pilot data could inform the baseline rate, route sizes, attrition, and dependence within routes, sites, and reviewer groups. In standby pricing, the limiting resource may instead be the number of independently dispatched fleets.

Pairing changes the information needed for planning. For instance, with the first row's marginal rates of 0.70 and 0.80, the proportion of pairs with different outcomes could range from 0.10 to 0.50. Let $Z$ be the difference of the paired success indicators. Then $Z^2$ indicates discordance, so $\operatorname{Var}(Z)$ equals the discordance rate minus $0.10^2$ and ranges from 0.09 to 0.49. A pilot that records both outcomes on each placement can estimate this quantity. Separate success totals cannot.

\subsection{What a Comparison Can Establish}\label{sec:inference}
Reweighting, replay, and new executions answer different questions. The AutoEval comparison holds the conditional rates fixed and changes the mix of orders. Withholding range from a copy of a delivered report preserves the physical outcome and changes what a recipient can establish. Moving the robot to obtain range changes the trajectory and consumes time. It therefore calls for new executions that include the orders displaced by that decision. The timing of the intervention determines which observations an evaluation can reuse.

\emph{Relative improvement and an absolute commitment.} Suppose a customer requires verified, on-time fulfillment on at least 85\% of eligible orders. Row 3 of Table~\ref{tab:protocol} sizes a test for a gain from 80\% to 85\%. A positive lower confidence limit on the difference would establish a gain at the specified confidence level. For the contract, the relevant lower limit is on the new rate itself. If the observed rate is exactly 85\%, an ordinary finite-sample binomial lower limit lies below the requirement. A study powered to demonstrate compliance would specify an alternative rate above 85\% and account for the unit of assignment. If the clause concerns physical fulfillment instead, the unresolved orders in Section~\ref{sec:evidence} also enter the comparison.

\emph{Which offers have become feasible?} For a fixed catalog, let $\mathcal I_i$ contain the commitments established as feasible under design $i$, and let $\mathcal O_i$ contain every commitment that has yet to be ruled out. With sound assessments, $\mathcal I_i\subseteq\mathcal S_i\subseteq\mathcal O_i$. The commitments added by design 1 then satisfy
\begin{equation}
 \mathcal I_1\setminus\mathcal O_0
 \ \subseteq\ \mathcal S_1\setminus\mathcal S_0
 \ \subseteq\ \mathcal O_1\setminus\mathcal I_0 .
 \label{eq:offers}
\end{equation}
An offer in the left set has a feasible implementation in design 1 and none in design 0. Every actual addition must remain possible in design 1 and cannot have been established in design 0. Exchanging the indices bounds the lost offers. When the assessments are statistical, a statement covering the catalog requires simultaneous coverage of the relevant bounds, including any selection among candidate policies.

The bounds in (\ref{eq:offers}) identify which evidence to seek next. In Table~\ref{tab:expansion}, delivery of the identity-verified plan within 1.5~s belongs to the left set because the only serial path takes 1.6~s. For the visual interface, measuring the missing identifier's retrieval time could move an offer out of the undecided region. In contrast, repeating a trial of one poorly performing policy cannot rule out other policies available to the same design. In the sink example, the estimated rates meet a 50\% minimum in both directions only when selection can depend on direction. Even an independent confirmation of those rates would delimit the capabilities of the six policies considered, leaving other implementations open.

\emph{What an additional sensor must resolve.} In the location service, let $\eta$ denote the share of indistinguishable pairs defined by the delivered label in Section~\ref{sec:fire}. To offer 90\% coverage with at most 5\% conditional error, the bound there requires
\[
 \eta\leq 1-0.90(1-2\times 0.05)=0.19 .
\]
The 90-request example has $\eta=0.20$, excluding this offer for every policy under the stated conditions. Suppose instead that 90\% of all eligible source-present requests must receive a timely, correct answer that the crew can independently verify. The fraction on which the crew's full record still admits both floors can then be at most 10\%. The two fractions refer to different information. Sending a range measurement can resolve a crew's uncertainty even when the delivered label stays the same. A new view can improve the robot's choice of label while leaving the crew without evidence of that view. Each bound gives a necessary condition. Establishing feasibility also requires a policy that acquires, processes, and delivers the requisite information within budget.

Strict expansion requires both a nonempty set of additions and retention of all previous offers. A sufficient check for retention is $\mathcal O_0\subseteq\mathcal I_1$. Alternatively, each old implementation may be reproducible under the new design with its permissions, costs, timing, and evidence guarantees intact. This second argument can establish retention even while the feasibility of some individual offers remains unknown. When a clause promises independent verification across modes, the argument must cover the alternative histories introduced by the new modes as well. An additional offer and the preservation of existing offers thus require distinct evidence.

\section{Conclusion}\label{sec:end}
The supplier in the opening example had always placed the part lengthwise. The order permitted either orientation. Replacing the supplier exposed a dependence on the old practice, even though both suppliers fulfilled the order. Specifying the orientation at release resolves the difficulty only if it persists until pickup. Where intervening motion is possible, the parties can instead agree on the pose at pickup, equip the receiver for both orientations, or provide a timely observation to an arm that can choose its approach. A release image may still be the best evidence for settling the supplier's obligation.

These remedies differ in who needs to distinguish which histories, and by when. A provider needs a policy that realizes the promised outcome. A receiver needs one that works across the consequences of compliant delivery. An observer must also distinguish breaches, including those the receiver has successfully overcome. Indeed, a more capable receiver can make a breach harder to detect from the eventual outcome alone. For a stationary part, a successful pickup by a universal gripper reveals less about placement than a pickup possible only in one orientation. Preserving the evidence of release matters most when downstream recovery conceals the original failure.

The kind of commitment determines what can still be recovered. A new observation can replace a missing one while the acquisition window remains open. An alternative route can achieve a transfer before its deadline. Restoring a maintained state may limit further damage while leaving a past excursion decisive. In each case the value of spatial inference, prediction, and faster computation depends on the remaining opportunity to act. The same information may retain value for verification long after that opportunity has passed.

A comparison at fixed terms can establish why a substitution failed and which intervention restores service. Extending the range of offers requires a further comparison. The new design must support a commitment beyond the capabilities of the old design and preserve the old offers under the same constraints. Published measurements often characterize one execution path or one evaluation rule. The most informative next measurement may therefore concern an untested alternative in the original system, a receiver missing from the workload, or a distinction lost in transmission. Each can change which physical outcomes a provider can responsibly promise.

\IEEEtriggeratref{261}

\end{document}